\documentclass[11pt,a4paper]{article}
\usepackage{jheppub}
\renewcommand\beforetochook{\pagestyle{myplain}\pagenumbering{roman}\begingroup\small}
\renewcommand\afterTocRuleSpace{\par\endgroup\clearpage}
\usepackage[T1]{fontenc}
\usepackage{lmodern,microtype,amsthm,mathtools}
\usepackage{booktabs,array,graphicx,xcolor,tikz}
\usetikzlibrary{arrows.meta,decorations.markings,decorations.pathreplacing,positioning,calc}
\usepackage{caption,enumitem,etoolbox}
\hypersetup{colorlinks=true,linkcolor=blue!45!black,citecolor=blue!45!black,urlcolor=blue!45!black,pdftitle={From Boundary Data to Bound States V: Nonlocal-in-time effects}}
\definecolor{routea}{RGB}{32,88,150}
\definecolor{routeb}{RGB}{192,110,25}
\definecolor{bound}{RGB}{25,120,88}
\definecolor{rem}{RGB}{170,42,42}
\tikzset{arr/.style={postaction={decorate},decoration={markings,mark=at position .56 with {\arrow{Stealth}}}}}
\setlist{itemsep=2pt,topsep=3pt}
\numberwithin{equation}{section}
\newcommand{\ii}{i}
\newcommand{\dd}{\mathrm d}
\newcommand{\M}{\mathcal M}
\newcommand{\Ord}{\mathcal O}
\newcommand{\Pl}{\mathsf P}

\newcommand{\T}{\mathcal T}
\newcommand{\Korb}{\mathcal K}
\newcommand{\Sin}{S_{\rm in}}
\newcommand{\SB}{S_{B}}
\newcommand{\Sout}{S_{\rm out}}
\newcommand{\Win}{W^b_{\rm in}}
\newcommand{\Wout}{W^b_{\rm out}}
\makeatletter
\gdef\@fpheader{}
\patchcmd{\maketitle}{\LARGE\flushleft}{\LARGE\centering}{}{}
\patchcmd{\maketitle}{\bfseries\raggedright\sffamily\the\auth@toks}{\bfseries\centering\sffamily\the\auth@toks}{}{}
\patchcmd{\maketitle}{\setlength{\leftmargin}{0.2cm}}{\setlength{\leftmargin}{0cm}}{}{}
\patchcmd{\maketitle}{\itshape\small}{\itshape\small\centering}{}{}
\patchcmd{\maketitle}{\hspace{0.2cm}}{\hspace{.05\textwidth}}{}{}
\patchcmd{\maketitle}{\begin{flushleft}}{\begin{center}}{}{}
\patchcmd{\maketitle}{\end{flushleft}}{\end{center}}{}{}
\makeatother

\preprint{DESY-26-195\, \\\phantom{~}}

\title{From Boundary Data to Bound States V:\\ [0.4cm] Nonlocal-in-time effects}
\author{\large Rafael A. Porto}
\affiliation{Deutsches Elektronen-Synchrotron DESY, Platanenallee 6, 15738 Zeuthen, Germany.}
\emailAdd{rafael.porto@desy.de}

\abstract{The boundary-to-bound (B2B) correspondence, which relates generic motion and gravitational-wave emission from hyperbolic and elliptic orbits, has been established for dynamics that is local in time. Except for logarithms of the binding energy, nonlocal-in-time tail effects preclude a direct application to orbits of arbitrary eccentricity. Building on the analytic continuation recently developed for waveforms, we provide here the missing link. We show that the bound radial action differs from the B2B scattering image by an integral along the imaginary frequency axis. The correction is weighted by a {\it Planck factor} in which the radial period plays the role of an inverse temperature. The map applies at leading order in the tail expansion, yet to all orders in the Post-Newtonian (PN) approximation. We~test the correspondence in several paradigmatic cases. Together with the local dynamics, it reproduces the known results to 5PN for arbitrary mass ratio. At first self-force (1SF) order, with source multipoles matched to the scattering waveform, it applies to precessing orbits to relative 3PN order. The same construction yields the tail contribution to bound dynamics at 7PN/1SF orders. We conclude with a discussion of several open questions: how to incorporate scattering data truncated in the Post-Minkowskian (PM) expansion, how to extend the nonlocal B2B correspondence beyond the leading tail, and how to bring conservative tail effects into the B2B waveform map.}
\begin{document}
\maketitle

\section{Introduction}
\label{sec:intro}

Scattering calculations in the Post-Minkowskian (PM) expansion treat the interaction to a fixed
order in Newton's constant while keeping the full dependence on the velocity. The worldline
effective field theory (WEFT) approach~\cite{Goldberger:2004jt,Porto:2005ac,Rothstein:2014sra,Porto:2016pyg,Goldberger:2022ebt},
together with related worldline~\cite{Kalin:2020mvi,Kalin:2020fhe,Kalin:2022hph,Mogull:2020sak} and amplitudes~\cite{Cheung:2018wkq,Kosower:2018adc,Bern:2019nnu,Herrmann:2021tct} formalisms, has transformed the PM expansion into a 
precision tool for the two-body problem in general relativity. The conservative dynamics is known through
fourth PM (4PM) order~\cite{Bern:2021dqo,Bern:2021yeh,Dlapa:2021npj,Dlapa:2021vgp,Jakobsen:2023ndj},
as is the complete scattering impulse, including both conservative and dissipative effects~\cite{Dlapa:2022lmu,Jakobsen:2023hig}. At fifth order, the dynamics is known at first order in the self-force (SF) expansion, both
conservative~\cite{Driesse:2024xad} and radiative~\cite{Driesse:2024feo}, whereas at second order in the SF expansion the full solution is known~\cite{Bern:2026ygf}, with the separation into conservative and dissipative
terms still a nontrivial task~\cite{Driesse:2026qiz,Porto:2024cwd,Porto:2026fsd}. \vskip 4pt

In principle, for local interactions, scattering results can be used to reconstruct a two-body bound Hamiltonian or an
effective metric~\cite{Neill:2013wsa,Damour:2016gwp}, at the cost of gauge-dependent intermediate
steps. The boundary-to-bound (B2B) dictionary instead carries the gauge-invariant observables
themselves over to bound orbits, through an analytic continuation in the binding energy and the
angular momentum
\cite{Kalin:2019rwq,Kalin:2019inp,Cho:2021arx,Kalin:2026mtb}. The poster child of the B2B
dictionary is the relation between the radial actions for elliptic and hyperbolic motion,
\begin{equation}
S_r^{\rm ell}(E,J)=S_r^{\rm hyp}(E,J)-S_r^{\rm hyp}(E,-J) \qquad (\text{local})\,.
\end{equation}
As demonstrated in \cite{Kalin:2019rwq,Kalin:2019inp}, this relation holds for all local-in-time
dynamical evolution equations, to all orders in the perturbative expansion.\vskip 4pt

The mechanism behind these relations is most transparent in terms of radial integrals. The
scattering integral runs from the distance of closest approach to infinity. Continued to negative
binding energy, it starts at the periastron of the ellipse, and the subsequent continuation
$J\to-J$, along a path that exchanges the two roots, moves the starting point to the apoapsis. The
two continued integrals therefore share the stretch beyond the apoapsis, where the bound motion is
classically forbidden. This stretch cancels in their difference, leaving behind one radial period
of bound motion at negative binding energy. The same cancellation takes place for any quantity given
by a single integral over the history of the orbit, such as the radiated energy \cite{Cho:2021arx}, or the Fourier
transform of the waveform evaluated at the frequencies of the binary
\cite{Kalin:2026mtb}.\vskip 4pt

Starting at fourth Post-Newtonian (4PN) order, however, the conservative dynamics is no longer local in time. The
interaction of the emitted radiation with the mass monopole of the binary adds to the radial action
a term of the form $\int\dd\omega\,(\dd E/\dd\omega)\log\omega$, the spectrum of the emitted energy
weighted with the logarithm of the frequency~\cite{Damour:2014jta,Galley:2015kus}. For a bound orbit
the spectrum is discrete, and the integral becomes a sum over the harmonics weighted by the
logarithm. With unit weight, the same sum and integral give the radiated energy, which obeys the
B2B map. The obstruction therefore lies in the weight. This is clearly seen from the time domain, where the tail is a double integral over the history of the orbit with a kernel that falls off only as the inverse of the time separation. In this description the exterior stretch no longer cancels, and the direct B2B map fails. Nevertheless, as shown in~\cite{Cho:2021arx}, the
large-eccentricity expansion of the scattering action
already captures part of the nonlocal dynamics, including
the logarithmic contributions to the bound radial action. Beyond these contributions, nonlocal terms have so far been treated separately for unbound and bound motion
\cite{Bini:2020nsb,Bini:2020hmy,Dlapa:2024cje,Bini:2024tft,Dlapa:2025biy,Dlapa:2026oyq}, with the local terms truncated in the PM expansion but kept
unexpanded in the velocity, while the nonlocal bound contributions are often added within a PN
expansion. Although the latter can in principle be computed to very high PN orders, a general map
connecting the full bound and unbound radial actions remains an open challenge, one that can
ultimately shed light on deeper structures behind the B2B correspondence.\vskip 4pt

In this paper we make significant progress on this quest by showing that the radial actions are related through a generalized B2B correspondence which, at leading order in the
tail expansion but to all PN orders, takes the form
\begin{equation}
S_r^{\rm ell}(E,J)=S_r^{\rm hyp}(E,J)-S_r^{\rm hyp}(E,-J)-\Pl(E,J)\,.
 \label{eq:map}
\end{equation}
Here $S_r=\oint p_r\,\dd r$ is the complete conservative radial action, local and nonlocal, and
\begin{equation}
 \Pl=-2G\M\,T_r\sum_{W=U,V}\,\sum_{\ell\geq2}\,\sum_{m=-\ell}^{\ell}\int_0^\infty\dd\xi\;
 \frac{E^W_{\ell m}(-\ii\xi)}{e^{\xi T_r-\ii m\Delta\phi}-1}\,,
\label{eq:P-intro}
\end{equation}
with
\begin{equation}
 E^W_{\ell m}(\omega)\equiv \frac{G}{\pi}\,T_r\,\omega^2\, \varepsilon_W(-1)^\ell\,
 \Big[W^b_{\ell m}(\omega)\Big]^2.
 \label{eq:Eline-square}
\end{equation}
The sum runs over the mass ($W=U$) and current ($W=V$) modes, with $\varepsilon_U=1$ and
$\varepsilon_V=-1$, respectively. The integral runs along the negative imaginary frequencies. The radial period, $T_r$, and the angle swept in one period, $\Delta\phi$, enter the {\it Planck factor}, and $\M=E$ is the mass-energy
monopole. The function $W^b_{\ell m}(\omega)$ is the bound waveform of the extended B2B map of \cite{Kalin:2026mtb}, obtained from the scattering waveform through the same analytic continuation, with the frequency left free and the time and the angle measured from periastron. At the frequencies of the binary it reduces to the Fourier coefficients of the bound orbit, such that $E^W_{\ell m}$ becomes the energy radiated in each harmonic per radial period (see \eqref{eq:Wk-phase} below). As shown in~\cite{Kalin:2026mtb}, away from these frequencies the bound coefficients admit a second continuation. In principle both, which we denote by $W^b_{\rm in}$ and $W^b_{\rm out}$, are needed to describe the continuum of the encounter. As we shall see, they turn out to be related by time reversal, and the weight in~\eqref{eq:Eline-square} can be written in terms of a single function.\vskip 4pt

The construction uses the same class of local sources as the waveform map in~\cite{Kalin:2026mtb}. Since it applies at first order in the tail interaction, the waveforms and orbital clocks entering the nonlocal terms are those of the underlying local dynamics. At leading PN order only the Newtonian mass quadrupole contributes, and the weight \eqref{eq:Eline-square} gives the Peters--Mathews function for the energies of the
harmonics~\cite{Peters:1963ux}. Starting from the hyperbolic encounter, the map then determines the bound
tail action at finite eccentricity and, together with the local dynamics, the complete 4PN Hamiltonian in
isotropic gauge through eighth order in the eccentricity~\cite{Dlapa:2024cje,Dlapa:2025biy}. At relative 1PN
order the quadrupole correction, mass octupole, current quadrupole and
periastron advance enter together. Their continued spectrum gives the 5PN
tail average, in agreement with~\cite{Bini:2020wpo,Bini:2020hmy}. The tail terms of the isotropic Hamiltonians
in~\cite{Khalil:2022ylj,Dlapa:2024cje,Dlapa:2025biy} give the same average through eighth order
in the time eccentricity $e_t$. At~this order one combination of the six tail coefficients is still free,
and the $e_t^{10}$ term fixes it. We then extend the comparison to~first order in the SF expansion. We start by matching the local source multipoles to the scattering waveform of~\cite{Kavanagh:2026tdw}, with propagation terms separated. This allows us to test the B2B map between radial actions through relative 3PN order on precessing orbits. As a side product, the map also yields the leading tail contribution to the bound dynamics at 7PN/1SF orders.\footnote{For simplicity, we limit ourselves here to 7PN. In principle, as discussed by the authors of \cite{Kavanagh:2026tdw}, their results allow for an extension to much higher PN orders.}\vskip 4pt 

As in previous implementations of the B2B correspondence \cite{Kalin:2019rwq,Kalin:2019inp,Cho:2021arx,Kalin:2026mtb}, the map in \eqref{eq:map} raises several new questions. As in the discussion in \cite{Kalin:2026mtb}, the first one concerns the use of PM-truncated scattering data. For local
dynamics the B2B map acts term by term on the PM expansion, such that scattering results at a given
order in $G$ translate directly into bound observables. This is no longer the case for the waveform, nor for the nonlocal part of the tail. The correction $\Pl$ is dominated by frequencies of the order of the radial frequency, for which the
expansion of the scattering waveform in powers of $G$, at fixed impact parameter and velocity, is not
an accurate representation. The second question is whether the map can be extended beyond the leading tail. At 5.5PN order, for instance, the conservative dynamics receives a contribution from the tail-of-tail, which is also nonlocal in time, but with $\log\omega$ replaced by $|\omega|$. The third question concerns
how we can incorporate nonlocal tail effects into the waveform itself. While the radial action determines the frequencies of the bound harmonics, their
amplitudes respond to the tail force, which is nonlocal in time, so that the waveform map
of~\cite{Kalin:2026mtb} does not apply.\vskip 4pt  We conclude with an outlook on these questions. For the first, we discuss a bootstrap-type approach that can restore the frequency dependence lost in the PM truncation, and the replacement of the logarithm by a polynomial that agrees with it on the harmonics, which reduces the tail action to moments of the radiated spectrum. As it turns out, the polynomial is a particular case of a generic weight of the spectrum, for which the correction depends only on the difference between the values of the weight on the two halves of the imaginary frequency axis. The correction vanishes for the moments, whereas for the tail-of-tail it involves the same continued waveform as in \eqref{eq:P-intro}, and we recover the bound result at 5.5PN order. For the waveform, in turn, the polynomial reduces the tail force to a sum of local forces, to which the B2B map for local dynamics can in principle be applied. We will return to these issues in more detail elsewhere.\vskip 4pt

The rest of the paper is organized as follows. In \S\ref{sec:modes} we collect our conventions for the radiative modes, spectra and leading tail contributions to the radial action. In \S\ref{sec:picture} we review the B2B map for quantities that involve a single time, and discuss its failure for nonlocal tail terms. In \S\ref{sec:basic} we show where the Planck factor comes
from and how the harmonics of the bound orbit differ from the continuum of the encounter. In \S\ref{sec:sketch} we construct the map from scattering data, in three steps: continuing the coefficients of the encounter away from the harmonics (\S\ref{sec:encounters}); constructing a single function of the frequency whose residues give the energies of the bound harmonics, and whose values at opposite frequencies combine into the continued spectrum (\S\ref{sec:spectrum}); and bringing the sum over the harmonics and the frequency integral to the imaginary axis (\S\ref{sec:tail}). We also discuss how the real and imaginary parts of the map appear, in connection with the known relation between logarithms in the effective action \cite{Galley:2015kus,Cho:2021arx}. In \S\ref{sec:applications} we apply the map: starting from the scattering data, we derive the bound tail
action and compare it with independent results, at Newtonian order (\S\ref{sec:hamiltonian}), at relative
1PN order (\S\ref{sec:5PN}), and at 1SF and relative 3PN orders, with
the source multipoles described in \S\ref{sec:matched}. We summarize our results and provide an outlook for future developments in \S\ref{sec:conclusions}. Further details are collected in appendices and an ancillary file.

\section{Modes, spectra \& tails}
\label{sec:modes}

Throughout the paper we continue using $W$ for either type of radiative mode, $W=U$ (mass) or $W=V$ (current),
and every relation written with $W$ holds for both unless otherwise noted. We use the conventions
of~\cite{Kalin:2026mtb}, in which the strain is $h_{\ell m}=4G\,[U_{\ell m}+V_{\ell m}]/R_{\rm obs}$.\vskip 4pt  The Fourier transform of a mode of the scattering orbit, and the Fourier coefficients of a mode of the
bound orbit, are
\begin{equation}
 S^W_{\ell m}(E,J;\omega)=\int_{-\infty}^{\infty}\dd t\,e^{\ii\omega t}\,W_{\ell m}(t),
 \qquad
 W^b_{\ell m,k}(E,J)=\frac1{T_r}\int_0^{T_r}\dd t\,e^{\ii\omega_{km}t}\,W_{\ell m}(t),
 \label{eq:transforms}
\end{equation}
where $\omega_{km}=k\Omega_r+m\Omega_\phi$, with
$\Omega_r=2\pi/T_r$ and $\Omega_\phi=\Delta\phi/T_r$. The modes are related via, 
\begin{equation}
 W^*_{\ell m}(t)=\sigma^W_m\,W_{\ell,-m}(t),
 \qquad\sigma^U_m=(-1)^m,\quad\sigma^V_m=(-1)^{m+1}\,.
 \label{eq:reality}
\end{equation}
 The extra sign for the
current modes is due to the polarization phase included in the definition of $V_{\ell m}$
in~\cite{Kalin:2026mtb}. Conjugation then takes the mode $(\ell,m)$ at the frequency $\omega$ into the mode $(\ell,-m)$ at $-\omega$. We call this the
{\it partner} mode: $S^W_{\ell m}(\omega)^*=\sigma^W_m\,S^W_{\ell,-m}(-\omega)$ and
$W^{b*}_{\ell m,k}=\sigma^W_m\,W^b_{\ell,-m,-k}$. For the product of a mode and its partner we use the notation:
\begin{equation}
 X\circ Y\equiv \sigma^W_m\,X_{\ell m}(\omega)\,Y_{\ell,-m}(-\omega)\,,
 \label{eq:bracket}
\end{equation}
so that 
\begin{equation}
 \big|S^W_{\ell m}(\omega)\big|^2=\sigma^W_m\;S^W_{\ell m}(\omega)\;S^W_{\ell,-m}(-\omega) = S\circ S.
 \label{eq:product}
\end{equation}
The product is not commutative: $Y\circ X$ is equal to $X\circ Y$ evaluated for the
partner mode. 

For a clock and  angle starting at periastron, the background orbit is symmetric under time reversal, $t\to-t$ together with $\phi\to-\phi$. Under it a multipole of order $m$ goes into that of order $-m$, with the sign $(-1)^m$ of the spherical harmonics, and each of the $\ell$ time derivatives in the radiative mode supplies a sign, so that
$W_{\ell m}(-t)=(-1)^{\ell+m}\,W_{\ell,-m}(t)$. Since reversing the time flips the sign of the
frequency, the partner is then related to the mode also without conjugation,
\begin{equation}
 S^W_{\ell,-m}(-\omega)=(-1)^{\ell+m}\,S^W_{\ell m}(\omega),
 \qquad
 W^b_{\ell,-m,-k}=(-1)^{\ell+m}\,W^b_{\ell m,k}\,.
 \label{eq:TR-partner}
\end{equation}
Whenever the partner is related to the mode in this way, 
the product \eqref{eq:bracket} becomes, \begin{equation} X\circ Y=\varepsilon_W(-1)^\ell\,X_{\ell m}^2\,, \qquad {\rm for}\quad Y_{\ell,-m}(-\omega)=(-1)^{\ell+m}X_{\ell m}(\omega)\,,\end{equation}
 with $\varepsilon_W\equiv\sigma^W_m(-1)^m$, such that $\varepsilon_U=1$ and $\varepsilon_V=-1$. In particular,
\begin{equation}
S\circ S = \big|S^W_{\ell m}(\omega)\big|^2=\varepsilon_W(-1)^\ell\,\big[S^W_{\ell m}(\omega)\big]^2,
 \qquad
  \big|W^b_{\ell m,k}\big|^2=\varepsilon_W(-1)^\ell\,\big[W^b_{\ell m,k}\big]^2\,,
 \label{eq:Wk-phase}
\end{equation}
such that the transforms and the bound coefficients are either real or imaginary.\vskip 4pt The squared modulus itself is not an analytic function of the frequency, but either form, the
product of a mode and its partner or the square, provides an analytic continuation of it. The two
differ in their dependence on the origin of time. Translating the waveform by $t_0$ gives opposite
phases to the two factors in \eqref{eq:product}, which cancel, while the square acquires
$e^{2\ii\omega t_0}$. The square therefore requires the clock to start at closest approach, as it does
in the continuation of the encounter.\vskip 4pt

For planar motion $U_{\ell m}$ is nonzero only for $\ell+m$ even and $V_{\ell m}$ only for $\ell+m$
odd, so that the two types do not interfere, and the energy flux becomes
\begin{equation}
 \mathcal F(t)=\frac{G}{\pi}\sum_{W=U,V}\,\sum_{\ell\geq2}\,\sum_{m=-\ell}^{\ell}\big|\dot W_{\ell m}(t)\big|^2 .
 \label{eq:flux}
\end{equation}
The energy radiated in a scattering encounter is given by
\begin{equation}
 \Delta E^{\rm hyp}=\int_{-\infty}^{\infty}\dd\omega\,\frac{\dd E}{\dd\omega},
 \qquad
 \frac{\dd E}{\dd\omega}=\frac{G}{2\pi^2}\sum_{W=U,V}\,\sum_{\ell\geq2}\,\sum_{m=-\ell}^{\ell}\omega^2\,\big|S^W_{\ell m}(\omega)\big|^2 ,
 \label{eq:dEdw}
\end{equation}
whereas for the bound orbit, per radial period,
\begin{equation}
 \Delta E^{\rm ell}=\sum_{W=U,V}\,\sum_{\ell\geq2}\,\sum_{m=-\ell}^{\ell}\ \sum_{k\in\mathbb Z}E^W_{\ell m,k},
 \qquad
 E^W_{\ell m,k}=\frac{G}{\pi}\,T_r\,\omega_{km}^2\,\big|W^b_{\ell m,k}\big|^2 .
 \label{eq:Ek}
\end{equation}
Here the $E^W_{\ell m,k}$ is the energy emitted per radial period in the harmonic $(k,m)$. Using
\eqref{eq:Wk-phase}, by construction the general function $E^W_{\ell m}(\omega)$ introduced in \eqref{eq:Eline-square} reduces to $E^W_{\ell m,k}$ at
the harmonics.\vskip 4pt

To first order, the leading tail contributes to the radial action the same spectra weighted with the logarithm
of the frequency~\cite{Damour:2014jta,Galley:2015kus},
\begin{equation}
 \begin{aligned}
 \delta S_r^{\rm hyp}&=-2G\M\int_{-\infty}^{\infty}\dd\omega\,\log|\omega|\,\frac{\dd E}{\dd\omega},\\
 \delta S_r^{\rm ell}&=-2G\M\sum_{W=U,V}\,\sum_{\ell\geq2}\,\sum_{m=-\ell}^{\ell}\ \sum_{k\in\mathbb Z}\log|\omega_{km}|\,E^W_{\ell m,k}.
 \end{aligned}
 \label{eq:dS}
\end{equation}
Both expressions, like those for the radiated energy, run over positive and negative frequencies. From
\eqref{eq:reality}, we have that the spectrum is even in the frequency, such that a harmonic and its partner,
$(-k,-m)$ at $-\omega_{km}$, radiate the same energy. We can therefore rewrite \eqref{eq:dS} in terms of positive frequencies only,\footnote{Unlike the conventions in~\cite{Cho:2021arx}, for notational convenience we absorb the factor of $1/2\pi$ of the frequency measure into $\dd E/\dd\omega$ in \eqref{eq:dEdw}, and the radial action carries no extra factor of $1/2\pi$.} 
\begin{equation}
 \delta S_r^{\rm hyp}=-4G\M\int_{0}^{\infty}\dd\omega\,\log\omega\,\frac{\dd E}{\dd\omega}\,,\qquad
 \delta S_r^{\rm ell}=-4G\M\sum_{W,\ell m}\ \sum_{\omega_{km}>0}\log\omega_{km}\,E^W_{\ell m,k}\,.
 \label{eq:dS-folded}
\end{equation}
The two forms are equivalent. However,
since the functions that interpolate between harmonics are analytic only away from the negative
real axis,  it is in the second form that the B2B map can be naturally implemented.\vskip 4pt

The logarithm is defined up to a scale, which only splits it between the nonlocal and the local part of
the action. It cancels in the complete radial action, and it drops out of $\Pl$ as well, since a
constant weight multiplies the radiated energy, which obeys the linear map. For the direct comparisons, we will introduce the appropriate renormalization scale to comply with the conventions used in the literature. 

\section{One versus two times}
\label{sec:picture}

Before entering the derivation, let us revisit the B2B correspondence for local quantities. This will also demonstrate what is needed to extend it to nonlocal-in-time terms. Nothing in the arguments below is specific to the radial action.

\begin{figure}[t!]
\centering
\begin{tikzpicture}[>=Stealth,font=\footnotesize,xscale=0.78,yscale=0.85]
\draw[gray,->](-.4,0)--(12,0)node[right]{$\mathrm{Re}\,r$};
\draw[gray,->](0,-.4)--(0,3.2)node[above]{$\mathrm{Im}\,r$};
\coordinate(a)at(1,0);\coordinate(b)at(5,0);\coordinate(R)at(10.5,0);
\draw[routea,very thick,arr](a)..controls(2,3)and(8.8,3)..(R);
\draw[bound,very thick,arr](a)--(b);
\draw[routeb,very thick,arr](b)--(R);
\draw[gray,thick,arr](R)--(11.65,0);
\foreach \x/\lab in {1/{r_-},5/{r_+},10.5/{R_\pm}}{\fill(\x,0)circle(2pt)node[below=4pt]{$\lab$};}
\node[routea]at(5.7,3.1){$C_{\rm peri}^\pm$};
\node[bound]at(3,-.8){$B^\pm$: bound passage};
\node[routeb]at(7.9,-.8){$C_{\rm apo}^\pm$: exterior passage};
\fill[rem](5.3,1.1)circle(2pt);\draw[rem,thick](5.3,1.1)--(6.3,1.1);
\node[rem,below=7pt]at(5.8,1.1){possible obstruction};
\end{tikzpicture}
\caption{The continued radial paths (cf.~Fig.~3 of \cite{Kalin:2026mtb}). On each radial branch the
continued path from periastron, $C^\pm_{\rm peri}$ (blue), equals the bound passage $B^\pm$ (green)
followed by the exterior passage $C^\pm_{\rm apo}$ (orange), which is the path of the encounter from
apoapsis.}
\label{fig:radial}
\end{figure}
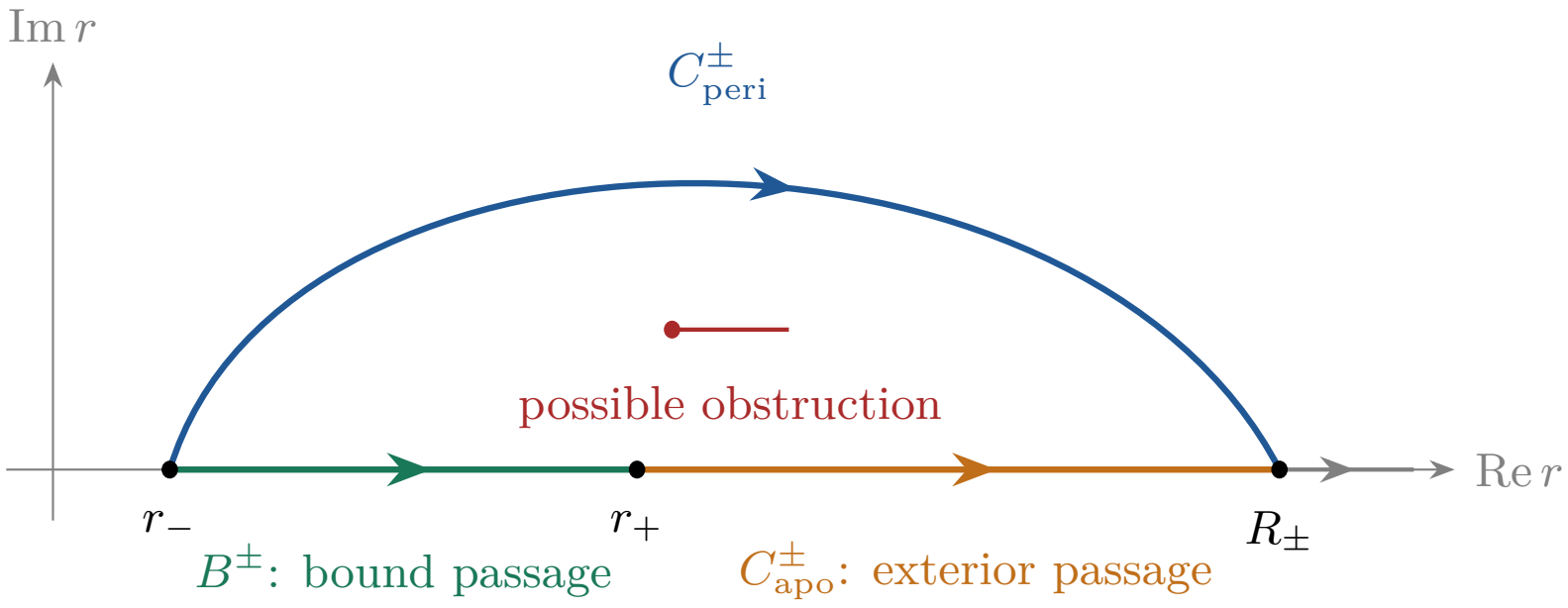
\subsection{Single-time quantities}
\label{sec:single}
 Consider a quantity given by a single
integral over the history of the orbit,
\begin{equation}
 Q=\int\dd t\,f(t),
 \label{eq:single}
\end{equation}
where $f$ is a function of the phase-space point at the time $t$, possibly multiplied by a Fourier
phase. The radial action is of this form, with $f=p_r\dot r$, and so are the radiated energy, with
$f$ the flux, and the Fourier transform of a mass or current mode, with $f=e^{\ii\omega t}W_{\ell m}$. In~order to relate \eqref{eq:single} to the turning points, we follow the B2B {\it path-ology} and trade the time
for the radius. On each half of the orbit $\dd t=\dd r/v_r$, with $v_r$ the radial velocity, and the
time becomes a function of the radius, measured from the turning point $r_{\rm min}$,
\begin{equation}
 t(r)=\int_{r_{\rm min}}^{r}\frac{\dd r'}{v_r(r')}.
 \label{eq:radial-time}
\end{equation}
We refer to it as the radial time, or simply the clock. The B2B map for such a quantity goes as follows \cite{Kalin:2026mtb}. Written in terms of the radius, the scattering integral splits into two halves, with radial momentum $\pm P$, both running from
$r_{\min}$ to infinity. Continuing in the energy at fixed $J$ and $\omega$ moves $r_{\rm min}$ to
the periastron, $r_-$, and defines $Q_{\rm peri}$. Continuing instead the reflected quantity
($m\to-m$) in the energy and then to $-J$ moves it to the apoapsis, $r_+$, and defines $Q_{\rm apo}$.
Each continuation carries along the origin of time and angle of the scattering integral, which sits
at the turning point. The clock and the angle of $Q_{\rm peri}$ therefore vanish at periastron, and
those of $Q_{\rm apo}$ at apoapsis. When both are written with the same clock, the two
integrands on the same radial branch involve the same function, up to a constant phase fixed by the
continuation. When the Fourier phase, if any, is evaluated at a harmonic $k$ of the bound orbit, the phase turns into a parity factor: $(-1)^{\ell+k}$ on both branches, with $\ell$ the multipole order of the quantity. Away from
the harmonics, however, it differs between the two branches (\S\ref{sec:encounters}).\vskip 4pt Using Cauchy's theorem we can then show that the continued path from periastron is the bound passage $B^\pm$ from $r_-$ to $r_+$, followed by the path from apoapsis (Fig.~\ref{fig:radial}), with a remainder that vanishes for local
PN Hamiltonians and sources \cite{Kalin:2026mtb}. The exterior passages cancel, and one bound period is left, yielding the B2B relation
\begin{equation}
Q_{\rm ell} =  Q_{\rm peri}-(-1)^{\ell+k} Q_{\rm apo}\,.
 \label{eq:linear}
\end{equation}
For the radial action this is the map of \cite{Kalin:2019rwq,Kalin:2019inp} with $k=0,\ell=0$, and for the radiated
energy $(k=0,\ell=0)$ and angular momentum $(k=0,\ell=1)$, that of \cite{Cho:2021arx}. For the Fourier transform of a mode
it is the waveform map of~\cite{Kalin:2026mtb}. For the latter, $Q_{\rm peri}$ and $Q_{\rm apo}$ are the continuations $S_{\rm peri}$ and
$S_{\rm apo}$ of the Fourier transform of a scattering mode, $S^W_{\ell m}(\omega)$, and of the
reflected one. Over one radial period the integrand acquires the phase
$e^{\ii\Theta_m(\omega)}$, which closes at the harmonics, $\omega_{km}$. Hence, for the waveform modes, \eqref{eq:linear} becomes
\begin{equation}
\Theta_m(\omega)\equiv\omega T_r-m\Delta\phi\, \underset{\omega \to \omega_{km}}{\longrightarrow}
 2\pi k,
 \quad
 T_rW^b_{\ell m,k}
 =S_{\rm peri}(\omega_{km})-(-1)^{\ell+k}S_{\rm apo}(\omega_{km}),
 \label{eq:waveform-map-intro}
\end{equation}
for the mass ($W=U$) and the current ($W=V$) modes.\vskip 4pt

One property of the exterior passage will play a central role. At negative binding energy the region
$r>r_+$ is not accessible to the bound orbit. The radial velocity is therefore
imaginary and, by \eqref{eq:radial-time}, so is the time that elapses along the exterior passage. A
Fourier phase $e^{\ii\omega t}$ at real frequency turns into a real exponential, which
decays on one of the two exterior passages and grows on the other, whereas at imaginary frequencies it
oscillates on both. This is a first hint that imaginary frequencies are the natural arena to implement a B2B map between bound and scattering motion.

\subsection{Two-time quantities}
\label{sec:double}

Consider now a quantity given by a {\it double} integral over the history, with a kernel that depends
on the time difference,
\begin{equation}
 Q=\int\dd t\int\dd t'\,f(t)\,\mathcal G(t-t')\,g(t').
 \label{eq:double}
\end{equation}
Schematically, without obstructions, the encounter from apoapsis is the exterior passage $C_{\rm apo}$ alone, while the encounter from periastron becomes exterior plus bound passage, $C_{\rm apo}+B$, as in~Fig.~\ref{fig:radial}. For a single-time quantity the subtraction of the two encounters removes the
exterior passage and leaves the integral over $B$. For a double integral each of the two times can
lie on either passage. To keep track of this we write
\begin{equation}
 Q[A_1,A_2]\equiv\int_{A_1}\dd t\int_{A_2}\dd t'\,f(t)\,\mathcal G(t-t')\,g(t')\,,
 \label{eq:QXY}
\end{equation}
with $t$ restricted to a segment $A_1$ of the history and $t'$ to a segment $A_2$. The exterior passage
consists of an incoming and an outgoing half. Pairs of times on the same half cancel between the two
encounters, while pairs on the two halves do not, since in the encounter from periastron the two
halves are separated by the bound period. The subtraction then gives
\begin{equation}
 Q_{\rm peri}-Q_{\rm apo}
 =Q[B,B]+\underbrace{Q[B,C_{\rm apo}]+Q[C_{\rm apo},B]}_{\text{cross terms}}+\cdots ,
 \label{eq:cross-schematic}
\end{equation}
where the dots stand for pairs involving the exterior passages. 
\vskip 4pt
The bound orbit has no exterior passage. Instead, the period $B$ interacts with the other periods,
$B_n=B+nT_r$, which are copies of it, so that the bound quantity is, per period,
\begin{equation}
 Q_{\rm ell}=Q[B,B]+\sum_{n\neq0}Q[B,B_n].
\end{equation}
The terms $Q[B,B]$ agree, and the linear map therefore fails by
\begin{equation}
 Q_{\rm peri}-Q_{\rm apo}-Q_{\rm ell}
 =Q[B,C_{\rm apo}]+Q[C_{\rm apo},B]-\sum_{n\neq0}Q[B,B_n]+\cdots .
 \label{eq:failure-schematic}
\end{equation}
In the continued encounters the bound passage interacts with the exterior passage, while on the
ellipse it interacts with the other periods.\vskip 4pt

Whether this difference vanishes depends on the kernel, as three examples illustrate. The~contact
kernel, $\mathcal G=\delta(t-t')$, sets $t=t'$. Every $Q[A_1,A_2]$ between two different segments then
vanishes, so does \eqref{eq:failure-schematic}, and \eqref{eq:double} reduces to a single-time
integral. The radiated energy, which is the spectrum integrated over all frequencies with unit weight,
is of this type, and it obeys the linear map \cite{Cho:2021arx}. The kernel $e^{\ii\omega_0(t-t')}$
selects the spectrum at a single frequency, a genuine two-time object whose continuation carries cross
terms. Finally, the tail has the kernel $1/|t-t'|$, which weighs the spectrum with $\log|\omega|$. It
is again a two-time object, and the job of $\Pl$ in \eqref{eq:map} is to account for the difference in \eqref{eq:failure-schematic} for the tail kernel.

\section{The basic idea}
\label{sec:basic}

Although apparently complicated, the correction \eqref{eq:P-intro} has a simple origin. We first show
where the Planck factor comes from, and then how the harmonics of the bound orbit differ from the
continuum of the encounter, before building the map from scattering data in \S\ref{sec:sketch}.

\subsection{The origin of the Planck factor}
\label{sec:planck}

In order to make \eqref{eq:failure-schematic} quantitative for the tail, we write the double integrals of
\S\ref{sec:double} in frequency space,
$\mathcal G(\tau)=\int\frac{\dd\omega}{2\pi}e^{\ii\omega\tau}\tilde{\mathcal G}(\omega)$,
\begin{equation}
 \int\dd t\int\dd t'\,f (t)\,\mathcal G(t-t') f^*(t')
 =\int\frac{\dd\omega}{2\pi}\,\tilde{\mathcal G}(\omega)\,\big|\tilde f(\omega)\big|^2 ,
 \qquad\tilde f(\omega)=\int\dd t\,e^{\ii\omega t}f(t).
 \label{eq:parseval-K}
\end{equation}
The kernel for the tail, $1/|\tau|$, falls off only as a power, so that on a bound orbit each
period interacts with all the earlier ones. It is, however, a superposition of exponentials,
\begin{equation}
 \frac1{|\tau|}=\int_0^\infty\dd\xi\;e^{-\xi|\tau|}\,,
 \label{eq:kernel-intro}
\end{equation}
each of which describes an interaction of finite range, $1/\xi$, in time. Its weight in
frequency becomes
\begin{equation}
 \int\dd\tau\,e^{\ii\omega\tau}\,e^{-\xi|\tau|}=\frac{2\xi}{\xi^2+\omega^2}\,,
 \label{eq:screen}
\end{equation}
and, up to a constant, the superposition of all ranges turns it into the logarithm,
\begin{equation}
 \log\frac{|\omega|}{\Lambda}=-\int_0^\infty\dd\xi\,\xi\,\bigg[\frac{1}{\xi^2+\omega^2}-\frac{1}{\xi^2+\Lambda^2}\bigg]\,,
 \qquad\Lambda>0\,.
  \label{eq:log-intro}
\end{equation}

The factor in \eqref{eq:screen} is smooth on the real frequency axis, and its only singularities
are the two poles at $\omega=\pm\ii\xi$. For a spectrum that is analytic and decays in one half of the
frequency plane, the integral against this factor can be closed there, and reduces to the value of the
spectrum at the enclosed pole. As we mentioned earlier, this suggests that the tail map will become a statement about the waveform at imaginary frequency.\vskip 4pt

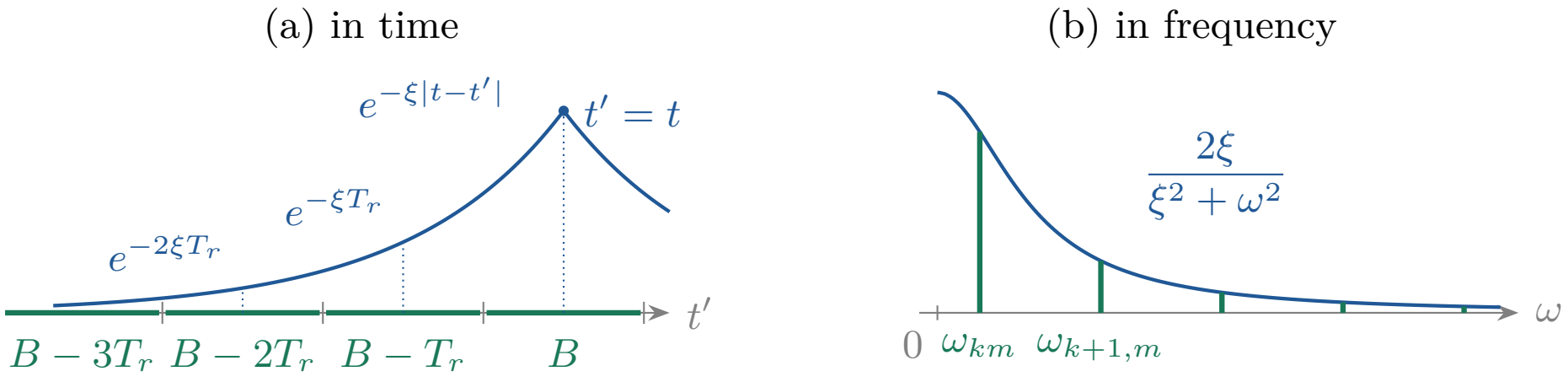
\begin{figure}[t!]
\centering
\begin{tikzpicture}[>=Stealth,font=\footnotesize,scale=0.72]
\begin{scope}[x=.70cm,y=1.0cm]
 \node at(-2.4,3.1){(a) in time};
 \draw[gray,->](-7.2,0)--(2.4,0)node[right]{$t'$};
 \foreach \x/\lab in {-6.75/{B-3T_r},-4.25/{B-2T_r},-1.75/{B-T_r},0.75/{B}}{
   \draw[bound,very thick](\x-1.2,0)--(\x+1.2,0);
   \node[bound,below]at(\x,-0.1){\footnotesize$\lab$};}
 \foreach \x in {-5.5,-3,-0.5,2}{\draw[gray](\x,-.12)--(\x,.12);}
 \draw[routea,thick,domain=-7.2:0.75,samples=100,smooth] plot(\x,{2.2*exp(0.42*(\x-0.75))});
 \draw[routea,thick,domain=0.75:2.4,samples=30,smooth] plot(\x,{2.2*exp(-0.42*(\x-0.75))});
 \draw[routea,densely dotted](0.75,0)--(0.75,2.2);
 \fill[routea](0.75,2.2)circle(1.6pt);
 \node[routea,right]at(0.8,2.2){\footnotesize$t'=t$};
 \node[routea]at(-1.3,2.35){$e^{-\xi|t-t'|}$};
 \foreach \x/\lab in {-1.75/{e^{-\xi T_r}},-4.25/{e^{-2\xi T_r}}}{
   \draw[routea,densely dotted](\x,0)--(\x,{2.2*exp(0.42*(\x-0.75))});
   \node[routea,above left]at(\x,{2.2*exp(0.42*(\x-0.75))}){\footnotesize$\lab$};}
\end{scope}
\begin{scope}[xshift=4.6cm,x=.66cm,y=1.0cm]
 \node at(4.2,3.1){(b) in frequency};
 \draw[gray,->](-.3,0)--(9.6,0)node[right]{$\omega$};
 \draw[routea,thick,domain=0:9.3,samples=80,smooth] plot(\x,{2.4*2.25/(2.25+\x*\x)});
 \foreach \k in {0,...,4}{\pgfmathsetmacro\xk{0.7+2.0*\k}
   \draw[bound,very thick](\xk,0)--(\xk,{2.4*2.25/(2.25+\xk*\xk)});}
 \draw[gray](0,-.08)--(0,.08);
 \node[gray,below left]at(0.05,-.02){\footnotesize$0$};
 \node[bound,below]at(0.7,-.05){\footnotesize$\omega_{km}$};
 \node[bound,below]at(2.7,-.05){\footnotesize$\omega_{k+1,m}$};
 \node[routea]at(4.6,1.5){$\dfrac{2\xi}{\xi^2+\omega^2}$};
\end{scope}
\end{tikzpicture}
\caption{One tail interaction of range $1/\xi$. (a) The kernel as a function of $t'$, seen from
a time $t$ (dot) in the period $B$ of a bound orbit. The earlier periods are copies of $B$ rotated by
the precession, and the same point in the $n$-th earlier period, $t'=t-nT_r$, enters with the kernel
weight $e^{-n\xi T_r}$, times the phase $e^{\ii nm\Delta\phi}$ for a mode $m$. (b) In frequency
space, a mode $m$ of the bound orbit samples the weight $2\xi/(\xi^2+\omega^2)$ at its harmonics,
$\omega_{km}$, spaced by $\Omega_r$, while a scattering encounter integrates over
a continuum. The difference between the two is the Planck factor in \eqref{eq:planck-heur}.}
\label{fig:screen}
\end{figure}

Consider now one of these interactions on a bound orbit (Fig.~\ref{fig:screen}). The $n$-th earlier
period is a copy of the present one, displaced by $nT_r$ and rotated by the precession: a mode with
azimuthal number $m$ returns to itself after a period only up to $e^{-\ii m\Delta\phi}$, so that
$W_{\ell m}(t-nT_r)=e^{\ii nm\Delta\phi}W_{\ell m}(t)$. The $n$-th earlier period therefore enters with
the weight $e^{-n(\xi T_r-\ii m\Delta\phi)}=e^{-\ii n\Theta_m(-\ii\xi)}$, with $\Theta_m$ the full-period
phase of \eqref{eq:waveform-map-intro} evaluated at $\omega=-\ii\xi$. Adding all the
earlier periods gives the Planck factor of \eqref{eq:P-intro}:
\begin{equation}
 \sum_{n\geq1}e^{-n\,\ii\Theta_m(-\ii\xi)}=\frac{1}{e^{\xi T_r-\ii m\Delta\phi}-1}.
 \label{eq:planck-theta}
\end{equation}
 The radial period then plays the role of an inverse
temperature, and $\xi$, the inverse range of the interaction, that of the energy of a mode. Moreover, the precession  turns into an imaginary
chemical potential~\cite{Roberge:1986mm}, $\ii\Omega_\phi$,
coupled to the azimuthal number $m$, such that $\xi T_r-\ii m\Delta\phi=T_r(\xi-\ii m\Omega_\phi)$ in
\eqref{eq:planck-theta}. On the real frequency axis the weight of each period is a pure phase,
$|e^{\ii\Theta_m}|=1$, and the series does not converge. The periodicity shows up instead as
the harmonics of the bound orbit, as we now discuss.

\subsection{Harmonics versus continuum}
\label{sec:lines}

In frequency space, the bound orbit and the encounter differ in how they sample the factor in \eqref{eq:screen} (see Fig.~\ref{fig:screen}b). The encounter radiates a continuum, while a mode $m$ of the bound orbit radiates only at
its harmonics $\omega_{km}$, where $\Theta_m(\omega_{km})=2\pi k$. Despite the differences, a sum over harmonics can in principle be turned into an integral over frequency. This can be achieved via Poisson's
formula~\cite{DLMF}, that states that for a function $F$ on the real line we have the decomposition:
\begin{equation}
 \sum_{k\in\mathbb Z}F(k)=\sum_{n\in\mathbb Z}\int_{-\infty}^{\infty}\dd x\,e^{2\pi\ii nx}F(x)\,.
 \label{eq:poisson-gen}
\end{equation}
In our case, the harmonics are the integers rescaled by $\Omega_r$ and shifted by $m\Omega_\phi$. We therefore change variable to
$x=(\omega-m\Omega_\phi)/\Omega_r$, so that $x=k$ at $\omega=\omega_{km}$, $\dd x=\dd\omega/\Omega_r$,
and $2\pi x=\omega T_r-m\Delta\phi=\Theta_m(\omega)$. Hence, \eqref{eq:poisson-gen}
becomes the very suggestive:
\begin{equation}
 \sum_{k\in\mathbb Z}F(\omega_{km})=\sum_{n\in\mathbb Z}\int_{-\infty}^{\infty}\frac{\dd\omega}{\Omega_r}\,
 e^{\ii n\Theta_m(\omega)}F(\omega)\,.
 \label{eq:poisson-sum}
\end{equation}

Consider first the kernel itself, $F(\omega)=2\xi/(\xi^2+\omega^2)$. The term with $n=0$ is its
integral over the continuum, which is equal to $T_r$. For $n\neq0$ the phase $e^{\ii n\Theta_m(\omega)}$
shifts the time by $nT_r$ and multiplies the mode by $e^{-\ii nm\Delta\phi}$. The integral over real $\omega$ can be closed in the upper half-plane for $n>0$, where
$e^{\ii n\omega T_r}$ decays, and in the lower half-plane for $n<0$. The only singularity enclosed is the
pole of the kernel, at $\omega=\ii\xi$ or $\omega=-\ii\xi$, respectively. Its residue gives
$T_r\,e^{-|n|(\xi T_r-\ii m\Delta\phi)}$ for $n<0$, the weights of the earlier periods in
\eqref{eq:planck-theta}, and $T_r\,e^{-n(\xi T_r+\ii m\Delta\phi)}$ for $n>0$, those of the later
periods. Summing the two geometric series in $n$ and dividing by $T_r$, we find
\begin{equation}
 \frac{1}{T_r}\sum_{k\in\mathbb Z}\frac{2\xi}{\xi^2+\omega_{km}^2}
 =\frac{\sinh\xi T_r}{\cosh\xi T_r-\cos m\Delta\phi}
 =1+\frac{1}{e^{\xi T_r-\ii m\Delta\phi}-1}+\frac{1}{e^{\xi T_r+\ii m\Delta\phi}-1}\,.
 \label{eq:planck-heur}
\end{equation}
The left-hand side is what the bound orbit sees, the first term on the right is the continuum, and the
last two are what the harmonics add.
 Without the precession, the sum becomes $\coth(\xi T_r/2)$, and
the last two terms combine into $2/(e^{\xi T_r}-1)$. The reader with familiarity with thermal field theory will immediately identify the resemblance with a sum over discrete
Matsubara frequencies~\cite{Matsubara:1955ws,Kapusta:2006pm,Laine:2016hma}. While in thermal field theory the imaginary time is periodic, so that the Matsubara frequencies are
imaginary and the Bose factor weighs real energies, in our case the real time is periodic and the harmonics are
real, such that the Planck factor weighs imaginary frequencies.\footnote{For a mode of energy $E$, with an imaginary chemical potential that shifts the Matsubara frequencies $\omega_n=2\pi n/\beta$ by $\theta/\beta$~\cite{Roberge:1986mm}, the sum
of its propagator is
\[
 \frac1\beta\sum_{n\in\mathbb Z}\frac{2E}{(\omega_n+\theta/\beta)^2+E^2}
 =\frac{\sinh\beta E}{\cosh\beta E-\cos\theta}
 =1+\frac{1}{e^{\beta E-\ii\theta}-1}+\frac{1}{e^{\beta E+\ii\theta}-1}\,,
\]
the vacuum term plus the Bose factors of particles and antiparticles. Taking $\beta\to T_r$,
$\theta\to m\Delta\phi$, $\omega_n+\theta/\beta\to\omega_{km}$ and $E\to\xi$, this is
\eqref{eq:planck-heur} with the continuum of the encounter in place of the vacuum term.}\vskip 4pt

So far each harmonic entered \eqref{eq:planck-heur} with unit weight. In the tail, however, the harmonics are
weighted by the radiated energies, and we need the analogue of \eqref{eq:planck-heur} in that case. To find it,
notice that the geometric series over the earlier periods in \eqref{eq:planck-theta} is minus the value at $\omega=-\ii\xi$ of a function of the frequency,
\begin{equation}
 \frac{1}{1-e^{\ii\Theta_m(\omega)}}\,\bigg|_{\omega=-\ii\xi} =-\frac{1}{e^{\xi T_r-\ii m\Delta\phi}-1}\,.
 \label{eq:periods-sum}
\end{equation}
On the real axis the same function has a pole whenever $\Theta_m=2\pi k$, that is, at the harmonics of the bound orbit. The harmonics and the Planck factor are therefore two faces of the same function. This suggests how to incorporate the weights, by introducing:
\begin{equation}
 \T_f(\omega)\equiv T_r\sum_{m=-\ell}^{\ell}\frac{f_m(\omega)}{1-e^{\ii\Theta_m(\omega)}}\,,
 \label{eq:T-general}
\end{equation}
where $f_m(\omega)$ evaluated at $\omega_{km}$ accounts for the weight of the harmonic $(k,m)$. For the sake of simplicity, in what follows we take the weights to be analytic on the entire real axis and keep both signs of the
frequency. We return to the form with positive-only frequencies of \eqref{eq:dS-folded} at the end of the section.\vskip 4pt Near a
harmonic, $1-e^{\ii\Theta_m}\simeq-\ii T_r(\omega-\omega_{km})$, so that $\T_f$ has a pole there, with residue $\ii f_m(\omega_{km})$. As for the radiated energies in \eqref{eq:Ek}, let us consider
a partner harmonic, $(-k,-m)$ at $-\omega_{km}$, that carries the same weight,
$f_{-m}(-\omega_{km})=f_m(\omega_{km})$. Since $\Theta_{-m}(-\omega)=-\Theta_m(\omega)$, the partner
enters $\T_f(-\omega)$ with a pole at the same place and the opposite residue, so that the poles
cancel in the sum $\T_f(\omega)+\T_f(-\omega)$. This combination is smooth on the real axis, as expected from a 
continuum spectrum.\vskip 4pt 

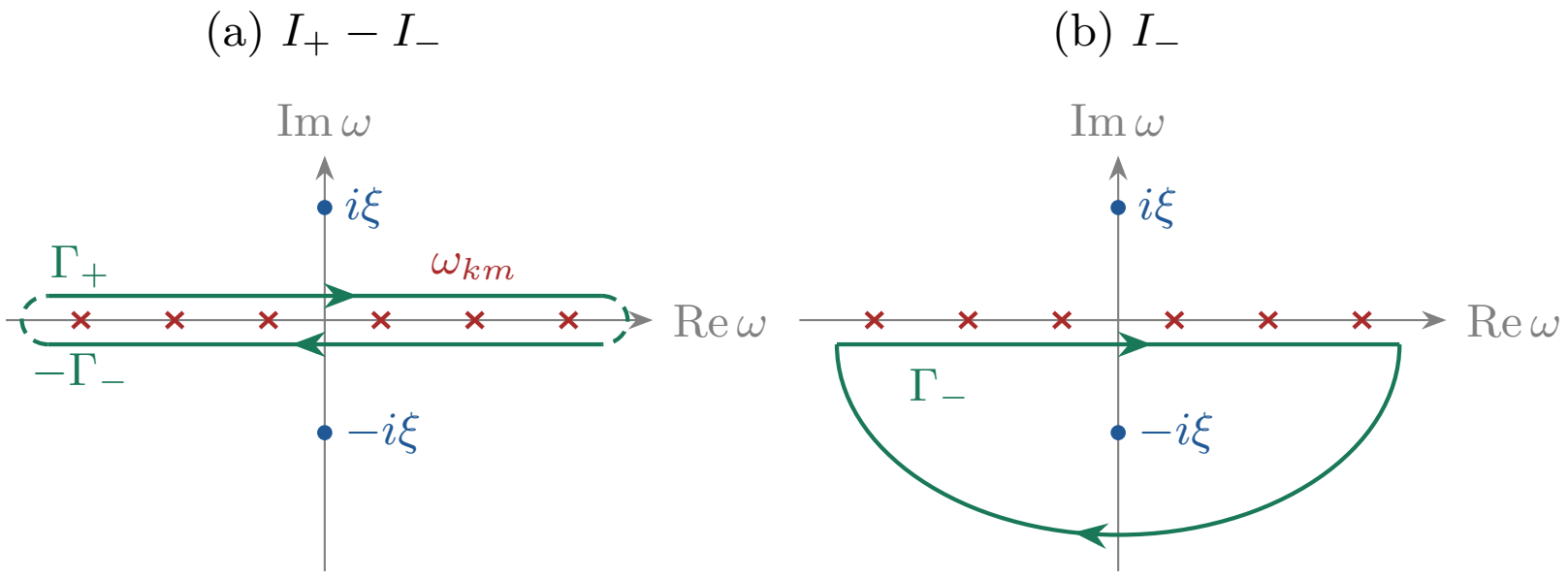
\begin{figure}[t]
\centering
\begin{tikzpicture}[>=Stealth,font=\footnotesize,x=.78cm,y=.72cm,scale=0.82]
\begin{scope}
\node at(0,3.3){(a) $I_+-I_-$};
\draw[gray,->](-3.4,0)--(3.5,0)node[right]{$\mathrm{Re}\,\omega$};
\draw[gray,->](0,-2.9)--(0,1.9)node[above]{$\mathrm{Im}\,\omega$};
\foreach \x in {-2.6,-1.6,-.6,.6,1.6,2.6}{\draw[rem,thick](\x-.09,-.09)--(\x+.09,.09);\draw[rem,thick](\x-.09,.09)--(\x+.09,-.09);}
\node[rem]at(1.6,.62){$\omega_{km}$};
\draw[bound,thick,arr](-2.95,.28)--(2.95,.28);
\draw[bound,thick,arr](2.95,-.28)--(-2.95,-.28);
\draw[bound,thick,densely dashed](2.95,.28)arc[start angle=90,end angle=-90,radius=.28];
\draw[bound,thick,densely dashed](-2.95,-.28)arc[start angle=270,end angle=90,radius=.28];
\node[bound]at(-2.6,.62){$\Gamma_+$};
\node[bound]at(-2.6,-.62){$-\Gamma_-$};
\fill[routea](0,1.3)circle(1.8pt)node[right]{$\ii\xi$};
\fill[routea](0,-1.3)circle(1.8pt)node[right]{$-\ii\xi$};
\end{scope}
\begin{scope}[xshift=6.6cm]
\node at(0,3.3){(b) $I_-$};
\draw[gray,->](-3.4,0)--(3.5,0)node[right]{$\mathrm{Re}\,\omega$};
\draw[gray,->](0,-2.9)--(0,1.9)node[above]{$\mathrm{Im}\,\omega$};
\foreach \x in {-2.6,-1.6,-.6,.6,1.6,2.6}{\draw[rem,thick](\x-.09,-.09)--(\x+.09,.09);\draw[rem,thick](\x-.09,.09)--(\x+.09,-.09);}
\draw[bound,thick,arr](-3.0,-.28)--(3.0,-.28);
\draw[bound,thick,arr](3.0,-.28)arc[start angle=0,end angle=-180,x radius=3.0,y radius=2.2];
\node[bound]at(-1.9,-.8){$\Gamma_-$};
\fill[routea](0,1.3)circle(1.8pt)node[right]{$\ii\xi$};
\fill[routea](0,-1.3)circle(1.8pt)node[right]{$-\ii\xi$};
\end{scope}
\end{tikzpicture}
\caption{The closed contours for the integrals in \eqref{eq:Ipm}, for weights that are analytic on the real axis. (a) $\Gamma_+$ and $-\Gamma_-$  join at infinity into a loop around the harmonics (crosses). (b) $\Gamma_-$ closed in the lower half-plane,
around the pole of the kernel at $\omega=-\ii\xi$.}
\label{fig:Ipm}
\end{figure}

To relate the two, we integrate the kernel \eqref{eq:screen} times $\T_f$ along two contours, $\Gamma_+$ and
$\Gamma_-$, which run from left to right just above and just below the real axis, respectively,
\begin{equation}
 I_\pm\equiv\int_{\Gamma_\pm}\frac{\dd\omega}{2\pi}\,\frac{2\xi}{\xi^2+\omega^2}\,\T_f(\omega)\,.
 \label{eq:Ipm}
\end{equation}
Consider first the difference, $I_+-I_-$. Running $\Gamma_-$ backwards, the two contours join at infinity into
a closed loop around the real axis (Fig.~\ref{fig:Ipm}a), which encloses the poles of $\T_f$. Each pole contributes the weight times the kernel, so that $I_+-I_-$ is the sum over the harmonics. The term representing the continuum, $\T_f(\omega)+\T_f(-\omega)$, has no poles on the real axis, and therefore its integral can be moved freely to $\Gamma_+$. The integral with $\T_f(\omega)$ gives $I_+$, while
in the term with $\T_f(-\omega)$ the change of variable $\omega\to-\omega$ turns the integral along $\Gamma_+$
into the one along $\Gamma_-$, yielding $I_-$ instead. The total becomes $I_++I_-$, and
subtracting it from the sum over the harmonics leaves us with $-2I_-$. Finally, below the
real axis $\T_f$ contains the earlier periods, which decay. For weights that are analytic on the real axis and below it, and
grow more slowly than $e^{T_r|{\rm Im}\,\omega|}$, the integral over $\Gamma_-$ can be closed in the lower half-plane
(Fig.~\ref{fig:Ipm}b). The only pole is that of the kernel, and we find $I_-=\T_f(-\ii\xi)$. Putting everything together, and dividing by the common factor of two, we arrive at
\begin{equation}
 \sum_{m=-\ell}^{\ell}\sum_{k\in\mathbb Z}f_m(\omega_{km})\,\frac{\xi}{\xi^2+\omega_{km}^2}
 -\int_{-\infty}^{\infty}\dd\omega\,\frac{\xi}{\xi^2+\omega^2}\,\frac{\T_f(\omega)+\T_f(-\omega)}{2\pi}
 =-\,\T_f(-\ii\xi)\,.
 \label{eq:lines-cont}
\end{equation}
The sum over the harmonics minus the integral over the continuum is given by the pole of the kernel,
where each weight is multiplied by the Planck factor in \eqref{eq:periods-sum}. For $f_m=1$ we recover
\eqref{eq:planck-heur}, for a mode and its partner.\vskip 4pt  We can now integrate over $\xi$ using
\eqref{eq:log-intro}. Provided the harmonic sum and the integral over the continuum remain finite
with the logarithm included, this can be done term by term, and we find\footnote{The terms with $\Lambda$ drop out. The scale enters
\eqref{eq:log-intro} only through the constant $-\log\Lambda$. After the integral over $\xi$ it multiplies
$\sum_{m,k}f_m(\omega_{km})-\int\dd\omega\,[\T_f(\omega)+\T_f(-\omega)]/2\pi$, the total weight of the
harmonics minus that of the continuum. The steps that led to \eqref{eq:lines-cont} go through unchanged,
except the last one: $\Gamma_-$, closed in the lower half-plane, now does not enclose any pole. Hence $I_-=0$, and the difference vanishes.}
\begin{equation}
 \sum_{m=-\ell}^{\ell}\sum_{k\in\mathbb Z}f_m(\omega_{km})\log|\omega_{km}|
 -\int_{-\infty}^{\infty}\dd\omega\,\log|\omega|\,\frac{\T_f(\omega)+\T_f(-\omega)}{2\pi}
 =\int_0^\infty\dd\xi\,\T_f(-\ii\xi)\,.
 \label{eq:T-identity}
\end{equation}
The integral over $\xi$ on the right-hand side is finite at small $\xi$ provided the weight of a
periodic mode, with $e^{\ii m\Delta\phi}=1$, vanishes at zero frequency, where its Planck factor has a
pole. We return to these points in more detail in App.~\ref{app:PN}.\vskip 4pt

The structure of this expression is already that of the map in \eqref{eq:map}: the harmonics play the role of
the bound action, the continuum that of the scattering, and the last term is the correction. The simplest example is a weight shared by a mode and its partner not only at the harmonics but at all frequencies:
$f_{-m}(-\omega)=f_m(\omega)$. The periods then drop out of the continuum,
$[\T_f(\omega)+\T_f(-\omega)]/2\pi=\sum_mf_m(\omega)/\Omega_r$, and \eqref{eq:T-identity}
becomes
\begin{equation}
 \sum_{m=-\ell}^{\ell}\bigg[\sum_{k\in\mathbb Z}f_m(\omega_{km})\log|\omega_{km}|
 -\int_{-\infty}^{\infty}\frac{\dd\omega}{\Omega_r}\,f_m(\omega)\log|\omega|\bigg]
 =-T_r\sum_{m=-\ell}^{\ell}\int_0^\infty\dd\xi\,\frac{f_m(-\ii\xi)}{e^{\xi T_r-\ii m\Delta\phi}-1}\,,
 \label{eq:abel-sum}
\end{equation}
in which the harmonics and the continuum sample one and the same function.\vskip 4pt

For simplicity, our derivation above treats positive and negative frequencies on the same footing, such that the loop in
Fig.~\ref{fig:Ipm}a encloses harmonics of both signs. This requires the weights to be analytic
along the entire real axis. As we shall see, this is not guaranteed for the tail, since the weights supplied
by the waveform are analytic only away from the negative real axis. Negative frequencies, however, are not needed. Since a harmonic and its partner carry the same
weight, the sum over the harmonics and the integral over the continuum in \eqref{eq:T-identity} are
each twice their counterparts restricted to positive frequency, as already shown in \eqref{eq:dS-folded}. The argument can then be repeated with a loop that encloses only the harmonics at positive frequency, and whose two sides are turned onto the two halves of the imaginary axis instead of being closed below. The weights are then needed only in the right half of the frequency plane and on the imaginary axis. The logarithm, continued from positive
frequencies, arrives at the two halves with different values, $\log(\pm\ii\xi)=\log\xi\pm\ii\pi/2$,
and it is this difference, instead of the pole of the kernel, that ultimately produces the right-hand side of
\eqref{eq:T-identity}.\vskip 4pt  For the weights of \eqref{eq:abel-sum}, and without precession, this one-sided
form is equivalent to applying to the function $f(\omega)\log\omega$ the Abel-Plana formula~\cite{DLMF}. The latter trades a sum over the non-negative integers for an integral, plus a correction along the imaginary axis weighted by the Planck factor. A variation of this argument is what we use below in \S\ref{sec:tail} to develop the map. However, unlike in \eqref{eq:abel-sum}, for an actual orbit the harmonics belong to the ellipse and the
continuum to the encounter, and the two are related only through the B2B continuation of \cite{Kalin:2026mtb}. What we need is therefore a function of the form \eqref{eq:T-general} whose weights at the harmonics are the energies of the
bound orbit, and whose sum at opposite frequencies is the continued spectrum of the encounter. We discuss the construction next. 

\section{The map from scattering data}
\label{sec:sketch}

The scattering side of the map must contain the spectrum \eqref{eq:dEdw} of the encounter, continued to
negative binding energy and through the root-exchanging path, while the bound side has the energies of the harmonics \eqref{eq:Ek}. The
waveform map \eqref{eq:waveform-map-intro} relates the two at the harmonics, where the passages of the
continued encounters beyond the apoapsis cancel. Between the harmonics they do not cancel. The
scattering data provide, however, the function $\T$ we need, and an expression similar to \eqref{eq:T-identity} then
yields the B2B correspondence for the tail actions.\vskip 4pt

In what follows we use the standard notation, $M=m_1+m_2$ for the total mass, $\mu=m_1m_2/M$, the reduced mass, and $\nu=\mu/M$ the symmetric
mass ratio. We work on the {\it reference sheet}, $X\equiv j\sqrt\epsilon>1$ \cite{Kalin:2026mtb}, with
$j\equiv J/(GM\mu)$ and $\epsilon\equiv-2(E-M)/\mu>0$ at negative binding energy, on which the eccentricity,
$e=\ii\sqrt{X^2-1}$ at Newtonian order, is imaginary, and reach physical ellipses by
continuing in the eccentricity (see App.~\ref{app:PN}).
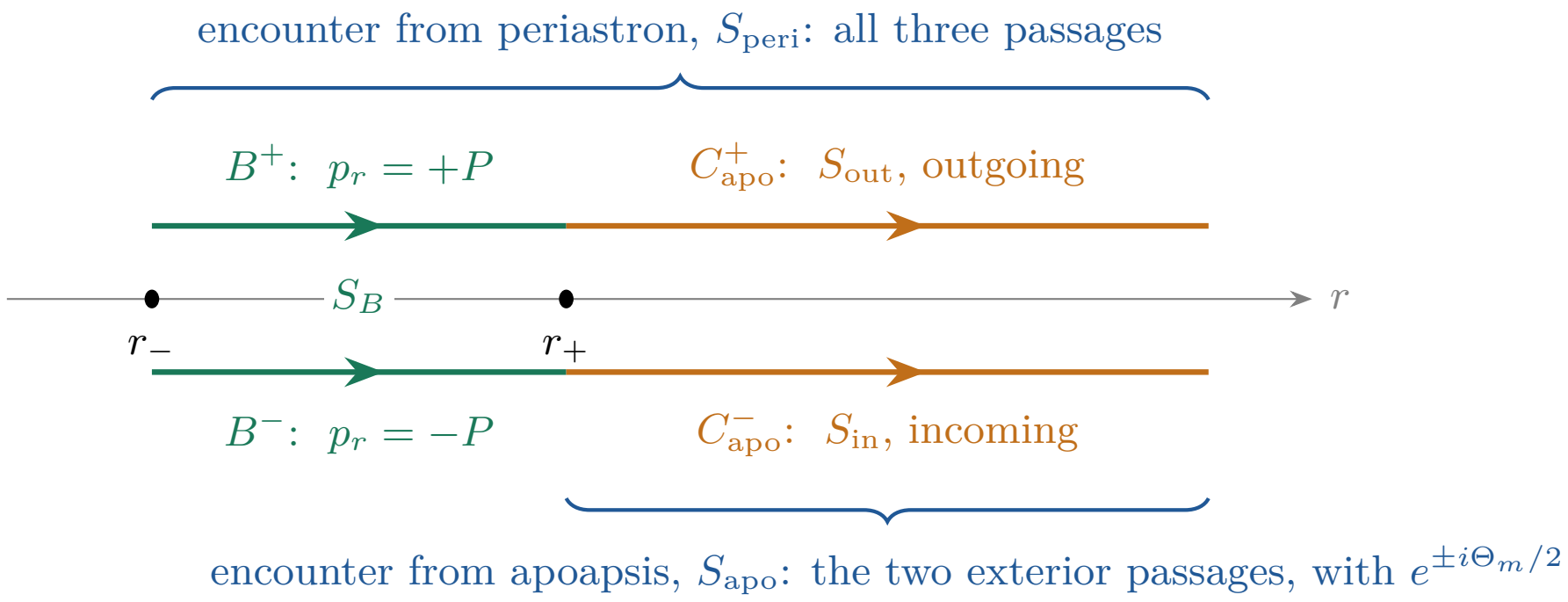
\begin{figure}[t]
\centering
\begin{tikzpicture}[>=Stealth,font=\footnotesize,xscale=0.78]
\draw[gray,->](-.4,0)--(12.2,0)node[right]{$r$};
\fill(1,0)circle(2pt)node[below=4pt]{$r_-$};
\fill(5,0)circle(2pt)node[below=4pt]{$r_+$};
\draw[bound,very thick,arr](1,.55)--(5,.55);
\draw[bound,very thick,arr](1,-.55)--(5,-.55);
\draw[routeb,very thick,arr](5,.55)--(11.2,.55);
\draw[routeb,very thick,arr](5,-.55)--(11.2,-.55);
\node[bound]at(3,1.0){$B^+$:\ \ $p_r=+P$};
\node[bound]at(3,-1.0){$B^-$:\ \ $p_r=-P$};
\node[bound,fill=white,inner sep=1.5pt]at(3,0.02){$\SB$};
\node[routeb]at(8.1,1.0){$C^+_{\rm apo}$:\ \ $\Sout$, outgoing};
\node[routeb]at(8.1,-1.0){$C^-_{\rm apo}$:\ \ $\Sin$, incoming};
\draw[routea,thick,decorate,decoration={brace,amplitude=5pt}](1,1.5)--(11.2,1.5)
 node[midway,above=6pt]{encounter from periastron, $S_{\rm peri}$: all three passages};
\draw[routea,thick,decorate,decoration={brace,amplitude=5pt,mirror}](5,-1.5)--(11.2,-1.5)
 node[midway,below=6pt]{encounter from apoapsis, $S_{\rm apo}$: the two exterior passages, with
 $e^{\pm\ii\Theta_m/2}$};
\end{tikzpicture}
\caption{The passages of the two continued encounters, in the radial form of \cite{Kalin:2026mtb}.
Both branches are drawn from the smaller to the larger radius. The encounter from periastron consists
of the bound passage (green) and of the two exterior passages (orange). The encounter from apoapsis
consists of the two exterior passages, with the clock and angle starting half
a period later.}
\label{fig:passages}
\end{figure}
\subsection{Off the harmonics}
\label{sec:encounters}

The waveform map~\cite{Kalin:2026mtb} uses
the two continuations of the scattering transform $S^W_{\ell m}(\omega)$ introduced in
\S\ref{sec:single}, both taken at fixed frequency: $S_{\rm peri}$, from periastron, and $S_{\rm apo}$,
from apoapsis, see Fig.~\ref{fig:radial}. Since the Fourier phase enters the two halves of the motion with opposite signs, the incoming and
the outgoing passage of $S_{\rm apo}$ differ from those of $S_{\rm peri}$ by opposite half-period
phases, $e^{\pm\ii\Theta_m/2}$. Denoting by $\SB$, $\Sin$ and $\Sout$ the contributions of the bound
period and of the two exterior passages (Fig.~\ref{fig:passages}), we have
\begin{equation}
 S_{\rm peri}=\Sin+\SB+\Sout,
 \qquad
 S_{\rm apo}=(-1)^\ell\Big[e^{\ii\Theta_m/2}\,\Sin+e^{-\ii\Theta_m/2}\,\Sout\Big],
 \label{eq:passages}
\end{equation}
at any frequency. At a harmonic both phases are equal to $(-1)^k$, and
the subtraction in \eqref{eq:waveform-map-intro} removes the exterior passages, leaving the
bound period. At generic $\omega$, we have two possible continuations, both reducing to $W^b_{\ell m,k}$ on the harmonics, 
\begin{equation}
 T_rW^b_{{\rm in}}
 \equiv S_{\rm peri}-(-1)^\ell e^{\ii\Theta_m/2}S_{\rm apo},
 \quad
 T_rW^b_{{\rm out}}
 \equiv S_{\rm peri}-(-1)^\ell e^{-\ii\Theta_m/2}S_{\rm apo}.
 \label{eq:Wpm-intro}
\end{equation}
The first one is the extended B2B
relation of \cite{Kalin:2026mtb}. As we shall see, this is the function $W^b_{\ell m}(\omega)$ entering in the map of \eqref{eq:Eline-square}. The second corresponds to the opposite choice of the half-period phase. Inserting \eqref{eq:passages}, we have
\begin{equation}
 T_r\,\Win=\SB+(1-e^{\ii\Theta_m})\,\Sin,\qquad
 T_r\,\Wout=\SB+(1-e^{-\ii\Theta_m})\,\Sout\,.
 \label{eq:Upm-pass}
\end{equation}

For physical trajectories, with $0<e<1$, the motion beyond the apoapsis is classically forbidden at
negative binding energy. After the energy route, the time that elapses along the exterior passages
therefore becomes imaginary,
\begin{equation}
 t_{\rm peri}(r)=\mp\Big[\frac{T_r}{2}-\ii\tau(r)\Big],\qquad
 \tau(r)>0\quad(r>r_+),
 \label{eq:forbidden}
\end{equation}
on the incoming and on the outgoing passage, respectively, with $\tau$ increasing towards infinity.
At large distance the Fourier phase therefore behaves as $e^{-\mathrm{Re}\,\omega\,\tau}$ on the
incoming passage and as $e^{+\mathrm{Re}\,\omega\,\tau}$ on the outgoing one. The two exterior
integrals thus define analytic functions of the frequency in opposite half-planes,
\begin{equation}
 \Sin(\omega):\ \mathrm{Re}\,\omega>0,\qquad
 \Sout(\omega):\ \mathrm{Re}\,\omega<0\,,
 \label{eq:domains}
\end{equation}
whereas the bound passage is finite, and $\SB(\omega)$ is an entire function of the frequency.\vskip 4pt  This is the picture on a physical ellipse. On the reference sheet the turning points are complex, and
the period itself runs through complex values of the time. The half-planes in \eqref{eq:domains},
however, are fixed only by the direction in which the time runs off to infinity along each exterior
passage, not by the point at which the passage leaves the period, which contributes a constant factor. On the
incoming passage the time still runs to $+\ii\infty$, now from a quarter of a period before periastron,
$t=-T_r/4+\ii\tau$,\footnote{At Newtonian order, $r=a(1-e\cos u)$ and $\Omega_r t=u-e\sin u$, with $a$ the semi-major axis and $u$ the eccentric anomaly. For $e=\ii|e|$ the turning points, $r_\pm=a(1\pm e)$, are complex conjugates, and along the period the separation is real only at $u=\pm\pi/2$, where $r=a$. The incoming passage leaves the period at $u=-\pi/2$, a quarter of a period before periastron. Along $u=-\pi/2+\ii\sigma$, with $\sigma>0$, the separation $r=a(1+|e|\sinh\sigma)$ remains real and grows to infinity, while $t=-T_r/4+\ii\tau$ with $\Omega_r\tau=\sigma+|e|\cosh\sigma$, which grows from $|e|$ to $+\infty$.} and the domains are unchanged. The integral for $W^b_{\rm in}$ thus converges in the right half of the
frequency plane, and for $W^b_{\rm out}$ in the left half.\vskip 4pt

Turning the exterior passage together with the frequency continues both functions beyond the imaginary
axis, but not around the origin. In \eqref{eq:Upm-pass} the bound period is a finite integral, and
$\SB$ is analytic. The incoming passage, on the other hand, lasts an
infinite time, and its transform need not be single-valued around $\omega=0$. Turned to a negative
frequency through the upper or lower half-plane, the passage is rotated by half a turn in
opposite directions, and the two possible continuations of $\Sin$ differ by the integral along a closed path
that goes once around the period. The integrand then changes by the phase of one
period. For instance, at Newtonian order, the two continuations are related by  $\Win(e^{2\pi\ii}\omega)=e^{\ii\Theta_m(\omega)}\,\Win(\omega)$.\footnote{The bound waveform involves sums of Bessel functions $J_{\lambda+n}(\lambda e)$, with $\lambda=\omega/\Omega_r$, see \eqref{eq:newton-Ub}. Each of them is $(\lambda e/2)^{\lambda+n}$ times an entire function of $\lambda$. The factor $\lambda^{\lambda}=e^{\lambda\log\lambda}$, however, is not single-valued around $\lambda=0$, each turn multiplies it by $e^{2\pi\ii\lambda}=e^{\ii\omega T_r}$, the phase of one period. Since $\Omega_r t=u-e\sin u$, in the anomaly plane the Fourier factor becomes $e^{\ii\omega t}=e^{\ii\lambda u}e^{-\lambda e(w-w^{-1})/2}$, with $w=e^{\ii u}$. The orbit returns to itself after one turn of the anomaly, whereas the time has advanced by $T_r$.} 

\vskip 4pt The energy of a harmonic is quadratic in the amplitude, and using \eqref{eq:product} the
modulus squared can be written as the product of a mode and its partner, each of which can be continued on its~own. We
continue the first mode with $W^b_{\rm in}$, placing its cut on the negative real axis. The partner is evaluated at $-\omega$, and we use $W^b_{\rm out}$ instead, placing as well its cut along the negative real axis. Using the product \eqref{eq:bracket} and the normalization of \eqref{eq:Ek}, we are then
led to the function
\begin{equation}
 E^W_{\ell m} \equiv\frac{G}{\pi}\,T_r\,\omega^2\, W^b_{\rm in} \circ W^b_{\rm out} \,.
 \label{eq:Eline-intro2}
\end{equation}
By construction, evaluated at the harmonics it gives the radiated energies,
$E^W_{\ell m}(\omega_{km})=E^W_{\ell m,k}$. Since both factors, $W^b_{{\rm in},\ell m}(\omega)$
and $W^b_{{\rm out},\ell,-m}(-\omega)$, are analytic in the plane cut along the negative real axis, the same applies to $E^W_{\ell m}(\omega)$.\vskip 4pt

As it turns out, the two factors in \eqref{eq:Eline-intro2} are not independent of each other. With
the clock starting at periastron, the continued encounters inherit the relation \eqref{eq:TR-partner} from the scattering transform, whereas the half-period phases in \eqref{eq:Wpm-intro} are exchanged, $\Theta_{-m}(-\omega)=-\Theta_m(\omega)$. As a result, $W^b_{\rm out}$ is nothing but the partner of $W^b_{\rm in}$\,,
\begin{equation}
 W^b_{{\rm out},\ell,-m}(-\omega)=(-1)^{\ell+m}\,W^b_{{\rm in},\ell m}(\omega)\,,
 \label{eq:time-reversal}
\end{equation}
such that the product in \eqref{eq:Eline-intro2} has the two representations discussed in
\S\ref{sec:modes}, and we arrive at
\begin{equation}
 E^W_{\ell m}(\omega)=\varepsilon_W(-1)^\ell\,\frac{G}{\pi}\,T_r\,\omega^2\,
 \Big[W^b_{\ell m}(\omega)\Big]^2,
 \label{eq:Eline-square2}
\end{equation}
which is the expression we anticipated in \eqref{eq:Eline-square}, written now in terms of the waveform of the extended B2B map in \cite{Kalin:2026mtb}.

\subsection{The continuum}
\label{sec:spectrum}

Unfortunately, the function $E^W_{\ell m}(\omega)$ is not the spectrum of the encounter,
which involves instead products of $S_{\rm peri}$ and $S_{\rm apo}$ separately, without cross terms. It is convenient, once again, to define the analytic continuation of $\dd E/\dd\omega$ using a sum over modes of the product of a mode and its partner, such that $S\circ S=|S^W_{\ell m}(\omega)|^2$ on the physical encounter at real frequencies. Along the energy route both
factors turn into $S_{\rm peri}$, while following it with the root-exchanging path $J\to-J$, and relabelling $m\to-m$ in the sum, gives $S_{\rm apo}$ instead (\S\ref{sec:single}). The two continued spectra are therefore
\begin{equation}
 \left.\frac{\dd E}{\dd\omega}\right|_{\rm peri}
 =\frac{G}{2\pi^2}\sum_{W,\ell m}\omega^2\,S_{\rm peri}\circ S_{\rm peri},
 \qquad
 \left.\frac{\dd E}{\dd\omega}\right|_{\rm apo}
 =\frac{G}{2\pi^2}\sum_{W,\ell m}\omega^2\,S_{\rm apo}\circ S_{\rm apo}.
 \label{eq:contspec-intro}
\end{equation}
Up to the factor of $\log \omega$, their difference is the continuum part of the B2B map.\vskip 4pt

Both spectra can be expressed through the functions $W^b_{\rm in/out}$. The two definitions in
\eqref{eq:Wpm-intro} are linear in $S_{\rm peri}$ and $S_{\rm apo}$, and solving for them gives
\begin{equation}
 S_{\rm peri}=T_r\,\frac{\Win- e^{\ii\Theta_m}\,\Wout}{1-e^{\ii\Theta_m}},
 \qquad
 (-1)^\ell S_{\rm apo}=T_r\,e^{\ii\Theta_m/2}\,\frac{\Win-\Wout}{1-e^{\ii\Theta_m}}.
 \label{eq:invert-intro}
\end{equation}
For the partner, the mode $(\ell,-m)$ at $-\omega$, the phase is the inverse,
$\Theta_{-m}(-\omega)=-\Theta_m(\omega)$, and the same relations hold with
$e^{\ii\Theta_m}\to e^{-\ii\Theta_m}$. In the difference of the two spectra the products of
$\Win$ with itself and of $\Wout$ with itself cancel, and we find
\begin{equation}
 S_{\rm peri}\circ S_{\rm peri}-S_{\rm apo}\circ S_{\rm apo}
 =T_r^2\left(\,\frac{\Win\circ\Wout}{1-e^{\ii\Theta_m}}+\,\frac{\Wout\circ\Win}{1-e^{-\ii\Theta_m}}\right)\,.
 \label{eq:peri-apo-intro}
\end{equation}
The first term carries $E^W_{\ell m}(\omega)$. The second term is the same expression for the partner mode: $(\Wout\circ\Win)_{\ell m}(\omega) =(\Win\circ\Wout)_{\ell\, -m}(-\omega)$. Using the
normalization of \eqref{eq:Eline-intro2}, relabeling $m \to -m$ in the second term, and summing over the modes, the contribution from the continuum becomes
\begin{equation}
 \left.\frac{\dd E}{\dd\omega}\right|_{\rm peri}
 -\left.\frac{\dd E}{\dd\omega}\right|_{\rm apo}
 =\frac{\T(\omega)+\T(-\omega)}{2\pi}\,,
 \qquad
 \T(\omega)\equiv T_r\sum_{W,\ell m}\frac{E^W_{\ell m}(\omega)}{1-e^{\ii\Theta_m(\omega)}}\,.
 \label{eq:T-intro}
\end{equation}
This gives the function in \eqref{eq:T-general} with the weights supplied by the waveform. At positive real frequency the argument of $\T(-\omega)$ lies on the cut. Since we use \eqref{eq:T-intro} in the upper half-plane (\S\ref{sec:tail}), on the real axis it is to be read with the values reached from there, $\T(\omega+\ii0)+\T(-\omega-\ii0)$.\vskip 4pt
Near a harmonic the denominator vanishes as $1-e^{\ii\Theta_m(\omega)}\simeq-\ii T_r(\omega-\omega_{km})$, and the residue is the associated radiated energy,
\begin{equation}
 \frac{1}{\ii}\mathop{\rm Res}_{\omega=\omega_{km}}\T=E^W_{\ell m,k}\,,
 \label{eq:line}
\end{equation}
summed over the modes that share the harmonic. For instance, without precession, these are all the modes with the same
$p=k+m$. The denominators of $\T$ also vanish at the harmonics of negative frequency. However, as we mentioned earlier, the negative frequencies of a mode are the positive frequencies of its
partner, such that both radiate the same energy (see \S\ref{sec:modes}). The sum over all harmonics in \eqref{eq:dS} is
therefore twice the sum over the poles of $\T$ in the right half-plane (see \eqref{eq:dS-folded}). Since the weights are analytic in the right half-plane and on the imaginary axis, away from $\omega=0$, the same applies to $\T$, apart from poles at the harmonics of positive frequency. The entire construction can therefore be folded onto ${\rm Re}\,\omega>0$, away from the cut, as we discuss below. \vskip 4pt

\subsection{The tail map}
\label{sec:tail}

The bound tail is proportional to the sum of the radiated energies at the harmonics weighted with
$\log|\omega|$, and the difference of the two continued scattering tails to the integral of the
difference of the continued spectra \eqref{eq:contspec-intro} with the same weight, see
\eqref{eq:dS}~\cite{Damour:2014jta,Galley:2015kus,Cho:2021arx}. From
\eqref{eq:T-intro}-\eqref{eq:line}, both are given by the same function $\T$. Hence, provided the argument that led to \eqref{eq:T-identity} can be carried over to these weights, we arrive at the B2B map: 
\begin{equation}
 \delta S_r^{\rm hyp}(E,J)-\delta S_r^{\rm hyp}(E,-J)=\delta S_r^{\rm ell}+\Pl,
 \qquad
 \Pl=2G\M\int_0^\infty\dd\xi\;\T(-\ii\xi).
 \label{eq:P-T-intro}
\end{equation}
The expression in $\Pl$ is therefore that of \eqref{eq:P-intro}. Adding the local part
of the radial action, which obeys the linear map, gives us the final form of the full B2B correspondence in \eqref{eq:map}.
\begin{figure}[t]
\centering
\begin{tikzpicture}[>=Stealth,font=\footnotesize,scale=0.72]
\begin{scope}
\node at(3.2,4.0){(a) the bound action};
\draw[gray,->](-1.9,0)--(5.4,0)node[right]{$\mathrm{Re}\,\omega$};
\draw[gray,->](0,-3.1)--(0,3.2)node[above]{$\mathrm{Im}\,\omega$};
\draw[black!65,thick](0,0)\foreach \i in {1,...,17}{--({-0.1*\i},{isodd(\i)?0.09:-0.09})}--(-1.8,0);
\foreach \x in {-0.6,-1.3}{\draw[rem,thick](\x-.1,-.13)--(\x+.1,.13);\draw[rem,thick](\x-.1,.13)--(\x+.1,-.13);}
\node[black!65]at(-1.0,-.5){cut};
\foreach \x in {1,2,3,4}{\draw[rem,thick](\x-.09,-.09)--(\x+.09,.09);\draw[rem,thick](\x-.09,.09)--(\x+.09,-.09);}
\node[rem]at(4.55,.55){$\omega_{km}$};
\draw[bound,thick,arr](.45,-.22)--(4.8,-.22);
\draw[bound,thick,arr](4.8,.22)--(.45,.22);
\draw[bound,thick](.45,-.22)arc(225:135:.31);
\draw[routea,very thick,arr](.34,-.2)--(.34,-2.9);
\draw[routea,very thick,arr](.34,2.9)--(.34,.2);
\draw[->,gray!70,thick](3.3,-.4)arc(-8:-70:2.9);
\draw[->,gray!70,thick](3.3,.4)arc(8:70:2.9);
\node[routea,right]at(.45,1.35){$\log\xi+\frac{\ii\pi}{2}$};
\node[routea,right]at(.45,-1.35){$\log\xi-\frac{\ii\pi}{2}$};
\fill[routea](0,2.4)circle(2.2pt)node[left]{$\ii\xi$};
\fill[routea](0,-2.4)circle(2.2pt)node[left]{$-\ii\xi$};
\end{scope}
\begin{scope}[xshift=10.4cm]
\node at(.45,4.0){(b) the scattering action};
\draw[gray,->](-2.7,0)--(2.95,0)node[right]{$\mathrm{Re}\,\omega$};
\draw[gray,->](0,-.55)--(0,3.2)node[above]{$\mathrm{Im}\,\omega$};
\draw[routeb,thick,dashed,arr](0,0)--(2.65,0)node[below] {physical};
\draw[routeb,thick,dashed,arr](0,0)--(103:2.55);
\draw[routeb,very thick,arr](0,0)--(0,2.7)node[above right]{$\ii\xi$};
\draw[routeb,thick,->](103:1.85)arc(103:90:1.85);
\end{scope}
\end{tikzpicture}
\caption{The frequency contours. (a) On the reference sheet the green contour encloses the
positive-frequency harmonics (red), and its two sides turn onto opposite halves of the imaginary
axis, where $\log\omega=\log\xi\pm\ii\pi/2$. The harmonics at negative frequency lie on the cut of the
weights and of the logarithm. (b) The dashed rays indicate schematically the physical
frequency ray and a direction of decay at the end of the energy route. The arrow shows the
turn at this final energy onto the positive imaginary axis, where the ray stays along the
root-exchanging path of the reflected encounter (see App.~\ref{app:PN}).}
\label{fig:contours}
\end{figure}
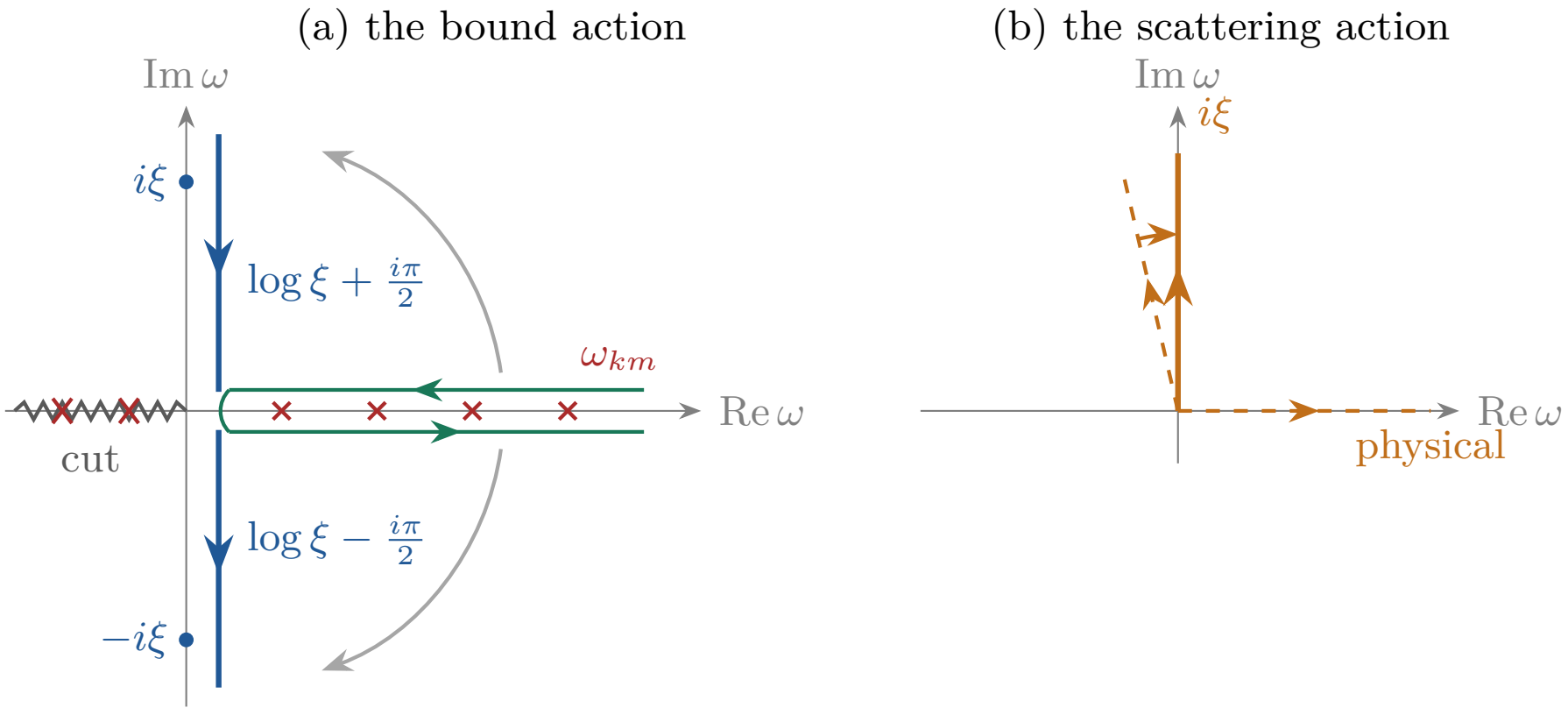
It remains to show that the argument that led to \eqref{eq:T-identity} carries over to the weights
supplied by the waveform. Since these are analytic only away from the negative real axis, we must use the one-sided form of that argument, described at the end of \S\ref{sec:lines}. \vskip 4pt 

Let us start with the bound radial action. In the form in \eqref{eq:dS-folded}, it involves a sum over
the harmonics at positive frequency. Using \eqref{eq:line}, the radiated energies are also given by a loop integral around the poles of $\T$ (green contour in Fig.~\ref{fig:contours}a). To compute the radial action, we thus replace $\log|\omega|$ by $\log\omega$, on the branch that is real at positive frequency and has its cut along the negative real axis, such that it coincides with the cut of the weight. The two sides of the loop can then be rotated onto the two halves of the imaginary axis without crossing any pole, and therefore (blue contour in Fig.~\ref{fig:contours}a)
\begin{equation}
\begin{aligned}
 \delta S_r^{\rm ell}
 &=\frac{2G\M}{\pi}\oint\dd\omega\,\log\omega\;\T(\omega)\\
 &=-\frac{2G\M}{\pi}\left[
 \int_0^{\ii\infty}\dd\omega\,\log\omega\;\T(\omega)
 -\int_0^{-\ii\infty}\dd\omega\,\log\omega\;\T(\omega)\right].
\end{aligned}
 \label{eq:bound-contour}
\end{equation}
Since the two sides turn in opposite directions, the logarithm arrives at the two halves of the
imaginary axis with different values, neither of which is real. As we shall see, this difference is
the origin of the correction.\vskip 4pt

For the scattering action we start from \eqref{eq:dS-folded}, with the spectrum of the
physical encounter integrated over positive real frequencies. The analytic continuation is now the one
discussed in \S\ref{sec:encounters}. The continued spectrum, however, no longer decays along the real axis. In order to ensure convergence, and also to compare with \eqref{eq:bound-contour}, we bring the integral also onto the imaginary axis. To do so, we must follow a direction in which the spectrum decays at large frequency. As the energy changes, this direction changes with it. At the final energy the ray can turn within the sector of decay onto
$\omega=\ii\xi$ with $\xi>0$ (orange contours in Fig.~\ref{fig:contours}b). The reflected encounter follows the same route and can stay on this axis along the
root-exchanging path. We show in App.~\ref{app:PN} why the contours can be taken to infinity
throughout.\vskip 4pt We can now subtract the two spectra on their common ray, with the logarithm
continued from positive real frequency. Using \eqref{eq:T-intro}, we have 
\begin{equation}
 \delta S_r^{\rm hyp}(E,J)-\delta S_r^{\rm hyp}(E,-J)
 =-\frac{2G\M}{\pi}\int_0^{\ii\infty}\dd\omega\,
 \log\omega\,\big[\T(\omega)+\T(-\omega)\big].
 \label{eq:continued-action}
\end{equation}
\vskip 4pt
The two actions are now integrals of the same function along the imaginary axis, and can be compared
term by term. The one with $\T(\omega)$ on the upper half is common to both. It is the
counterpart of $I_+$ in \S\ref{sec:lines}, which dropped out of the difference between the harmonics and the
continuum. In the remaining one, changing $\omega\to-\omega$ in the bound integral puts the two contours
on top of each other, but leaves the logarithm evaluated on opposite sides of the origin along the imaginary axis, where it takes the values $\log(\pm\ii\xi) =\log\xi\pm\frac{\ii\pi}{2}$, with $\xi>0$. The difference between the two actions is therefore the integral of $\T(-\ii\xi)$ times $\ii\pi$, which plays the
role of the pole of the kernel in \S\ref{sec:lines}, and we recover \eqref{eq:P-T-intro}.\vskip 4pt  Since only
this difference enters, the correction depends neither on the renormalization scale nor on the
branch. A common shift $\log\omega\to\log\omega+2\pi\ii N$ leaves $\Pl$ unchanged, and changes the
bound action and the difference of the scattering actions by the same amount, $-4\pi\ii N\,G\M\,\Delta E^{\rm ell}$, which cancels between the two sides of \eqref{eq:P-T-intro}. Finally, returning to the expression in terms of the square of the waveform in \eqref{eq:Eline-square2}, now at
$\omega=-\ii\xi$, we arrive at our final expression,
\begin{equation}
 \Pl=\frac{2G^2\M}{\pi}\sum_{W,\ell m}\varepsilon_W(-1)^\ell\int_0^\infty\dd\xi\;
 \frac{\big[\xi\,T_r\,W^b_{\ell m}(-\ii\xi)\big]^2}{e^{\xi T_r-\ii m\Delta\phi}-1}\,.
 \label{eq:correction}
\end{equation}

\paragraph{Real versus imaginary parts.} The two values of the logarithm also determine how the map is to be read. The bound action is real, whereas the two continued scattering actions and $\Pl$ are complex: the
exterior passages run in imaginary time, and the logarithm picks up the terms $\pm\ii\pi/2$ on
the imaginary axis. The imaginary parts of the scattering difference
and of $\Pl$ must therefore be equal, such that 
\begin{equation}
 S_r^{\rm ell}(E,J)=\mathrm{Re}\Big[S_r^{\rm hyp}(E,J)-S_r^{\rm hyp}(E,-J)\Big]-\mathrm{Re}\,\Pl(E,J).
 \label{eq:map-re}
\end{equation}

The imaginary parts, however, depend on where the map is evaluated. As for the waveform
map~\cite{Kalin:2026mtb}, the contour argument holds on the reference sheet, and physical ellipses are
reached from it at fixed energy, by continuing in the eccentricity from a reference orbit to $0<e<1$ (see App.~\ref{app:PN}). Along this continuation, the integral in \eqref{eq:correction} converges, such that $\Pl$ remains the same expression evaluated at real
eccentricities. The split into real and imaginary parts, however, is not preserved.\vskip 4pt  

To see how this comes about, it is useful to separate the two parts of the logarithm in the scattering
difference \eqref{eq:continued-action}. On the upper half of the imaginary axis we have
$\omega=\ii\xi$ and $\log\omega=\log\xi+\ii\pi/2$, such that
\begin{equation}
\begin{aligned}
 \delta S_r^{\rm hyp}(J)-\delta S_r^{\rm hyp}(-J)
 &=-\frac{2\ii\,G\M}{\pi}\int_0^\infty\dd\xi\,\Big(\log\xi+\frac{\ii\pi}{2}\Big)
 \big[\T(\ii\xi)+\T(-\ii\xi)\big]\\
 &=-\frac{2\ii\,G\M}{\pi}\int_0^\infty\dd\xi\;\log\xi\,\big[\T(\ii\xi)+\T(-\ii\xi)\big]
 -\ii\pi\,G\M\,\Delta E^{\rm ell}.
\end{aligned}
 \label{eq:hyp-split}
\end{equation}
In the second line the constant $\ii\pi/2$ multiplies the integral of $\T(\ii\xi)+\T(-\ii\xi)$
alone, which is proportional to the radiated energy.\footnote{\label{foot7}Dropping $\log\omega$ in the same contour integral gives
the difference of the two radiated energies. This is $\Delta E^{\rm ell}$ by the linear
B2B relation~\cite{Cho:2021arx}. Folding the spectrum in \eqref{eq:T-intro} onto positive
frequencies gives a factor of two, so on the common ray $\omega=\ii\xi$ we have
\begin{equation}
 \Delta E^{\rm ell}
 =\frac{\ii}{\pi}\int_0^\infty\dd\xi\,\big[\T(\ii\xi)+\T(-\ii\xi)\big].
 \label{eq:DE-axis}
\end{equation}
}
The last term of \eqref{eq:hyp-split} is the well-known imaginary part of the continued tail action~\cite{Cho:2021arx}. The factor of one half in $\ii\pi/2$ is best understood in the complete radial action, with
the local part included. In the tail alone the logarithm of the frequency involves the impact parameter,
through the scale $p_\infty/b$ of the encounter. Its dependence on $b$, however, is compensated by the
logarithm of the separation in the local part, just as the pole and the renormalization scale that split the two terms cancel in the sum \cite{Cho:2021arx}. What
survives in the sum is the logarithm of the velocity, $p_\infty=\sqrt{\gamma^2-1}$ with
$\gamma=(E^2-m_1^2-m_2^2)/(2m_1m_2)$, e.g.~\cite{Dlapa:2022lmu},
\begin{equation}
 S_r^{\rm hyp}(\pm J)=-2G\M\,\Delta E^{\rm hyp}(\pm J)\,\log p_\infty+\cdots\,.
 \label{eq:full-log}
\end{equation}
The angular momentum no longer appears in the logarithm, so that the root-exchanging path $J\to e^{\ii\pi}J$ of the reflected
encounter leaves it untouched, whereas along the energy route we have in
both terms $p_\infty\to e^{\ii\pi/2} s$, with $s^2 \equiv 1-\gamma^2 >0$ the bound continuation parameter introduced in \cite{Kalin:2026mtb}. Hence, by the linear map for the radiated energy,
\begin{equation}
\begin{aligned}
 S_r^{\rm hyp}(J)-S_r^{\rm hyp}(-J)
 &\to-2G\M\,\Big[\Delta E^{\rm hyp}(J)-\Delta E^{\rm hyp}(-J)\Big]
 \Big[\log s+\frac{\ii\pi}{2}\Big]+\cdots\\
 &=-2G\M\,\Delta E^{\rm ell}\,\Big[\log s+\frac{\ii\pi}{2}\Big]+\cdots\,,
\end{aligned}
 \label{eq:full-log-cont}
\end{equation}
which illustrates the origin of the last term in \eqref{eq:hyp-split}. This is the imaginary part that the correction must cancel.\vskip 4pt

Whether this is the entire imaginary part depends on the first term of \eqref{eq:hyp-split}. It is real
if $\T(\ii\xi)+\T(-\ii\xi)$ is purely imaginary for every $\xi$. On the reference sheet ($X>1$)
this is indeed the case. The energy and the
angular momentum are real, whereas the two turning points are complex conjugates of each other,
$r_+=r_-^*$. The complex conjugate of the continued orbit is then again a solution of the same equations
of motion. It is the same orbit, but half a period later. For the waveform this has two consequences.
Conjugation exchanges the mode with its partner, as it does on a real orbit, and takes $\omega$ into
$\omega^*$, while the shift by half a period multiplies it by $e^{\ii\Theta_m(-\ii\xi)/2}$. Using
\eqref{eq:time-reversal}, we have
\begin{equation}
 W^b_{\ell m}(-\ii\xi)=\varepsilon_W(-1)^\ell\,e^{\ii\Theta_m(-\ii\xi)/2}\;
 W^b_{\ell m}(\ii\xi)^*,
 \qquad(X>1)\,,
 \label{eq:conj-W}
\end{equation}
and, squaring,
\begin{equation}
 E^W_{\ell m}(\ii\xi)^*=e^{-\ii\Theta_m(-\ii\xi)}\,E^W_{\ell m}(-\ii\xi)\,.
 \label{eq:conj-parts}
\end{equation}
This phase cancels against the conjugate of the denominator in \eqref{eq:T-intro}, 
and therefore
\begin{equation}
 \T(\ii\xi)^*=-\T(-\ii\xi).
 \label{eq:conj}
\end{equation}
The first term of
\eqref{eq:hyp-split} is then real, and the logarithm is the only source of an imaginary part. Since the
bound action is real, we have
\begin{equation}
 \mathrm{Im}\,\Pl
 =2G\M\int_0^\infty\dd\xi\,\mathrm{Im}\,\T(-\ii\xi)
 =-\pi G\M\,\Delta E^{\rm ell}, \quad (X>1)\,,
 \label{eq:ImP}
\end{equation}
which follows also directly from \eqref{eq:conj} and \eqref{eq:DE-axis}.\vskip 4pt

On a physical ellipse this is no longer the case. Both turning points are real, and conjugation maps the
orbit onto itself, without the shift of half a period. The phase in \eqref{eq:conj-parts} is then absent,
$E^W_{\ell m}(\ii\xi)^*=E^W_{\ell m}(-\ii\xi)$, so that
\eqref{eq:conj} is lost. In this case, the imaginary part of $\Pl$ follows from the lower side of the loop in
\eqref{eq:bound-contour}, with a constant in place of the logarithm. Just below the real axis each harmonic
contributes $\ii\pi$ times its residue, $-\pi E^W_{\ell m,k}$, and the rest is a principal value whose real
part is the continuum $\frac{T_r}{2}\sum_{W,\ell m}\int_0^\infty\dd\omega\,E^W_{\ell m}$. Rotated onto the negative imaginary axis, this real part becomes the imaginary part of the Planck integral, and we find
\begin{equation}
 \mathrm{Im}\,\Pl=-\pi G\M\,\bigg[\Delta E^{\rm ell}
 -\frac{T_r}{\pi}\sum_{W,\ell m}\int_0^\infty\dd\omega\;E^W_{\ell m}(\omega)\bigg],
 \quad (0<e<1)\,.
 \label{eq:ImP-ellipse}
\end{equation}
The first term is the same as on the reference sheet. The second is the energy that the same weights
would carry if the frequency were continuous (the ``1'' of \eqref{eq:planck-heur}), and the two approach
each other for a large number of harmonics. In all cases the same imaginary
part is carried by the continued scattering, such that the bound radial action is real.

\paragraph{Imaginary frequency.} The correction in \eqref{eq:correction} asks for the bound waveform at an
imaginary frequency. It is convenient to work with the
time derivative of the mode, whose waveform in frequency space is simply $-\ii\omega\,W^b_{\ell m}$, and to define
\begin{equation}
 \mathcal D^W_{\ell m}(\xi)\equiv-\xi\,T_r\,W^b_{\ell m}(-\ii\xi)\,,
 \label{eq:D-def}
\end{equation}
so that the integrand of \eqref{eq:correction} becomes $\varepsilon_W(-1)^\ell\,[\mathcal D^W_{\ell m}]^2$
times the Planck factor.\vskip 4pt Not only is the derivative the natural object in which the flux \eqref{eq:flux} and the energies of the harmonics \eqref{eq:Ek} are
written, it is also much better behaved at infinite separation. On a physical
ellipse the Fourier phase suppresses the distant part of one of the exterior
passages at real frequencies, whereas at imaginary frequencies it oscillates. The Fourier transform then converges only if the integrand itself decays at infinite separation. For the scattering side the modes do not, since they approach constants set by the asymptotic velocities, whereas their time derivatives fall off as the inverse square of the distance.\vskip 4pt

The calculation of $\mathcal D^W_{\ell m}$ follows the same steps as before. The transforms of the encounter are continued
in the energy and in the angular momentum at a fixed positive frequency, and only then is the frequency turned to $-\ii\xi$ through the region where $W^b_{\ell m}$ is analytic (see App.~\ref{app:PN}). The result is the derivative of the combination in
\eqref{eq:Wpm-intro} at an imaginary frequency:
\begin{equation}
 \mathcal D^W_{\ell m}(\xi)=-\xi\,\Big[S_{\rm peri}(-\ii\xi)
 -(-1)^\ell\,e^{(\xi T_r-\ii m\Delta\phi)/2}\,S_{\rm apo}(-\ii\xi)\Big].
 \label{eq:D-enc}
\end{equation}
At the harmonics the two encounters enter with the relative sign $(-1)^{\ell+k}$. At an
imaginary frequency the delay is no longer a phase, but the factor $e^{(\xi T_r-\ii m\Delta\phi)/2}$,
whose modulus grows as $e^{\xi T_r/2}$, the counterpart of the weights of the earlier periods that produced the Planck factor in
\S\ref{sec:planck}. It enters the correction squared, such that the Planck factor compensates~it.\vskip 4pt

Two remarks are in order before we apply the map. The first concerns the phase of the waveform.
Unlike the Fourier coefficients at the harmonics, which are real or imaginary, $\mathcal D^W_{\ell m}$
is in general neither, and it enters \eqref{eq:correction} through its square, not through its modulus,
which is not analytic. Its phase must therefore be kept: through \eqref{eq:conj-W} it produces
\eqref{eq:ImP}, while on a physical ellipse, where the half period is absent,
$W^b_{\ell m}(-\ii\xi)=\varepsilon_W(-1)^\ell\,W^b_{\ell m}(\ii\xi)^*$ gives \eqref{eq:ImP-ellipse}. In
either case the relation can be tested on the continued waveform before any integral over the frequency
is performed.\vskip 4pt

The second remark concerns the origin of time. The square in \eqref{eq:correction} relies on the clock
starting at closest approach, which is the convention of the B2B map, but not necessarily that of the
available scattering waveforms. A shift of the clock multiplies the two continuations in
\eqref{eq:Wpm-intro} by the same factor, which drops out of the product of a mode and its partner. In
that case one can use the first representation of \S\ref{sec:modes} instead,
\begin{equation}
 \Pl=\frac{2G^2\M}{\pi}\,T_r^2\sum_{W,\ell m}\sigma^W_m\int_0^\infty\dd\xi\;\xi^2\;
 \frac{W^b_{{\rm in},\ell m}(-\ii\xi)\;W^b_{{\rm out},\ell,-m}(\ii\xi)}{e^{\xi T_r-\ii m\Delta\phi}-1}\,,
 \label{eq:correction-product}
\end{equation}
which holds for any origin of the clock.\vskip 4pt

This completes the construction of the map. The bound tail action follows from the scattering data in
two pieces. The first is the difference of the two continued scattering actions, as in the linear
map. The second is the correction in \eqref{eq:correction}, which requires a single function for each mode:
the frequency-domain waveform of the encounter, continued exactly as for the waveform map and evaluated
on the negative imaginary axis. The only other input is conservative, namely the period $T_r$ and the
periastron advance $\Korb\equiv \Omega_\phi/\Omega_r$, which enters the Planck factor through $\Delta\phi=2\pi\Korb$,
both supplied by the local B2B map. The
conditions under which these continuations can be carried out are discussed in App.~\ref{app:PN}.

\section{Applications}
\label{sec:applications}

The map becomes especially transparent in explicit examples. The tail actions in \eqref{eq:dS} are
not known in closed form, already at leading PN order. They are usually computed at large angular
momentum for the scattering encounter, or at small eccentricity for the bound orbit, and neither
expansion extends naturally into the regime of the other. We work instead with the complete
expressions, and show how the continuation and the correction $\Pl$ operate on them. In what
follows we study the Newtonian waveform, which gives the tail at 4PN order, its 1PN correction, where the
precession enters, and the tail at 1SF through relative 3PN order. We return in
\S\ref{sec:conclusions} to the use of PM-truncated data. Further details are
given in the appendices.

\subsection{Newtonian waveforms: the 4PN tail}
\label{sec:hamiltonian}

At leading PN order only the mass quadrupole radiates and the orbit does not precess,
$\Delta\phi=2\pi$. The denominator in \eqref{eq:correction} then depends only on
the radial period $T_r$. To obtain its numerator we need the three quadrupole modes.

\paragraph{The scattering waveform.}\label{sec:from-scattering} We begin with the
Newtonian scattering waveform of \cite{Kalin:2026mtb}. For the mode $U_{22}$ the
transform is a sum of modified Bessel functions,
\begin{equation}
 S^U_{22}(\omega)=-\sqrt{\frac\pi5}\,\frac{\mu\,a_s^2\,\omega^2}{n_s}\;e^{\pi\alpha/2}
 \sum_{n=-3}^{3}c_n(e,X)\;\ii^{\,n}K_{n-\ii\alpha}(\alpha e)\,,
 \label{eq:newton-S22}
\end{equation}
with $a_s=GM/p_\infty^2$, $n_s=p_\infty^3/GM$, $\alpha=\omega/n_s$, with the $c_n$ coefficients given in \cite{Kalin:2026mtb}.  We work on the reference sheet first, where $X=j\sqrt\epsilon>1$ at Newtonian order and $e=\ii\sqrt{X^2-1}$ is imaginary.
The reflected mode, $U_{2,-2}$, has the same form with $c_n\to c_{-n}$ while, at positive frequency,
$S^U_{20}=-\sqrt{8\pi/15}\,\mu\,a_s^2n_s\,e^{\pi\alpha/2}K_{\ii\alpha}(\alpha e)$.

\paragraph{B2B waveform map.} We continue along the energy route at fixed
$J$ and $\omega$ and, for the reflected mode, along the subsequent root-exchanging path, $J\to e^{\ii\pi}J$, following the
order and the argument of the Bessel functions as in \cite{Kalin:2026mtb}. At the end of the two routes we
find
\begin{equation}
\begin{aligned}
 S_{\rm peri}&=-\frac{\ii N_\lambda}{\pi}\sum_{n=-3}^{3}c_n(e,X)\;\ii^{\,\lambda+n}K_{\lambda+n}\big(z\,e^{-\ii\pi}\big),\\
 S_{\rm apo}&=-\frac{\ii N_\lambda}{\pi}\sum_{n=-3}^{3}(-1)^n\,c_n(e,X)\;\ii^{\,\lambda+n}K_{\lambda+n}(z)\,,
\end{aligned}
 \label{eq:newton-routes}
\end{equation}
where
\begin{equation}
 \lambda\equiv\frac{\omega}{\Omega_r},\qquad \Omega_r=\frac{\epsilon^{3/2}}{GM},\qquad z\equiv\lambda\sqrt{X^2-1}=-\ii\,\lambda\,e,\qquad
 N_\lambda\equiv\pi\sqrt{\frac\pi5}\,\frac{\mu\,GM}{\sqrt\epsilon}\,\lambda^2 .
 \label{eq:newton-endpoint}
\end{equation}
To simplify notation, we use $\Omega_r$ and $T_r=2\pi/\Omega_r$ for the Newtonian values (denoted by $\Omega_{r,N}$ and $T_{r,N}$
in \cite{Kalin:2026mtb}). The two transforms differ in the branch of the argument: the energy route leaves it on the lower side of the cut of $K$, and the root-exchanging path brings it back to the positive real axis. Notice that the
frequency is still generic, so that $\lambda$ is continuous, which introduces an overall phase
$\ii^{\,\lambda+n}= e^{\ii\pi(\lambda+n)/2}$ \cite{Kalin:2026mtb}.

\paragraph{Bound waveform for generic frequency.} On the harmonic frequency, the two transforms are combined with the
relative sign $(-1)^p$, which removes the functions $K$ common to both. Away from the harmonics the sign is
replaced by the phase of half a period in \eqref{eq:Wpm-intro}, which for the Newtonian quadrupole
is $(-1)^\ell e^{\ii\Theta_2/2}=e^{\ii\pi\lambda}$. Using the same Bessel identities employed in \cite{Kalin:2026mtb} (see, e.g.,~\cite{DLMF}) we have
\begin{equation}
 K_\rho\big(z\,e^{-\ii\pi}\big)=e^{\ii\pi\rho}K_\rho(z)+\ii\pi\,I_\rho(z),\qquad
 \ii^{\,\rho}I_\rho(z)=J_\rho(\ii z),
 \label{eq:newton-connection}
\end{equation}
so that the $K$ functions cancel once again, term by term, at all frequencies. Hence, we find
\begin{equation}
 T_r\,U^b_{22}(\omega)=S_{\rm peri}-e^{\ii\pi\lambda}S_{\rm apo}=N_\lambda\sum_{n=-3}^{3}c_n(e,X)\,J_{\lambda+n}(\lambda e)\,.
 \label{eq:newton-Ub}
\end{equation}
This is the extended B2B relation of \cite{Kalin:2026mtb}, which then becomes the
function $W^b(\omega)$ in \eqref{eq:Eline-square}.\vskip 4pt The other two modes follow in the same way.  For $m=0$ the clock factor $e^{\pi\alpha/2}$ continues to $\ii^\lambda$ on both routes,
so that the two sums in \eqref{eq:newton-routes} are replaced by
$-\sqrt{8/3}\,\ii^\lambda K_\lambda(z e^{-\ii\pi})/\lambda^2$ and $-\sqrt{8/3}\,\ii^\lambda K_\lambda(z)/\lambda^2$,
respectively, and this common phase converts $I_\lambda(z)$ into $J_\lambda(\ii z)$, yielding
\begin{equation}
 T_r\,U^b_{2,-2}(\omega)=N_\lambda\sum_{n=-3}^{3}c_n(e,-X)\,J_{\lambda+n}(\lambda e)\,,\qquad
 T_r\,U^b_{20}(\omega)=-\sqrt{\frac83}\,\frac{N_\lambda}{\lambda^2}\,J_\lambda(\lambda e)\,.
 \label{eq:newton-Ub-other}
\end{equation}
Since $J_\rho(x)$ is $(x/2)^\rho$ times an entire function of $\rho$ and $x$, these waveforms are
analytic in the plane cut along the negative real axis of $\lambda$, and a full turn around the origin
multiplies them by $e^{2\pi\ii\lambda}$, as anticipated in \S\ref{sec:encounters}. They are needed only in
this cut plane, on the imaginary axis and at the harmonics of positive frequency.

\paragraph{The correction.}\label{sec:closed}\label{sec:newton-T} The correction
in \eqref{eq:correction} requires the squares of these waveforms. Using the known relations for 
Bessel functions, the sums in \eqref{eq:newton-Ub} and \eqref{eq:newton-Ub-other} reduce to
\begin{equation}
\begin{aligned}
& \sum_{n=-3}^{3}c_n(e,\pm X)\,J_{\lambda+n}(\lambda e)=-\frac1\lambda\,\big[\mathfrak a_\lambda\pm X\,\mathfrak b_\lambda\big],\\
& \mathfrak a_\lambda \equiv J_{\lambda-2}-2eJ_{\lambda-1}+\tfrac2\lambda J_\lambda+2eJ_{\lambda+1}-J_{\lambda+2}\,,\quad
 \mathfrak b_\lambda\equiv J_{\lambda-2}-2J_\lambda+J_{\lambda+2}\,,
\end{aligned}
 \label{eq:newton-ab}
\end{equation}
where $J_\rho \equiv J_\rho(\lambda e)$. Inserting these expressions in \eqref{eq:Eline-square}, the terms linear in $X$
cancel between the modes with $m=\pm2$, and with $X^2=1-e^2$ the three modes add up to a single function
of the frequency. Writing the energy of each mode as $E^U_{2m}=\frac12E_0\,g_m(\lambda,e)$, we have
\begin{equation}
 E_{\rm line}(\lambda)\equiv2\sum_mE^U_{2m}=E_0\,g(\lambda,e),
 \qquad g=\sum_mg_m\,,
 \qquad
 E_0\equiv\frac{64\pi}{5}\,\frac{\mu^2}{M}\,\epsilon^{7/2},
 \label{eq:E0}
\end{equation}
and
\begin{equation}
 g(\lambda,e)=\frac{\lambda^4}{32}\,\bigg[\mathfrak a_\lambda^2+(1-e^2)\,\mathfrak b_\lambda^2
 +\frac{4}{3\lambda^2}\,J_\lambda^2\bigg]\,.
 \label{eq:g}
\end{equation}
Introducing  $y=\xi/\,\Omega_r$, and performing a change of variables we have for the correction: 
\begin{equation}
 \Pl=-2\pi G\M\int_0^\infty\dd y\,
 \frac{E_{\rm line}(-\ii y)}{e^{2\pi y}-1}\,.
 \label{eq:newton-correction}
\end{equation}
This expression is derived on the reference sheet, where the eccentricity is imaginary. At
$\lambda=\pm\ii y$ the Bessel functions in \eqref{eq:g} then have real arguments of opposite sign and
complex conjugate orders, such that
$[E_{\rm line}(\ii y)]^*=e^{-2\pi y}E_{\rm line}(-\ii y)$, in agreement with \eqref{eq:conj-parts}. Hence, as in \eqref{eq:ImP},
\begin{equation} \mathrm{Im}\,\Pl=-\pi G\M\,\Delta E^{\rm ell}. \label{eq:ImP2}\end{equation} 
We return to its continuation to real eccentricities below.

\paragraph{The scattering actions.}\label{sec:abel-plana} Let us turn now to the scattering side of the
map. From \eqref{eq:dEdw} and \eqref{eq:dS-folded}, the tail action of the encounter takes the form,\footnote{Here we used that, with the origin of time at closest approach, the transforms of the quadrupole are
real such that the modulus squared agrees with just the
square,  see \eqref{eq:product} and \eqref{eq:TR-partner}.}
\begin{equation}
 \delta S_r^{\rm hyp}(E,J)=-\frac{2G^2\M}{\pi^2}\sum_{m}\int_0^\infty\dd\omega\;\omega^2\,\log\omega\;
 \big[S^U_{2m}(\omega)\big]^2\,.
 \label{eq:newton-hyp-action}
\end{equation}
We continue \eqref{eq:newton-hyp-action} as we did for the waveform. Along the energy route each
transform turns into $S_{\rm peri}$, whereas for the reflected encounter, after the root-exchanging path
and relabelling $m\to-m$ in the sum, it turns into $S_{\rm apo}$.\vskip 4pt

On the reference sheet, the continued spectrum grows at large positive real frequency.
For the action we follow the ray of Fig.~\ref{fig:contours}b. Measuring frequency in units of
$\Omega_r$, we have on the scattering side of the map: 
\begin{equation}
 \delta S_r^{\rm hyp}(J)-\delta S_r^{\rm hyp}(-J)=-\frac{2G^2\M\Omega^3_r}{\pi^2}\sum_m\int_0^{\ii\infty}\dd\lambda\;
 \lambda^2\,\log\lambda\;\Big[S_{\rm peri}^2-S_{\rm apo}^2\Big]_{2m}\,\,.
 \label{eq:newton-hyp-cont}
\end{equation}
As we shall see, this expression is complex. On the contour the logarithm carries the constant $\ii\pi/2$, which multiplies the same integral without the logarithm, corresponding to the radiated energy. As we show below, on
the reference sheet, this is the entire imaginary part of the continued scattering action,
$-\pi G\M\,\Delta E^{\rm ell}$ as in \eqref{eq:hyp-split}. As expected, it is equal to that of the correction in \eqref{eq:ImP2}.

\paragraph{Bound action from the B2B map.} The origin of the correction, $\Pl$, can be seen directly by expressing the scattering difference in \eqref{eq:newton-hyp-cont} in terms of the same function that enters
\eqref{eq:newton-correction}. For this purpose it is convenient to use both waveforms in \eqref{eq:Wpm-intro}.
Their half-period phases are $e^{\ii\pi\lambda}$ and $e^{-\ii\pi\lambda}$, so that the
cross terms in their squares cancel in the combination
\begin{equation}
 \left[S_{\rm peri}^2-S_{\rm apo}^2\right]_{2m}=T_r^2\,\bigg[\frac{\big(U^b_{{\rm in},2m}\big)^2}{1-e^{2\pi\ii\lambda}}
 +\frac{\big(U^b_{{\rm out},2m}\big)^2}{1-e^{-2\pi\ii\lambda}}\bigg]\,.
 \label{eq:newton-combine}
\end{equation}
Summing over $m$, \eqref{eq:newton-hyp-cont} becomes
\begin{equation}
 -\frac{\delta S_r^{\rm hyp}(J)-\delta S_r^{\rm hyp}(-J)}{2G\M}
 =\int_0^{\ii\infty}\dd\lambda\;\log\lambda\;\bigg[\frac{E_{\rm line}(\lambda)}{1-e^{2\pi\ii\lambda}}
 +\frac{E_{\rm line}(-\lambda)}{1-e^{-2\pi\ii\lambda}}\bigg]\,\,,
 \label{eq:AP-scatt}
\end{equation}
where we used the partner relations:
\begin{equation}
 \frac{G}{\pi}\,T_r\,\omega^2\sum_m\big[U^b_{{\rm in},2m}(\omega)\big]^2=\frac12\,E_{\rm line}(\lambda)\,,
 \qquad
 U^b_{{\rm out},2m}(\omega)=(-1)^m\,U^b_{{\rm in},2,-m}(-\omega)\,,
\end{equation}
with the second one following from \eqref{eq:time-reversal}. As anticipated in the general structure unveiled in the map, upon squaring and summing over $m$, the outgoing waveform becomes the same function evaluated at $-\lambda$.\vskip 4pt

In \eqref{eq:AP-scatt} the contour is the positive imaginary axis. Setting $\lambda=\ii y$, with
$\log\lambda=\log y+\ii\pi/2$ in both terms, we have
\begin{equation}
 -\frac{\delta S_r^{\rm hyp}(J)-\delta S_r^{\rm hyp}(-J)}{2G\M}
 =\ii\int_0^{\infty}\dd y\,\Big(\log y+\frac{\ii\pi}{2}\Big)\,
 \bigg[\frac{E_{\rm line}(\ii y)}{1-e^{-2\pi y}}+\frac{E_{\rm line}(-\ii y)}{1-e^{2\pi y}}\bigg]\,.
 \label{eq:AP-halves}
\end{equation}
As we argued before, the bracket is purely imaginary, such that the term proportional to $\log y$ is real.
In the bracket, the first term is the function $E_{\rm line}(\lambda)\log\lambda/(1-e^{2\pi\ii\lambda})$ on the upper half
of the imaginary axis, $\lambda=\ii y$. The second term involves the same combination,
$E_{\rm line}(\lambda)/(1-e^{2\pi\ii\lambda})$, on the lower half, $\lambda=-\ii y$. There, however,
$\log\lambda=\log y-\ii\pi/2$, whereas the second term carries the opposite phase. We write
\begin{equation}
 \log y+\frac{\ii\pi}{2}=\Big(\log y-\frac{\ii\pi}{2}\Big)+\ii\pi\,,
 \label{eq:newton-log-jump}
\end{equation}
such that the second term in \eqref{eq:AP-halves} splits into two pieces,
\begin{equation}
\begin{aligned}
 \ii\int_0^{\infty}\dd y\,\Big(\log y+\frac{\ii\pi}{2}\Big)\frac{E_{\rm line}(-\ii y)}{1-e^{2\pi y}}
 &=\ii\int_0^{\infty}\dd y\,\Big(\log y-\frac{\ii\pi}{2}\Big)\frac{E_{\rm line}(-\ii y)}{1-e^{2\pi y}}
 +\pi\int_0^{\infty}\dd y\,\frac{E_{\rm line}(-\ii y)}{e^{2\pi y}-1}\\
 &=\int_{-\ii\infty}^{0}\dd\lambda\;\frac{E_{\rm line}(\lambda)\,\log\lambda}{1-e^{2\pi\ii\lambda}}
 -\frac{\Pl}{2G\M}\,.
\end{aligned}
 \label{eq:AP-split}
\end{equation}
The first piece extends the first term of \eqref{eq:AP-halves} to the lower half of the axis, now with
the same function $\log\lambda$ on both halves. The second piece carries no logarithm, and we recognize in
it the correction in \eqref{eq:newton-correction}. Putting the pieces
together, the difference of the continued scattering actions is
\begin{equation}
 -\frac{\delta S_r^{\rm hyp}(J)-\delta S_r^{\rm hyp}(-J)}{2G\M}
 =\int_{-\ii\infty}^{\ii\infty}\dd\lambda\;\frac{E_{\rm line}(\lambda)\,\log\lambda}{1-e^{2\pi\ii\lambda}}
 -\frac{\Pl}{2G\M}\,.
 \label{eq:AP-bound}
\end{equation}
According to the map \eqref{eq:P-T-intro}, the bound action is obtained by subtracting the correction
from the scattering difference. The last term in \eqref{eq:AP-bound} then cancels, and we are left with
a single integral along the entire imaginary axis,
\begin{equation}
 \frac{\delta S_r^{\rm ell}}{2G\M}
 =-\int_{-\ii\infty}^{\ii\infty}\dd\lambda\;\frac{E_{\rm line}(\lambda)\,\log\lambda}{1-e^{2\pi\ii\lambda}}\,.
 \label{eq:AP-axis}
\end{equation}
We first evaluate this integral on the reference sheet where, for small enough $|e|$, the exponential decay at large
frequency allows us to close the contour to the right (see App.~\ref{app:PN}).\footnote{This is the same step as in the evaluation of Matsubara sums in thermal field theory~\cite{Kapusta:2006pm,Laine:2016hma}, with the two axes exchanged (see \S\ref{sec:planck}). There the Bose factor has poles at the Matsubara frequencies on the imaginary axis, the large arcs are drawn between them, and the sum turns into an integral over real energies. Here the poles of the Planck factor are the harmonics on the real axis, and the integral along the imaginary axis closes on them.} The singularities are the poles of the denominator at $\lambda=p$,
with $p=1,2,\ldots$, near which $1-e^{2\pi\ii\lambda}\simeq-2\pi\ii\,(\lambda-p)$. Each pole thus
contributes $E_{\rm line}(p)\log p$, and, with the frequency in the logarithm measured in units of
$\Omega_r$, we arrive at
\begin{equation}
 \frac{\delta S_r^{\rm ell}}{2G\M}=-\sum_{p\geq1}E_{\rm line}(p)\,\log p\,.
 \label{eq:newton-poles}
\end{equation}
At the poles the Bessel functions in \eqref{eq:g} have integer order, and $E_{\rm line}(p)$ is the
energy radiated in the $p$-th harmonic, as obtained from the waveform map in \cite{Kalin:2026mtb}. We
thus recover the sum over the harmonics at positive frequency in \eqref{eq:dS-folded}, entirely from
scattering data.

\paragraph{Continuation to the ellipse.} So far the eccentricity was imaginary. Before continuing to
real values, let us collect what we found. Combining \eqref{eq:AP-bound} and \eqref{eq:newton-poles},
the difference of the continued scattering actions is
\begin{equation}
 \delta S_r^{\rm hyp}(J)-\delta S_r^{\rm hyp}(-J)=-2G\M\sum_{p\geq1}E_{\rm line}(p)\,\log p\;+\;\Pl\,,
 \label{eq:newton-map-explicit}
\end{equation}
with $\Pl$ given in \eqref{eq:newton-correction}. We now continue each term to $0<e<1$, at fixed energy.
The sum over the harmonics depends on the eccentricity only through $e^2$. It is real for imaginary as
well as for real eccentricities, and on the ellipse it is the bound action. The integral in
\eqref{eq:newton-correction} also converges for real eccentricities, such that $\Pl$ is given by the
same expression. The left-hand side is then defined by this continuation.\vskip 4pt

Since the bound action is real, \eqref{eq:newton-map-explicit} tells us that the scattering difference
and the correction have the same imaginary part on both the reference sheet and the physical ellipse, which cancels in their difference. Its value,
however, is not the same before and after the continuation. On the reference sheet we found
$\mathrm{Im}\,\Pl=-\pi G\M\,\Delta E^{\rm ell}$. On the ellipse, instead, $E_{\rm line}(\lambda)$ is real
at real frequency, such that $E_{\rm line}(-\ii y)=[E_{\rm line}(\ii y)]^*$, and
\eqref{eq:ImP-ellipse} becomes
\begin{equation}
 \mathrm{Im}\,\Pl=-\pi G\M\,\bigg[\sum_{p\geq1}E_{\rm line}(p)-\int_0^\infty\dd\lambda\;E_{\rm line}(\lambda)\bigg]\,.
 \label{eq:ImP-newton}
\end{equation}
The first term is $\Delta E^{\rm ell}$, the sum over the harmonics, and the second is the integral of the
same function over a continuous frequency. The two approach each other when many harmonics
contribute, as for large eccentricities, and the imaginary part of $\Pl$ on the ellipse then becomes
small compared with $G\M\,\Delta E^{\rm ell}$.

\paragraph{Small eccentricity.} The sum over the harmonics in \eqref{eq:newton-poles} converges for any
$0<e<1$, but it is not known in closed form. In the literature, e.g.,~\cite{Bini:2020wpo,Bini:2020hmy}, the bound tail is given as an expansion
at small eccentricity, which is also what we need for the Hamiltonian below. At small argument
$J_{p+n}(pe)=\Ord(e^{|p+n|})$, such that the higher harmonics are suppressed by increasing powers of the
eccentricity. From \eqref{eq:g} we find
\begin{equation}
 E_{\rm line}(p)=E_0\,\frac{(p/2)^{2p}}{[(p-2)!]^2}\;e^{2p-4}\,
 \Big[1-\frac{p^2+4p-2}{2(p-1)}\,e^2+\Ord(e^4)\Big]\,,\qquad p\geq2\,,
 \label{eq:newton-residues}
\end{equation}
Only a finite number of harmonics contributes at each order in $e$, and we find \begin{equation}
\begin{aligned}
 -\frac{\delta S_r^{\rm ell}}{2G\M\,E_0}={}&\log2+\Big(\frac{729}{64}\log3-5\log2\Big)e^2
 +\Big(\frac{823}{6}\log2-\frac{13851}{256}\log3\Big)e^4\\
 &+\Big(\frac{419661}{4096}\log3+\frac{9765625}{36864}\log5-\frac{1943}{3}\log2\Big)e^6\\
 &+\Big(\frac{163093}{72}\log2+\frac{26915409}{32768}\log3-\frac{419921875}{294912}\log5\Big)e^8+\Ord\big(e^{10}\big)\,.
\end{aligned}
 \label{eq:newton-small-e}
\end{equation}
From the scattering side, the various logarithms characteristic of the bound tail originate from evaluating the poles of the Planck factor, whose positions are fixed by the period.

\paragraph{Comparison with the bound calculation.} For bound orbits the tail action is given by the sum
over the harmonics of the energies radiated by the ellipse, weighted with the logarithm of their
frequency~\cite{Damour:2014jta,Galley:2015kus}. At Newtonian order these are the harmonics of Peters and
Mathews~\cite{Peters:1963ux}, which coincide with $E_0\,g(p,e)$. Hence, \eqref{eq:newton-poles} is the
known result for any eccentricity, with the expansion \eqref{eq:newton-small-e} near the circular orbit.

\paragraph{Large angular momentum.}\label{sec:newton-PM}\label{sec:newton-data} At Newtonian order we can also follow the map term by term in the expansion at large angular momentum. That is the regime in which the scattering side is naturally given by its PM expansion. Since this is an expansion in $1/X$, it applies on the reference sheet.  For the encounter we may take the first two terms directly from
the large-eccentricity expansion in~\cite{Bini:2020hmy}.
In their Eq.~(B29), $\delta S_r^{\rm hyp}=-W_1^{\rm tail}$, with $\bar a_r=p_\infty^{-2}$
and $e_r^2=1+p_\infty^2j^2$ at Newtonian order. In our variables this gives
\begin{equation}
 \frac{\delta S_r^{\rm hyp}}{G{\cal M}\mu}=\frac{2\pi\nu}{15}\,\frac{p_\infty^4}{j^3}\,
 \Big[37\log\frac{4j}{p_\infty^2}-100\Big]
 -\frac{32\,\nu}{135}\,\frac{p_\infty^3}{j^4}\,\Big[139-294\log\frac{j}{4p_\infty^2}\Big]
 +\Ord\big(j^{-5}\big)\,,
 \label{eq:newton-hypPM}
\end{equation}
with the logarithm normalized as $\log\big(2GM\,e^{\gamma_E}|\omega|\big)$~\cite{Dlapa:2024cje,Dlapa:2025biy}. The two terms are of fourth and fifth
order in $G$, respectively, and both feature the logarithm of the frequency scale of the encounter,
$p_\infty/b=p_\infty^2/(GMj)$. Along the energy route $p_\infty\to e^{\ii\pi/2}\sqrt\epsilon$ in both
encounters, whereas the root-exchanging path of the reflected mode takes $j\to e^{\ii\pi}j$. The term of fourth order
is odd in the angular momentum, and it is doubled in the difference. The term of fifth order is even,
such that only its logarithm survives, shifted by $\ii\pi$. Hence,
\begin{equation}
 \frac{\delta S_r^{\rm hyp}(J)-\delta S_r^{\rm hyp}(-J)}{G{\cal M}\mu}
 =\frac{148\pi}{15}\,\frac{\nu\,\epsilon^{2}}{j^3}\,\Big[\log\frac{4j}{\epsilon}-\frac{100}{37}-\frac{\ii\pi}{2}\Big]
 -\frac{3136\pi}{45}\,\frac{\nu\,\epsilon^{3/2}}{j^4}+\cdots\,.
 \label{eq:newton-hypPM-cont}
\end{equation}
The term with $\ii\pi/2$ is the imaginary part anticipated in \eqref{eq:full-log-cont}, proportional to the radiated energy at this order. For the correction, expanding
\eqref{eq:newton-correction} at large $X$ (see App.~\ref{app:G4}), we find
\begin{equation}
 \frac{\Pl}{G{\cal M}\mu}=\frac{32\pi}{45}\,\frac{\nu\,\epsilon^{3}}{j}
 +\frac{148\pi}{15}\,\frac{\nu\,\epsilon^{2}}{j^3}\,\Big[\log\big(8j\sqrt\epsilon\,\big)-\frac{100}{37}-\frac{\ii\pi}{2}\Big]
 +\cdots\,,
 \label{eq:newton-PPM}
\end{equation}
with the same imaginary part, as required by \eqref{eq:ImP}. The difference between the two gives
\begin{equation}
 \frac{\delta S_r^{\rm ell}}{G{\cal M}\mu}=-\frac{32\pi}{45}\,\frac{\nu\,\epsilon^{3}}{j}
 -\frac{148\pi}{15}\,\frac{\nu\,\epsilon^{2}}{j^3}\,\log\big(2GM\Omega_r\big)
 +\cdots\,,
 \label{eq:ellPM}
\end{equation}
with $\Omega_r =\epsilon^{3/2}/(GM)$ at Newtonian order.  At large $j$ the sum over the harmonics no longer converges. The bound radial action in this limit must be understood as the
continuation of \eqref{eq:newton-poles}, with the scale of the logarithm restored. We explicitly show in App.~\ref{app:G4} how, evaluated through the exact integrals \eqref{eq:newton-hyp-cont} and
\eqref{eq:newton-correction}, it agrees with the result in \eqref{eq:ellPM}.\vskip 4pt

At fixed energy and angular momentum, $j=J/(GM\mu)$ scales as $1/G$. The $1/j$ term in
\eqref{eq:ellPM} is therefore of order $G^2$. It comes entirely from $-\Pl$, at frequencies of order
$\Omega_r$ for which the Planck factor is of order one. At order $G^4$ the scattering tail also
contributes. Subtracting \eqref{eq:newton-PPM} from \eqref{eq:newton-hypPM-cont}, the rational
constants cancel and the two logarithms combine into $\log(2GM\Omega_r)$. The frequency of the
encounter is thus replaced by the radial frequency.

\paragraph{Total Hamiltonian at 4PN.}\label{sec:action-to-H} Finally, the map also determines the tail part
of the Hamiltonian. To first order in $H_{\rm tail}$ the radial action changes by
$-T_r\langle H_{\rm tail}\rangle$, with the average taken over one period of the unperturbed
orbit, such that \cite{Bini:2020wpo,Bini:2020hmy}
\begin{equation}
 \big\langle H_{\rm tail}\big\rangle=-\frac{\delta S_r^{\rm ell}}{T_r}\,.
 \label{eq:H-avg}
\end{equation}
Restoring the scale of the logarithm, $\log\big(2GM\,e^{\gamma_E}|\omega|\big)$ as in
\cite{Dlapa:2024cje,Dlapa:2025biy}, adds to \eqref{eq:newton-poles} a multiple of the radiated
energy. At this order $\M=M$ and $2GM E_0/(\mu T_r)=(64/5)\nu a^{-5}$, with $a$ the semi-major axis in units of $GM$, so that
\begin{equation}
 \big\langle\widehat H_{\rm tail}\big\rangle=\frac{64}{5}\,\frac{\nu}{a^5}\,
 \Big[\mathcal L(e)+\Big(\log2+\gamma_E-\frac32\log a\Big)\,\mathcal F(e)\Big]\,,
 \label{eq:H-avg-4PN}
\end{equation}
where $\mathcal L(e)\equiv\sum_{p}g(p,e)\log p$ is the series in \eqref{eq:newton-small-e}, and
$\mathcal F(e)\equiv\sum_{p}g(p,e)=(1+\frac{73}{24}e^2+\frac{37}{96}e^4)/(1-e^2)^{7/2}$ is the radiated
energy in units of $E_0$. Here $\widehat H=H/\mu$, $\widehat r=r/(GM)$ and $\widehat p=|\mathbf p|/\mu$. The term with $\mathcal F$ is proportional to
the average of the Newtonian flux, which in isotropic gauge is represented by
\begin{equation}
 \widehat F_{\rm iso}=\nu\left(\frac{74\,\widehat p^{\,2}}{15\,\widehat r^{\,4}}
 +\frac{22}{15\,\widehat r^{\,5}}\right),
 \qquad
 \big\langle\widehat F_{\rm iso}\big\rangle=\frac{32}{5}\,\frac{\nu}{a^5}\,\mathcal F(e)\,.
 \label{eq:flux-iso}
\end{equation}
The term with $\mathcal L$, on the other hand, contains the logarithms of all the integers, and a
polynomial in $\widehat p^{\,2}$ and $1/\widehat r$ can reproduce it only to a finite order in the
eccentricity~\cite{Dlapa:2024cje}. As in~\cite{Dlapa:2024cje}, we split the Hamiltonian into local and
nonlocal parts, with coefficients $\widehat c_{i\rm(loc)}(\widehat p^{\,2},\nu)$ and
$\widehat c_{i\rm(nloc)}(\widehat p^{\,2},\nu)$ of $1/\widehat r^{\,i}$. The tail is the nonlocal part,
\begin{equation}
 \widehat H_{\rm tail}=\sum_{i=1}^{5}\frac{\widehat c_{i\rm(nloc)}}{\widehat r^{\,i}}
 +\widehat F_{\rm iso}\,\big(2\gamma_E-3\log\widehat r\,\big)\,,\qquad
 \widehat c_{i\rm(nloc)}=\widehat c^{\,\rm 4PN}_{i\rm(nloc)}\,\widehat p^{\,2(5-i)}+\cdots\,,
 \label{eq:H-tail-iso}
\end{equation}
where the dots stand for higher PN orders (\S\ref{sec:5PN}), and the five
$\widehat c^{\,\rm 4PN}_{i\rm(nloc)}$ are fixed by the average in \eqref{eq:H-avg-4PN}. Indeed, on the
Newtonian ellipse $\widehat r=a(1-e\cos u)$, $\widehat p^{\,2}=2/\widehat r-1/a$, and the
time measure supplies a factor $1-e\cos u$. The averages to be matched are thus
\begin{equation}
 a^5\,\Big\langle\frac{\widehat p^{\,2(5-i)}}{\widehat r^{\,i}}\Big\rangle
 =\frac{1}{2\pi}\int_0^{2\pi}\dd u\,\frac{(1+e\cos u)^{5-i}}{(1-e\cos u)^{4}},
 \qquad i=1,\ldots,5.
 \label{eq:averages}
\end{equation}
In the flux term we write $\log\widehat r=\log a+\log(1-e\cos u)$. The terms with $\log a$
and $\gamma_E$ then have the required average by \eqref{eq:flux-iso}. Subtracting the full
flux term from \eqref{eq:H-avg-4PN} leaves $\nu a^{-5}R(e)$ for the polynomial, where
\begin{equation}
 R(e)=\frac{64}{5}\,\Big[\mathcal L(e)+\log2\;\mathcal F(e)\Big]
 +\frac{3}{2\pi}\int_0^{2\pi}\dd u\,\frac{96+74\,e\cos u}{15\,(1-e\cos u)^4}\,\log(1-e\cos u).
 \label{eq:R}
\end{equation}
Only the harmonics through $p=6$ enter through $e^8$. Equating the first five even powers of $e$
in $R(e)$ to those of the averages \eqref{eq:averages} multiplied by the $\widehat c^{\,\rm 4PN}_{i\rm(nloc)}/\nu$
gives five independent equations. Each $\widehat c^{\,\rm 4PN}_{i\rm(nloc)}/\nu$ is a rational number plus
rational multiples of $\log2$, $\log3$ and $\log5$, and we give them in the ancillary file. The polynomial
reproduces $R(e)$ through ${\cal O}(e^8)$. In~order to complete the Hamiltonian we add the local part
of~\cite{Dlapa:2024cje,Dlapa:2025biy}. It contributes $+2\widehat F_{\rm iso}\log\widehat r$ and the 4PN
terms $\widehat c^{\,\rm 4PN}_{i\rm(loc)}\widehat p^{\,2(5-i)}$ of $\widehat c_{i\rm(loc)}$, which we also
include in the ancillary file.
Combining the two logarithms gives, up to the kinetic term,
\begin{equation}
 \widehat H_{\rm 4PN}=\sum_{i=1}^{5}\big(\widehat c^{\,\rm 4PN}_{i\rm(loc)}+\widehat c^{\,\rm 4PN}_{i\rm(nloc)}\big)\,
 \frac{\widehat p^{\,2(5-i)}}{\widehat r^{\,i}}
 -\widehat F_{\rm iso}\,\log\big(\widehat r\,e^{-2\gamma_E}\big)\,.
 \label{eq:H-nloc}
\end{equation}
This is the 4PN Hamiltonian in isotropic gauge through eighth order in the eccentricity. The coefficients
agree with~\cite{Khalil:2022ylj,Dlapa:2024cje,Dlapa:2025biy}. In particular, the static coefficient $\widehat c^{\,\rm 4PN}_{5\rm(loc)}+\widehat c^{\,\rm 4PN}_{5\rm(nloc)}$
agrees with $\widehat c^{\,{\rm 4PN}(e^8)}_{5\rm(loc+nloc)}$ of~\cite{Dlapa:2024cje}: its term linear in
$\nu$ contains $\frac{76645}{12288}\pi^2-\frac{334259}{720}$ together with the logarithms in
$\widehat c^{\,\rm 4PN}_{5\rm(nloc)}$. 

\subsection{Relative 1PN order: the 5PN tail}
\label{sec:5PN}

At Newtonian order the three quadrupole modes have the same harmonic frequencies, and their
weights enter through a single function, $g(\lambda,e)$, in \eqref{eq:g}. At relative 1PN order 
we have $\Korb=1+\epsilon k_1$ and $k_1=3/X^2$ through this order.
The frequency of a harmonic now depends on $m$, so we must follow each mode separately. Besides
the correction to the mass quadrupole we need the mass octupole and current quadrupole on
the Newtonian orbit. The monopole in the tail becomes $\M=M(1-\nu\epsilon/2)$.

\paragraph{Bound waveform.}\label{sec:oct-cur}\label{sec:precession} We start with the scattering
transform of $U_{22}$ in \cite{Kalin:2026mtb} and follow the same two routes as in
\eqref{eq:newton-routes}. After the energy continuation the time eccentricity becomes
$e_t=e+\epsilon\,\delta e_t$, and the radial frequency is shifted by
$\Omega_r=\Omega_{r,N}(1+\epsilon n_1)$, with $n_1=(\nu-15)/8$. Hence, the $z$ variable in
\eqref{eq:newton-routes} becomes $z_t=-\ii\lambda e_t$, with $\lambda=\omega/\Omega_r$.
The two $K$ functions still have arguments $z_t e^{-\ii\pi}$ and $z_t$, respectively.
Precession also enters the $m=2$ phase. Writing the Newtonian angular factor as
$R_0=e^{\ii\phi_N}=(w-\beta)/(1-\beta w)$, with $w=e^v$ in terms of the radial anomaly $v$ (see App.~\ref{app:PN}) and $\beta=e/(1+X)$, the
extra power $R_0^{-2(\Korb-1)}$ supplies $-2\epsilon k_1\log R_0$ at first order.
Combining the energy route
($\mathrm E$) and the reflected route ($\mathrm{EJ}$) with the half-period phase
of \eqref{eq:Wpm-intro} gives, through 1PN order \cite{Kalin:2026mtb}
\begin{equation}
\begin{aligned}
 T_r\,U^b_{22}(\omega)=N_\lambda\,(1+\epsilon n_1)\sum_{n=-3}^{3}\bigg[&(c_n+\epsilon\,\delta c_n)\,J_{\lambda+n}(\lambda e_t)\\
 &-\frac{\epsilon k_1}{\ii\pi}\,c_n\Big(\int_{\rm E}-\int_{\rm EJ}\Big)\frac{\dd w}{w}\;
 w^{\lambda+n}e^{-\frac{\ii z_t}{2}(w-1/w)}\,\log R_0(w)\bigg]\,.
\end{aligned}
 \label{eq:1pn-Ub}
\end{equation}
Here $N_\lambda$ is the Newtonian normalization in \eqref{eq:newton-endpoint}, and $\delta c_n$
includes the 1PN corrections to the orbit and to the source quadrupole. Both terms use the
same Fourier kernel. Without the angular logarithm the difference of the two path integrals is
$2\pi\ii J_{\lambda+n}(\lambda e_t)$, giving the first term. In the second the logarithm is
carried along the same paths, with its branch fixed by $\log R_0(1)=0$ at periastron.
For $m=-2$ the polynomial $\sum_nc_nw^n$ is reflected, $X\to-X$ as in \eqref{eq:newton-Ub-other}, and the angular insertion changes sign. For $m=0$
only the polynomial and clock corrections enter. We keep the frequency generic since the
tail requires these modes both on the imaginary axis and at the bound harmonics.

\paragraph{Planck factor and the harmonics.}\label{sec:5pn-average} In one radial period
modes now acquire the Fourier phase $e^{\ii\Theta_m}=e^{2\pi\ii(\lambda-m\epsilon k_1)}$,
through 1PN. Using this phase in the denominator the correction in
\eqref{eq:newton-correction} turns into
\begin{equation}
 \Pl=-4\pi G\M\sum_{W,\ell m}\int_0^\infty\dd y\;
 \frac{E^W_{\ell m}(-\ii y\,\Omega_r)}{e^{2\pi(y-\ii m\epsilon k_1)}-1}\,.
 \label{eq:1pn-P-exact}
\end{equation}
The numerator is the analytic square of the continued waveform in \eqref{eq:Eline-square}.
For the quadrupole its 1PN correction comes from the product of the Newtonian amplitude and
its first correction. The octupole and current modes already enter at relative 1PN order,
so only their leading squares are needed. The denominator distinguishes $m$ from $-m$ through
the phase $e^{-2\pi\ii m\epsilon k_1}$, the (imaginary) {\it chemical potential} of \S\ref{sec:planck}.
Subtracting the correction from the difference of the continued scattering actions, we are left again
with an integral along the imaginary axis, as in \eqref{eq:AP-axis}, which closes on the poles of the
Planck factor. Precession displaces the poles with $m\ne0$, giving
\begin{equation}
 -\frac{\delta S_r^{\rm ell}}{2G\M}=2\sum_{W,\ell m}\sum_{p\geq1}
 E^W_{\ell m}\big(\omega_{km}\big)\,\log\frac{\omega_{km}}{\Omega_r}\,,
 \quad\omega_{km}=\big(p+m\,\epsilon k_1\big)\,\Omega_r\,,\quad p=k+m\,.
 \label{eq:1pn-poles}
\end{equation}
The poles are the harmonics of the precessing orbit, and the weights are the energies
radiated in them.\footnote{Strictly speaking, for $m>0$ there is one more pole in the right half-plane,
with $p=0$, which is not included in \eqref{eq:1pn-poles}. It corresponds to  $k=-m$,
whose frequency, $\omega=m\,(\Omega_\phi-\Omega_r)=m\,\epsilon k_1\,\Omega_r$, is lifted from zero by the
precession of the orbit (see App.~\ref{app:PN}). Its contribution is suppressed by a factor of $\epsilon^{2\ell+2}$, such that it enters at relative 6PN order. At that order, the expansion around $\lambda=p$ for $p\geq1$ does not apply (see the term $m\,k_1/p$ in \eqref{eq:1pn-log}), and the pole has to be kept at its displaced position.}
For the quadrupole in \eqref{eq:1pn-Ub}, with $m=2$, the shift $\lambda=p+2\epsilon k_1$ in
$w^{\lambda+n}$ supplies $2\epsilon k_1\log w$. Together with the insertion in \eqref{eq:1pn-Ub}
this leaves $2\epsilon k_1(\log w-\log R_0)$, which is periodic since both logarithms increase by
$2\pi\ii$ around the orbit. Its Fourier series gives the integer shifts of the Bessel order in
the bound harmonic. The argument at the same pole is $pe+\epsilon(p\,\delta e_t+2k_1e)$. Finally,
dividing \eqref{eq:1pn-Ub} by $T_r$ gives the harmonic itself. The factor $1+\epsilon n_1$ and
$T_r^{-1}=\Omega_r/(2\pi)$ each contribute $\epsilon n_1$, and $N_\lambda\propto\lambda^2$
contributes $4\epsilon k_1/p$, such that the prefactor acquires the relative correction
$\epsilon(2n_1+4k_1/p)$, as in \cite{Kalin:2026mtb}. For $m=-2$ the shift and the insertion both change sign,
whereas the $m=0$ mode has no precession. The octupole and current modes enter only at leading order,
and are evaluated at $\lambda=p$.

\paragraph{The 5PN average.} After restoring the scale of the logarithm, the averaged Hamiltonian follows again by dividing the action by $-T_r$. This time both the radial frequency and the
position of the harmonic are shifted. Using $\omega_{km}=(p+m\epsilon k_1)\Omega_r$ in the weight gives
\begin{equation}
 \log\big(2GM\,e^{\gamma_E}\omega_{km}\big)
 =\gamma_E+\frac32\log\epsilon+\log(2p)+\epsilon\,\Big(n_1+\frac{m\,k_1}{p}\Big)+\Ord(\epsilon^2)\,.
 \label{eq:1pn-log}
\end{equation}
The $n_1$ term is common to all the harmonics, whereas the shift proportional to $m$ distinguishes
the modes with opposite $m$. Using $a=\epsilon^{-1}$ at this order, the average becomes
\begin{equation}
 \big\langle\widehat H_{\rm tail}\big\rangle=\frac{64}{5}\,\frac{\M}{M}\,\frac{\nu}{a^5}\,
 \bigg\{\mathcal L(e)+\frac{\mathcal L_1(e)}{a}
 +\Big(\log2+\gamma_E-\frac32\log a\Big)\Big[\mathcal F(e)+\frac{\mathcal F_1(e)}{a}\Big]\bigg\}
 +\Ord\big(a^{-7}\big)\,,
 \label{eq:5pn-average}
\end{equation}
where $\mathcal F_1$ and $\mathcal L_1$ follow from the energy in each harmonic and the
logarithm of its frequency. At fixed $\lambda$ the modes give
$2\sum_{W,\ell m}E^W_{\ell m}/T_r=(E_0/T_{r,N})[g+\epsilon g_1+\Ord(\epsilon^2)]$, with $g$ and the mode energies $g_m$ of \eqref{eq:g} at Newtonian order, $T_{r,N}=2\pi/\Omega_{r,N}$, and $g_1$ denoting the 1PN correction from the quadrupole together with the leading octupole and current modes.
Since $g_1$ already multiplies $\epsilon$, it enters at $\lambda=p$. Each $g_m$, evaluated at the displaced
pole $\lambda=p+m\epsilon k_1$, gives in addition $\epsilon\,m k_1\partial_\lambda g_m$. From the expanded logarithm
in \eqref{eq:1pn-log} we have
\begin{equation}
\begin{aligned}
 \mathcal F_1(e)&\equiv\sum_{p\geq1}\Big[g_1+k_1\sum_m m\,\partial_\lambda g_m\Big]_{\lambda=p}\,,\\
 \mathcal L_1(e)&\equiv\sum_{p\geq1}\Big[g_1+k_1\sum_m m\,\partial_\lambda g_m\Big]_{\lambda=p}\log p
 +n_1\,\mathcal F(e)+k_1\sum_{p\geq1}\sum_m\frac mp\,g_m(p,e)\,.
\end{aligned}
 \label{eq:5pn-residue-coefficients}
\end{equation}
The first sum gives the correction to the mean flux. In the second, the last two terms come
from the shift inside the logarithm itself. In the harmonic semi-major axis $a_r$ and time eccentricity $e_t$ used
in \cite{Bini:2020wpo,Bini:2020hmy}, the resulting average agrees with theirs through
$e_t^{10}$ at arbitrary mass ratio. See App.~\ref{app:newton} for more details.

\paragraph{Total Hamiltonian at 5PN.}\label{sec:iso-5pn} As at 4PN, the logarithmic terms are fixed by the mean flux. The 1PN correction to $\widehat F_{\rm iso}$ in
\eqref{eq:flux-iso} is given in isotropic variables by
\begin{equation}
 \widehat F_5=\nu\left[\left(\frac{107}{140}+\frac{37\nu}{5}\right)
                 \frac{\widehat p^4}{\widehat r^4}
 -\left(\frac{127891}{2100}+\frac{82\nu}{3}\right)
                 \frac{\widehat p^2}{\widehat r^5}
 -\left(\frac{16117}{1050}+\frac{98\nu}{15}\right)\frac1{\widehat r^6}\right].
 \label{eq:iso-flux-5pn}
\end{equation}
The mass in the tail adds the factor $\M/M=1+\nu\widehat H_N+\cdots$, with
$\widehat H_N=\widehat p^2/2-1/\widehat r$. Through 5PN the tail Hamiltonian in \eqref{eq:H-tail-iso} is extended to
\begin{equation}
 \widehat H_{\rm tail}=\sum_{i=1}^5\widehat c^{\,\rm 4PN}_{i\rm(nloc)}\frac{\widehat p^{\,2(5-i)}}{\widehat r^{\,i}}
 +\sum_{i=1}^6\widehat c^{\,\rm 5PN}_{i\rm(nloc)}\frac{\widehat p^{\,2(6-i)}}{\widehat r^{\,i}}
 +\Big[\big(1+\nu\widehat H_N\big)\widehat F_{\rm iso}+\widehat F_5\Big]\big(2\gamma_E-3\log\widehat r\,\big)\,,
 \label{eq:iso-H-5pn}
\end{equation}
with the $\widehat c^{\,\rm 4PN}_{i\rm(nloc)}$ of \eqref{eq:H-nloc}.
The six $\widehat c^{\,\rm 5PN}_{i\rm(nloc)}$ follow from the average after subtracting the contribution of the
4PN terms on the 1PN orbit (see App.~\ref{app:newton}). Adding the local part, the logarithm
of the tail again combines with that of the local Hamiltonian, and no scale is left in the sum. The 5PN terms of the total Hamiltonian are, up to the kinetic term,
\begin{equation}
 \widehat H_{\rm 5PN}=\sum_{i=1}^{6}\big(\widehat c^{\,\rm 5PN}_{i\rm(loc)}+\widehat c^{\,\rm 5PN}_{i\rm(nloc)}\big)\,
 \frac{\widehat p^{\,2(6-i)}}{\widehat r^{\,i}}
 -\big(\widehat F_5+\nu\widehat H_N\widehat F_{\rm iso}\big)\,\log\big(\widehat r\,e^{-2\gamma_E}\big)\,.
 \label{eq:H-5pn-total}
\end{equation}
The local coefficients are known through fifth PM order
\cite{Dlapa:2024cje,Dlapa:2025biy}, that is, for $i\leq5$, with the last one at first order in $\nu$, see the ancillary file. The static term $1/\widehat r^{\,6}$ first enters at sixth PM order. For this contribution
the tail supplies $\widehat c^{\,\rm 5PN}_{6\rm(nloc)}$ and, as before, cancellation of the renormalization scale fixes the local logarithm. However, the finite local coefficient, $\widehat c^{\,\rm 5PN}_{6\rm(loc)}$, cannot be inferred from current scattering data. 

\paragraph{Comparison.} The isotropic PN Hamiltonians of~\cite{Khalil:2022ylj,Dlapa:2024cje,Dlapa:2025biy},
and their PM counterparts through 5PM order in~\cite{Dlapa:2024cje,Dlapa:2025biy}, are constructed through eighth order in the eccentricity. The logarithms readily agree with the derivation above. However, for the polynomial terms, the averages obey one linear relation, through $e_t^8$,
\begin{equation}
 \sum_{i=1}^6 \rho_i\,\Big\langle\frac{\widehat p^{\,2(6-i)}}{\widehat r^{\,i}}\Big\rangle
 =\frac{63}{256}\,\frac{e_t^{10}}{a_r^6}+\Ord\big(e_t^{12}\big)\,,\qquad
 \boldsymbol \rho=\left(1,-\frac{965}{128},\frac{2925}{128},
                    -\frac{555}{16},\frac{105}{4},-\frac{63}{8}\right).
 \label{eq:iso-fivepn-freedom}
\end{equation}
Two sets of coefficients that give the same average through $e_t^8$ can therefore differ by a
multiple of $\boldsymbol \rho$. That is indeed the case here, and we find
\begin{equation}
 \big[\widehat c^{\,\rm 5PN}_{i\rm(nloc)}\big]_{\text{Refs.~\cite{Khalil:2022ylj,Dlapa:2025biy,Dlapa:2024cje}}}
 =\widehat c^{\,\rm 5PN}_{i\rm(nloc)}+\nu \alpha_{\rm iso} \,\rho_i\,,
 \qquad \alpha_{\rm iso} \simeq-0.1200-0.0054\,\nu\,,
 \label{eq:iso-Dlapa-5pn}
\end{equation}
for $i\leq4$ at arbitrary mass ratio, and for the term linear in $\nu$ of $\widehat c^{\,\rm 5PN}_{5\rm(nloc)}$. We give $\alpha_{\rm iso}$ in closed form in the ancillary file.\footnote{The coefficients in the Hamiltonian derived here are therefore consistent with the $e_t^{10}$ term in the bound average of~\cite{Bini:2020wpo,Bini:2020hmy} at arbitrary mass ratio. The difference with~\cite{Khalil:2022ylj,Dlapa:2024cje,Dlapa:2025biy} starts at $e_t^{10}$, beyond the order to which those Hamiltonians were constructed.}

\subsection{Relative 3PN/1SF order}
\label{sec:matched}

In \S\ref{sec:5PN} the scattering waveform was already given in frequency
space. Here the 1SF data of~\cite{Kavanagh:2026tdw} give us the modes
as functions of time along the encounter, order by order in $G$ and in
the velocity. At this order in the mass ratio the motion is a Schwarzschild geodesic.
We can therefore use the known motion to determine the local source
multipoles from the scattering data. Written in terms of position and
velocity, the same moments apply on both continued encounters, with the
full periastron advance of the geodesic. This allows us to test the tail
map on precessing orbits through relative 3PN order, and to obtain the
leading tail at 7PN/1SF orders.

\paragraph{The source multipoles.}\label{sec:matching} The data of~\cite{Kavanagh:2026tdw}
can be split into a contribution from a source term and a hereditary one,
\begin{equation}
 U^{\rm tot}_{\ell m}(t)=U^{\rm src}_{\ell m}(t)+U^{\rm hered}_{\ell m}(t)\,,
 \label{eq:matched-rad}
\end{equation}
and likewise for the current modes. The hereditary terms describe propagation through the
field of the monopole, with the same frequency factors for scattering and bound
motion~\cite{Kalin:2026mtb}. For the leading tail we need the source terms,
$U^{\rm src}_L=I^{(\ell)}_L$ and $V^{\rm src}_L=J^{(\ell)}_L$. The corresponding multipoles
are local functions of the orbital variables. In units $GM=\mu=1$ they take the form
\begin{equation}
 I_{\ell m}=e^{-\ii m\phi}\sum_{n\geq0}\eta^n\sum_{q=0}^{q_n}I^{(n,q)}_{\ell m}(r,P_r,j)\,\big[\log(r)\big]^q\,,
 \label{eq:matched-class}
\end{equation}
and likewise for $J_{\ell m}$. Here $\eta$ counts PN orders, $q$ is the power of the logarithm,
and $P_r$ is the reduced radial momentum. The coefficients are Laurent polynomials in $r$ and
polynomials in the momenta. We evaluate them on the scattering geodesic in harmonic
coordinates, with the clock starting at closest approach and the axes of the symmetric
scattering frame. We then match \eqref{eq:matched-rad} as a function of time at fixed
impact parameter, order by order in $G$ and in the velocity.
Since the multipoles depend on the choice of coordinates, we use the same harmonic gauge
for the bound orbit.\vskip 4pt

Consider, for instance, the mode $U_{22}$. As in the analysis of \cite{Kalin:2026mtb}, we have
$U^{\rm src}_{22}=\frac12\sqrt{\pi/5}\;\ddot Q$, with $Q=I_{xx}-I_{yy}-2\ii I_{xy}$, and \eqref{eq:matched-class},
with the units restored and written in terms of the velocities, takes the form
\begin{equation}
\begin{aligned}
 Q=\mu\,\Big\{&(x-\ii y)^2\Big[1+a_v\,v^2+a_u\,\frac{GM}{r}+\cdots\Big]\\
 &+\big[b_v+\cdots\big]\,r\dot r\,(x-\ii y)(\dot x-\ii\dot y)
 +\big[c_v+\cdots\big]\,r^2(\dot x-\ii\dot y)^2\Big\}\,,
\end{aligned}
 \label{eq:matched-ansatz}
\end{equation}
where $v^2=\dot{\mathbf x}^{\,2}$ and the dots stand for terms of higher PN orders. These are polynomials in $v^2$, $\dot r^2$ and
$GM/r$, which from second order in $G$ on may also contain factors of $\log(r/r_0)$, with $r_0$ a renormalization scale (see below) \cite{Amalberti:2024jaa}. Notice that, since
$v^2(x-\ii y)^2=2r\dot r\,(x-\ii y)(\dot x-\ii\dot y)-r^2(\dot x-\ii\dot y)^2$, the three structures are not independent. The modes can therefore determine only combinations of the coefficients in
\eqref{eq:matched-ansatz}. For equivalent expressions of the same radiating moments we
use the convention of~\cite{Arun:2007sg} (see App.~\ref{app:matched}).\vskip 4pt Inserting the geodesic, the scattering data at first order in
$G$ then determine the terms of relative 1PN order, and we find
\begin{equation}
 a_v=\frac{29}{42}\,,\qquad a_u=-\frac57\,,\qquad b_v=-\frac47\,,\qquad c_v=\frac{11}{21}\,,
 \label{eq:matched-quad}
\end{equation}
which are the values already found in the waveform analysis of \cite{Kalin:2026mtb} (at $\nu=0$). At second order in $G$ the data
require a logarithm of $r/r_0$ multiplying $r^2(\dot x-\ii\dot y)^2$ in \eqref{eq:matched-ansatz}.
The~coefficient fixes the normalization of the quadrupole running~\cite{Goldberger:2009qd},
\begin{equation}
 \delta Q=\frac{214}{105}\,(GM)^2\log\frac{r}{r_0}\;\ddot Q\,,
 \label{eq:RG-log}
\end{equation}
where $\ddot Q$ is the second derivative of the Newtonian quadrupole using Newton's equations. Its acceleration term supplies the logarithm at third order in $G$
multiplying $(x-\ii y)^2$, which the third-order data reproduce with the same coefficient. Provided the same regularization scheme is used, the dependence on $r_0$ in the logarithm cancels out against that of the tail-of-tail in the propagation~\cite{Goldberger:2009qd,Amalberti:2024jaa}. We choose $r_0=GM$, in which case the quadrupole matched through third order agrees
with that of~\cite{Arun:2007sg} at the same scale.\footnote{The quadrupole of~\cite{Amalberti:2024jaa} provides an equivalent representation. After the coordinate transformation $\mathbf x\to[1+2(GM/r)^2-\tfrac83(GM/r)^3]\,\mathbf x$, the two differ only in the terms that accompany the logarithm in \eqref{eq:RG-log}, which depend on the regularization scheme. They combine with the tail-of-tail part computed in the same scheme in~\cite{Goldberger:2009qd} and~\cite{Blanchet:1997jj}, respectively.}\vskip 4pt

For the remaining multipoles the data through second order in $G$ suffice. Altogether we
need the mass quadrupole to 3PN, the mass octupole and the current quadrupole to 2PN, the
mass hexadecapole and the current octupole to 1PN, and the mass $2^5$-pole and the current
hexadecapole at leading order. We give their coefficients in the ancillary file and the
details of the matching in App.~\ref{app:matched}. Already on the scattering side we can
use these multipoles to compute the fourth-order tail contribution
to the scattering angle. Both the finite and the logarithmic terms agree through relative
3PN order with the 1SF part of the exact-in-velocity result of~\cite{Dlapa:2024cje,Dlapa:2025biy}.

\paragraph{B2B waveform map.}\label{sec:map-3pn}\label{sec:matched-actions}
We used the expansion in $G$ to determine the source multipoles.
With the moments now given in terms of the position and velocity,
we can perform the Fourier transform on the scattering geodesic
without expanding the motion in $G$, such that we recover
the full frequency dependence at each of the PN orders needed
for the tail.\vskip 4pt

Consider once again $U_{22}$. Using the relativistic anomaly
$\chi$ of Darwin~\cite{Darwin:1959}, the scattering transform
of $\frac12\sqrt{\pi/5}\,\ddot Q$ becomes
\begin{equation}
 S^U_{22}(\omega)=-\frac{\omega^2}{2}\sqrt{\frac{\pi}{5}}
 \int_{-\chi_\infty}^{\chi_\infty}\dd\chi\,\frac{\dd t}{\dd\chi}\,
 e^{\ii\omega t(\chi)}\,Q(\chi)\,,\qquad
 R=\frac{GM}{\zeta^2(1+e\cos\chi)}\,.
 \label{eq:darwin}
\end{equation}
Here $R$ is the Schwarzschild radial coordinate, with $r=R-GM$
the harmonic radius entering $Q$, $e$ the Darwin eccentricity and
$GM/\zeta^2$ the semi-latus rectum. This parametrization is exact
for geodesic motion. For the hyperbola we have $e>1$, with closest
approach at $\chi=0$ and $1+e\cos\chi_\infty=0$ at infinite separation.
As in \eqref{eq:newton-S22}, we have integrated by parts twice
with the usual convergence factor at infinity.\vskip 4pt

As in \S\ref{sec:5PN}, we first continue $S^U_{22}$ in the
energy at fixed $J$ and $\omega$, obtaining $S_{\rm peri}$.
For $S_{\rm apo}$ we start with the reflected mode $S^U_{2,-2}$
and follow the energy continuation by $J\to e^{\ii\pi}J$ at
fixed energy and frequency. As before, we let the energy
route end on the reference sheet of \S\ref{sec:sketch}, where the eccentricity
is imaginary, $e=\ii|e|$, and the two turning points are complex conjugates of
each other. All the contours below are drawn on this reference orbit, and we
continue to $0<e<1$ only once the map is in place. To see the exchange of the
roots in the Fourier integral it is convenient to use the eccentric anomaly $u$,
in terms of which
\begin{equation}
 R=\frac{GM}{\zeta^2}\,\frac{1-e\cos u}{1-e^2}\,,\qquad
 e^{\ii\chi}=\frac{w-\beta}{1-\beta w}\,,\qquad
 w=e^{\ii u}\,,\quad \beta=\frac{e}{1+\sqrt{1-e^2}}\,.
 \label{eq:matched-u}
\end{equation}
The periastron and apoapsis are now at $w=1$ and $w=-1$. Changing the sign
of $e$ in the radius amounts to $w\to-w$, as in the waveform
calculation of~\cite{Kalin:2026mtb}. Going from periastron
to apoapsis along the upper half of the circle takes a time
$T_r/2$, during which the angle changes by $\Delta\phi/2$.
Since the quadrupole in \eqref{eq:matched-ansatz} carries
$e^{-2\ii\phi}$, this gives us the half-period
phase for the $m=2$ mode, $e^{\ii\omega T_r/2-\ii\Delta\phi}=e^{\ii\Theta_2/2}$,
of the extended map in~\eqref{eq:Wpm-intro}.\vskip 4pt

In \S\ref{sec:5PN} we expanded the angular phase to first order
in the periastron advance. Here we keep the full angle swept
in one period. Indeed, as $u$ increases by $2\pi$, the clock
advances by $T_r$ and the angle by $2\pi\Korb$. Hence
$t-u/\Omega_r$ and $\phi-\Korb u$ are periodic. Separating
these two contributions in \eqref{eq:darwin} gives, with
$\lambda=\omega/\Omega_r$,
\begin{equation}
 e^{\ii\omega t}Q(u)
 =w^{\lambda-2\Korb}\,
  e^{\ii\lambda(\Omega_r t-u)}\,
  \big[e^{2\ii\Korb u}Q(u)\big]\,.
 \label{eq:matched-rotation}
\end{equation}
Only the first factor acquires a phase after a full turn.
In the second we recognize, at Newtonian order, the $-e\sin u$
of Kepler's equation. To make use of the same Bessel integrals
as before, we thus write
\begin{equation}
 e^{\ii\lambda(\Omega_r t-u)}
 =e^{-\ii\lambda e\sin u}\,
  e^{\ii\lambda(\Omega_r t-u+e\sin u)}\,.
 \label{eq:matched-kepler}
\end{equation}
Since $\Omega_r t-u+e\sin u=\Ord(\zeta^2)$, we can expand the
last exponential together with the factor in square brackets
in \eqref{eq:matched-rotation} and the measure $\dd t/\dd u$.\vskip 4pt

\begin{figure}[t!]
\centering
\begin{tikzpicture}[x=.57cm,y=.57cm,font=\footnotesize,xscale=0.9,yscale=0.9]
 \foreach \x in {0,6.5,13}{
  \begin{scope}[shift={(\x,0)}]
   \draw[gray!25](-2.65,0)--(2.65,0);
   \draw[rem,thick](0,0)--(0,.7);
   \fill[rem](0,.7) circle(1.2pt);
   \draw[rem,thick,->](0,-1.4286)--(0,-3.15);
   \fill[rem](0,-1.4286) circle(1.2pt);
   \fill(0,0) circle(1pt);
  \end{scope}
 }
 \begin{scope}
  \node at(0,3.35){$\int_{\rm E}$ path};
  \node[anchor=north east] at(-.08,.05){$0$};
  \draw[gray!80,thick,arr](0,-.04)--(0,-.55);
  \draw[routea,thick](0,-.55) arc(-90:0:.55);
  \draw[routea,thick,arr](.55,0)--(2.4,0);
  \draw[routea,thick,arr](2.4,0) arc(0:180:2.4);
  \draw[gray!80,thick,arr](-2.4,0) arc(180:260:2.4);
  \draw[gray!80,thick,->]
   ({2.4*cos(260)},{2.4*sin(260)})
   --({2.4*cos(260)},-3.15);
  \node[anchor=north east] at(-.2,-3.2){$-\ii\infty$};
 \end{scope}
 \node at(3.25,.4){$-$};
 \begin{scope}[shift={(6.5,0)}]
  \node at(0,3.35){$\int_{\rm EJ}$ path};
  \node[anchor=north east] at(-.08,.05){$0$};
  \draw[gray!80,thick,arr](0,-.04)--(0,-.55);
  \draw[routeb,thick](0,-.55) arc(270:180:.55);
  \draw[routeb,thick,arr](-.55,0)--(-2.4,0);
  \draw[gray!80,thick,arr](-2.4,0) arc(180:260:2.4);
  \draw[gray!80,thick,->]
   ({2.4*cos(260)},{2.4*sin(260)})
   --({2.4*cos(260)},-3.15);
  \node[anchor=north east] at(-.2,-3.2){$-\ii\infty$};
 \end{scope}
 \node at(8.75,.4){$=$};
 \begin{scope}[shift={(13,0)}]
  \node at(0,3.35){$\mathcal C$-loop};
  \draw[routea,thick,arr](.55,0)--(2.4,0);
  \draw[routea,thick,arr](2.4,0) arc(0:180:2.4);
  \draw[routeb,thick,arr](-2.4,0)--(-.55,0);
  \draw[routeb,thick](-.55,0) arc(180:255:.55);
  \draw[routea,thick](285:.55) arc(285:360:.55);
  \draw[routea,thick,postaction={decorate},decoration={markings,
   mark=at position .83 with {\arrow{Stealth[scale=.72]}}}]
   (0,0) .. controls (.15,-.08) and (.15,-.26) .. (285:.55);
  \draw[routeb,thick,postaction={decorate},decoration={markings,
   mark=at position .68 with {\arrow{Stealth[scale=.72]}}}]
   (255:.55) .. controls (-.15,-.26) and (-.15,-.08) .. (0,0);
  \draw[bound,thick,densely dashed](0,0) circle(1);
  \node[rem,anchor=west] at(.05,0.5){$\beta$};
  \node[rem,anchor=west] at(.08,-1.9){$\beta^{-1}$};
  \node[bound,anchor=west] at(.85,-.85){$|w|=1$};
  \draw[gray!65,->](1.35,1.5)--(.67,.75);
  \draw[gray!65,->](-.13,-.63)--(-.13,-.96);
 \end{scope}
 \node at(16.5,.4){$\to$};
 \begin{scope}[shift={(19.5,0)}]
  \node at(0,3.35){$\mathcal C$ at $\omega=-\ii\xi$};
  \draw[gray!25](-2.5,0)--(2.5,0);
  \draw[rem,thick](0,0)--(0,1.4);
  \fill[rem](0,1.4) circle(1.2pt);
  \draw[rem,thick,->](0,-2.6)--(0,-3.15);
  \fill[rem](0,-2.6) circle(1.2pt);
  \draw[gray!70,thick,densely dashed](0,0)--(0,-2);
  \draw[gray!65,->](257:1.15) arc(257:193:1.15);
  \draw[routea,thick,arr](0,-.14)--(-1.995,-.14);
  \draw[bound,thick,arr](-176:2) arc(-176:176:2);
  \draw[routeb,thick,arr](-1.995,.14)--(0,.14);
  \fill(0,0) circle(1pt);
  \node[anchor=north west] at(.02,-.05){$0$};
  \node[rem,anchor=west] at(.1,1.4){$\beta$};
  \node[rem,anchor=west] at(.1,-2.75){$\beta^{-1}$};
  \node[bound,anchor=west] at(1.5,-1.7){$|w|=1$};
 \end{scope}
\end{tikzpicture}
\caption{The two paths for $U^b_{22}(\omega)$ in the $w$ plane at positive real
frequency, with $\beta=\ii|\beta|$. The cuts are shown in red. In Fig.~6 of~\cite{Kalin:2026mtb} both
gray portions cancel at a harmonic. At generic frequency the incoming legs
survive and are drawn slightly apart in the third panel. In the last panel the upper arc has been moved inwards and the lower one outwards onto the circle, and the left-over legs turned from the
negative imaginary axis (dashed) onto the negative real axis, as required at
$\omega=-\ii\xi$. See App.~\ref{app:PN}.}
\label{fig:w}
\end{figure}
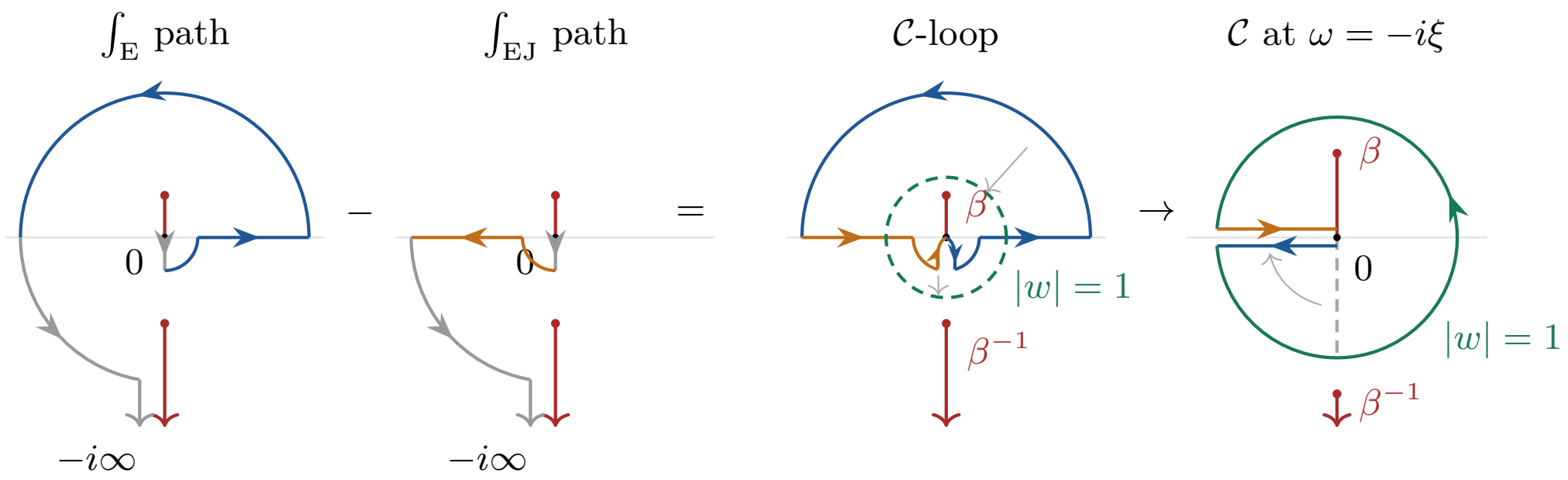

The first two panels of Fig.~\ref{fig:w} show the paths of
the two continued integrals in the same $w$ plane. On the
common outgoing portion $S_{\rm apo}$ carries a phase
$e^{-\ii\Theta_2/2}$ relative to $S_{\rm peri}$, whereas on the
incoming one it carries $e^{\ii\Theta_2/2}$, as in
\eqref{eq:passages}. The half-period phase in the B2B map
thus cancels the outgoing portion, leaving us with the
contour $\mathcal C$ in the third panel,
\begin{equation}
\begin{aligned}
 T_r U^b_{22}(\omega)
 &=S_{\rm peri}(\omega)-e^{\ii\Theta_2/2}S_{\rm apo}(\omega)\\
 &=-\frac{\omega^2}{2}\sqrt{\frac{\pi}{5}}
 \oint_{\mathcal C}\frac{\dd w}{\ii w}\,
 w^{\lambda-2\Korb}e^{-\frac{\lambda e}{2}(w-w^{-1})}\,
 \mathcal Q(w,\lambda)\,,\\
 \mathcal Q(w,\lambda)
 &\equiv \frac{\dd t}{\dd u}\,e^{2\ii\Korb u}Q(u)\,
 e^{\ii\lambda(\Omega_r t-u+e\sin u)}\,.
\end{aligned}
 \label{eq:matched-transform}
\end{equation}
As in~\cite{Kalin:2026mtb}, we can move the upper arc
inwards and the lower one outwards onto $|w|=1$, without crossing
either cut. Following the arrows, we go from $w=0$ to the circle,
once around it and back along the same path. The two legs have
opposite orientations, but on the way back $w^{\lambda-2\Korb}$
has picked up $e^{2\pi\ii(\lambda-2\Korb)}$. For the bound harmonic
of~\cite{Kalin:2026mtb} we have $\lambda=k+2\Korb$, such that
the two legs cancel. For the tail, however, we also need
\eqref{eq:matched-transform} at frequencies for which both
legs contribute.

\paragraph{The correction and the poles.}

The correction requires the waveform in \eqref{eq:matched-transform} at
$\omega=-\ii\xi$, whereas so far the frequency was real and positive. The orbit itself, however, stays on the reference sheet, and we continue the contour of Fig.~\ref{fig:w} in the frequency. The circle
corresponds to the bound period, and therefore the integral around it converges at any frequency. The two legs, on the other hand, run to infinite separation at $w=0$, where the Fourier exponential behaves as
$e^{\lambda e/(2w)}$. We must therefore approach $w=0$ within the sector
where $\mathrm{Re}(\lambda e/w)<0$. For positive
frequencies, $\lambda>0$, and on the reference sheet,
$e=\ii|e|$, this sector is centered on the negative
imaginary axis, along which we have drawn the two legs
in the third panel of Fig.~\ref{fig:w}.
As $\omega$ turns from the positive real axis to
$-\ii\xi$, the direction of decay turns by the same angle, and the two legs
follow it. Since we land on a real and positive $\lambda e$, the legs then lie along
the negative real axis. On the way they sweep the lower left quadrant, such that no singularity is
crossed (see App.~\ref{app:PN}). The contour at $\omega=-\ii\xi$ is 
shown in the last panel of Fig.~\ref{fig:w}. It runs from $w=0$ along the negative
real axis to the apoapsis at $w=-1$, once around the circle, and back.\vskip 4pt

The integrand is the same as before, with $\lambda=-\ii\xi/\Omega_r$. What
changes is the factor of $e^{2\pi\ii(\lambda-2\Korb)}$ carried by the return leg.
For real frequencies this is the phase that equals one at the $m=2$ harmonics. At $\omega=-\ii\xi$ it becomes
$e^{\xi T_r-2\ii\Delta\phi}$, the very factor which enters the denominator
in \eqref{eq:correction}. As discussed in App.~\ref{app:PN}, the square of the
waveform grows more slowly than $e^{\xi T_r}$, such that the Planck factor
ensures convergence at large $\xi$. For $U_{22}$ we thus have
\begin{equation}
 \left.\Pl\right|_{U_{22}}
 =\frac{2G^2\M}{\pi}\int_0^\infty\dd\xi\,
 \frac{\big[\xi T_r\,U^b_{22}(-\ii\xi)\big]^2}
 {e^{\xi T_r-4\pi\ii(\Korb-1)}-1}\,.
 \label{eq:matched-correction}
\end{equation}
Notice that the same periastron advance which enters the
quadrupole in \eqref{eq:matched-rotation} also appears in the
Planck factor. For the other modes $2(\Korb-1)$ is replaced
by $m(\Korb-1)$, and the square carries the sign
$(-1)^\ell\varepsilon_W$ of \eqref{eq:Eline-square2}.\vskip 4pt

Similarly to~\eqref{eq:AP-axis}, upon subtracting $\Pl$ from the difference of the continued
scattering actions we are left with a single integral
along the imaginary axis,
\begin{equation}
 \delta S_r^{\rm hyp}(E,J)-\delta S_r^{\rm hyp}(E,-J)-\Pl
 =-4G\M\sum_{W,\ell m}\int_{-\ii\infty}^{\ii\infty}\dd\lambda\;
 \frac{E^W_{\ell m}(\lambda\Omega_r)\,\log\lambda}{1-e^{2\pi\ii(\lambda-m\Korb)}}\,,
 \label{eq:matched-axis}
\end{equation}
whose contour once again we can close to the right. As expected, the poles are those of the Planck factor. For
$U_{22}$, the denominator becomes $1-e^{2\pi\ii(\lambda-2\Korb)}$ (one minus the factor carried by the return leg). It vanishes at $\lambda=k+2\Korb$, with $k$ an integer, precisely where the two legs
cancel. The contour then reduces to just the circle, in which $w^{\lambda-2\Korb}=w^k$ is single valued, and
\eqref{eq:matched-transform} becomes $T_r$ times the $k$-th harmonic of the
bound orbit. For the other modes $2\Korb$ is replaced by
$m\Korb$, and the poles move to $\lambda=k+m\Korb$. Since the contour is closed to the right, only those at positive frequency are enclosed. Finally, similarly to~\eqref{eq:1pn-poles}, summing over all
 modes we obtain (in units of $\Omega_r$)
\begin{equation}
 \begin{aligned}
 \delta S_r^{\rm ell}
 &=\delta S_r^{\rm hyp}(E,J)-\delta S_r^{\rm hyp}(E,-J)-\Pl\\
 &=-4G\M\sum_{W,\ell m}\sum_{\omega_{km}>0}
 E^W_{\ell m}(\omega_{km})\,\log(k+m\Korb)\,,\qquad
 \omega_{km}=(k+m\Korb)\Omega_r\,.
 \end{aligned}
 \label{eq:matched-action}
\end{equation}

\paragraph{The 7PN average.}
To evaluate the sum in \eqref{eq:matched-action} let us
return to $U_{22}$. At $\lambda=k+2\Korb$ the shift of the
frequency cancels the rotation of the quadrupole in
\eqref{eq:matched-transform}, leaving us with $w^k$.
This is the cancellation we found in \S\ref{sec:5PN}, now without
expanding in the periastron advance. On the circle each power $w^n$ in $\mathcal Q$ then
gives the Fourier integral of $e^{\ii(k+n)u-\ii\lambda e\sin u}$, yielding $J_{k+n}(\lambda e)$, and we find
\begin{equation}
 U^b_{22,k}
 =-\frac{\pi\omega_{k2}^2}{T_r}\sqrt{\frac{\pi}{5}}\,
   \sum_n\mathcal Q_n(\lambda)\,J_{k+n}(\lambda e)\,,\quad \mathcal Q=\sum_n\mathcal Q_n(\lambda)\,w^n,
 \qquad \lambda=k+2\Korb\,.
 \label{eq:matched-Q-line}
\end{equation}
The periodic corrections to the clock in \eqref{eq:matched-kepler}
enter through the coefficients $\mathcal Q_n$. Notice that, although the orbital parameters have a different meaning, the form of the mode resembles the Newtonian structure in \eqref{eq:newton-Ub} at shifted frequencies.\vskip 4pt

As at 5PN, to obtain the orbit average needed to construct the Hamiltonian, we restore the scale of the logarithm and divide
\eqref{eq:matched-action} by $-T_r$. We must account for the shift of the frequency both in the flux
and in the logarithm. For the latter we
have
\begin{equation}
 \log\big(2GM e^{\gamma_E}\omega_{km}\big)
 =\log\big(2GM e^{\gamma_E}\Omega_r\big)+\log p
  +\log\left[1+\frac{m}{p}(\Korb-1)\right]\,, \quad p=k+m>0\,.
 \label{eq:matched-weight}
\end{equation}
As in \eqref{eq:1pn-log}, the change in the radial period
is common to all the harmonics, whereas the periastron
advance distinguishes the modes with the same $p$.\footnote{The harmonics lifted from $p=0$ by
precession enter beyond the 3PN order we are discussing here.}\vskip 4pt In order to reach the 7PN tail, we need three extra powers of $\zeta^2$ beyond the Newtonian part. As in \S\ref{sec:hamiltonian}, only a finite number of harmonics
enters at each order in the eccentricity. For a circular orbit
each mode radiates at $m\Omega_\phi$, with $k=0$. The first
correction, linear in~$e$, brings in $\cos u$ and $\sin u$,
giving $k=\pm1$. Each extra power of $e$ can shift $k$
by at most one, so that the energy in the $k$-th harmonic
starts at $e^{2|k|}$. Keeping
$|k|\leq4$ and adding all multipoles we obtain
\begin{equation}
 \frac{\langle H_{\rm tail}\rangle}{\mu\,\nu}=\zeta^{10}\,\Big[\mathfrak h_0+\zeta^2\,\mathfrak h_1
 +\zeta^4\,\mathfrak h_2+\zeta^6\,\mathfrak h_3+\Ord\big(\zeta^8\big)\Big]\,,
 \label{eq:1sf-average}
\end{equation}
where the $\mathfrak h_n$ depend on $e$ and $\log\zeta$. We give
$\mathfrak h_3$ through $e^8$ in the ancillary file. Expressing the result in terms of the
harmonic semi-major axis and time eccentricity and accounting for the different choices of 
scales in the logarithms, we find agreement in the overlapping regimes of validity with the 5PN and 6PN averages of~\cite{Bini:2020wpo,Bini:2020nsb,Bini:2020hmy}, through eighth order in the eccentricity. See App.~\ref{app:matched} for more details.

\paragraph{The `tail-of-tail' log.} Let us follow, for instance, the contribution to $\mathfrak h_3$
from the near-zone logarithm in \eqref{eq:RG-log}, associated with the tail-of-tail correction in the far zone \cite{Amalberti:2024jaa}. Since this term is
already of relative 3PN order, we can use the Newtonian orbit
throughout. With $r_0=GM$ we have from \eqref{eq:matched-u}
\begin{equation}
 \log\frac{r}{GM}=-2\log\zeta+\log\frac{1-e\cos u}{1-e^2}+\Ord(\zeta^2)\,.
 \label{eq:matched-log}
\end{equation}
Let us concentrate on the term with $\log\zeta$, which can be taken outside the Fourier integral even at finite eccentricity. (The second term varies over the orbit, and its Fourier series
gives further shifts of the Bessel order in \eqref{eq:matched-Q-line}, see App.~\ref{app:matched}.) We can therefore
follow both the correction and the poles explicitly. Since the two derivatives in \eqref{eq:RG-log} supply $-\omega^2$, the correction to the modes becomes
$\delta U^b_{2m}|_{\log\zeta}=(428/105)(GM\omega)^2\log\zeta\,
U^b_{2m,N}$ at generic frequency.
Taking the cross term with the Newtonian waveform doubles
the coefficient in the derivation of the radiated energy. Since all the $\ell=2$ modes acquire
the same factor, we can add them up as for the Newtonian case, yielding
\begin{equation}
 \left.\frac{2}{E_0}\sum_m\delta E^U_{2m}(\lambda\Omega_r)\right|_{\log\zeta}
 =\frac{856}{105}(GM\Omega_r)^2\log\zeta\;\lambda^2g(\lambda,e)\,,
 \label{eq:matched-running}
\end{equation}
in terms of the Newtonian functions $E_0$ and $g$ introduced in \eqref{eq:E0} and \eqref{eq:g}, respectively. 
Apart from the overall factor, we need only replace $g$ by
$\lambda^2 g$ in the Newtonian calculation.\vskip 4pt

In the average, the factor $a^{-5}$ of the Newtonian flux
in \eqref{eq:H-avg-4PN} is now accompanied by
$(GM\Omega_r)^2=a^{-3}$. Restoring the scale in the frequency
logarithm and using $a^{-1}=\zeta^2(1-e^2)$, we thus find
\begin{equation}
 \left.\frac{\langle H_{\rm tail}\rangle}{\mu\nu}\right|_{\log\zeta\,{\rm in}\ Q}
 =\frac{64}{5}\frac{856}{105}\,\zeta^{16}(1-e^2)^8\log\zeta
 \sum_{p\geq1}p^2g(p,e)\log\big(2GM e^{\gamma_E}p\Omega_r\big)\,.
 \label{eq:matched-log-average}
\end{equation}
Through $e^2$ the $\log3$ comes entirely from the
third harmonic, with $g(3,e)=729e^2/64+\Ord(e^4)$ from
\eqref{eq:newton-residues}. This gives the contribution $\frac{1872072}{175}\,e^2\log\zeta\log3$
in $\mathfrak h_3$, with one logarithm from the source and another from the tail. Amusingly, the former comes from the regions of integration associated with the tail-of-tail, whereas the latter is due to the nonlocal tail interaction, with the two mixing in the 7PN dynamics.\footnote{The 7PN term in \eqref{eq:1sf-average} is part of the
nonlocal action. However, as discussed before, its dependence
on the scale $r_0$ in the quadrupole moment, chosen here to be $GM$, cancels
against that of the tail-of-tail contribution in the same scheme~\cite{Amalberti:2024jaa}. The scale
in the frequency logarithm entering the tail, on the other hand, specifies the split between
the local and nonlocal actions. Although we have chosen the same renormalization scale, the cancellation in this case is due to the split into regions at the conservative level, between a $\log r$ contribution from the near region (associated with infrared divergences) and the $\log\omega$ tail contribution from the far zone (associated with ultraviolet poles). See~\cite{Porto:2017dgs} for more details.} 

\paragraph{Circular orbits.}
In the circular limit only $p=2$ survives in
\eqref{eq:matched-log-average}, with $g(2,0)=1$. For the
full $\mathfrak h_3$, however, we must include the other
multipoles. Since $k=0$ and $GM\Omega_\phi=\zeta^3$ for a
circular geodesic, the logarithm in \eqref{eq:matched-weight}
reduces to $\gamma_E+3\log\zeta+\log(2m)$ for $m>0$.
The coefficient of $\gamma_E+3\log\zeta$ follows
from the total flux at relative 3PN order. The logarithms
of the integers, in turn, enter through the flux in each
$m$ mode. The $\log5$, for example, comes entirely from the
$m=5$ harmonic of the mass $2^5$-pole. Adding all the contributions,
\begin{equation}
\begin{aligned}
 \mathfrak h_3\big|_{e=0}={}&\frac{1266161801}{779625}\,\big(\gamma_E+3\log\zeta\big)
 +\frac{2000999177}{779625}\,\log2+\frac{15704361}{49280}\,\log3\\
 &+\frac{1953125}{38016}\,\log5
 +\frac{219136}{525}\,\log\zeta\,\big(\gamma_E+2\log2+3\log\zeta\big)\,.
\end{aligned}
 \label{eq:h3-circular}
\end{equation}
The contribution of each $m$ is given in App.~\ref{app:matched}.

\section{Conclusions \& Outlook}
\label{sec:conclusions}

The B2B relation for a quantity that is a single integral over the orbit follows from the
cancellation of the exterior passages between the encounter from periastron and the encounter
from apoapsis. The conservative tail is quadratic in the waveform, and the exterior passages
survive in the products. We have shown that these products can be organized by a single function
of the frequency, $\T(\omega)$, built from the two continued scattering transforms of every
mass and current mode: its poles are the harmonics of the bound orbit, their residues the radiated
energies, and the sum of its values at opposite frequencies the continued scattering spectrum.  Since a harmonic and its partner radiate the same energy, the construction can be folded onto
positive frequencies. The bound
and scattering tail actions are then integrals of the same function on the imaginary axis, and
they differ only through the two values of the logarithm. The difference is the integral
\eqref{eq:correction}, 
\begin{equation}
 \Pl=\frac{2G^2\M}{\pi}\sum_{W,\ell m}\varepsilon_W(-1)^\ell\int_0^\infty\dd\xi\;
 \frac{\big[\xi\,T_r\,W^b_{\ell m}(-\ii\xi)\big]^2}{e^{\xi T_r-\ii m\Delta\phi}-1}\,.
 \label{eq:correction2}
\end{equation}
Its weight is a Planck factor, in which the periastron advance enters as
a phase. The map applies at leading order in the tail, but to all orders in the PN expansion.\vskip 4pt

At leading PN order every step of the construction is explicit. The tail action of the encounter is an
integral of the squares of the scattering transforms, which are given by modified Bessel functions.
Continued along the energy route and the root-exchanging path, exactly as for the waveform, the two
transforms combine through the Bessel identities into the bound waveform at generic frequency. Together
with the correction, the tail action then closes on the poles of the Planck factor and yields the sum
over the harmonics of the bound orbit, and with it the nonlocal terms of the
4PN bound Hamiltonian in isotropic gauge. Evaluating the logarithm at the poles, $\omega=p\,\Omega_r$, gives rise to the logarithms of the integers, the trademark of the tail contribution for bound orbits. At relative 1PN order the periastron advance enters through the
phases of the Planck factor and moves its poles, whereas the mass octupole and the current quadrupole
bring in the factor $(-1)^\ell$ and the signs $(\varepsilon_V=-1)$ of the current modes. The resulting 5PN average agrees with the bound result through $e_t^{10}$ \cite{Bini:2020wpo,Bini:2020nsb,Bini:2020hmy}. It also fixes the nonlocal part of the 5PN Hamiltonian through the tenth order in the eccentricity. Combined with the local dynamics, we reproduce the results obtained in PN~\cite{Khalil:2022ylj} and PM~\cite{Dlapa:2024cje,Dlapa:2025biy} computations through ${\cal O}(e^8)$.\vskip 4pt 
We extended the application of the B2B tail map to relative 3PN order at first order in the SF expansion. This was achieved by matching the necessary source multipole moments evaluated on a Schwarzschild geodesic to the scattering waveform computed in~\cite{Kavanagh:2026tdw}, e.g., through ${\cal O}(G^3)$ for the quadrupole moment. We used the matching to compute the orbit average of the bound tail Hamiltonian, reproducing the known values through 6PN and eighth order in the eccentricity~\cite{Bini:2020nsb,Bini:2020hmy,Dlapa:2025biy}. With both (independent) renormalization scales---for the nonlocal $\log \omega$ in the tail action, and for the $\log r$ in the mass quadrupole---chosen at $GM$, the map then gives the orbit average of the tail Hamiltonian at 7PN/1SF orders. In this paper we restricted the calculation to relative 3PN order, where the factor of $\log r$ first enters the fluxes. However, as discussed by the authors of \cite{Kavanagh:2026tdw}, the present understanding of computations at 1SF order, e.g. \cite{Parra-Martinez:2026gwu}, suggests that similar manipulations can be carried over to much (much) higher PN orders.\vskip 4pt

\paragraph{Outlook.} The results in this paper provide new insights into the nature of nonlocal tail effects. At the same time, they raise new questions. Most notably, 

\begin{itemize}
\item {\it How much of the bound tail can we recover through the B2B correspondence if the scattering data are
known only to a given PM order?}

\item {\it Can we generalize the nonlocal B2B map to higher-order tail interactions, such as the tail-of-tail?}

\item {\it How can we incorporate the nonlocal tail effect into the B2B waveform map? }
\end{itemize}

Let us start with the first. For the local radial action, orbit-independence of the interaction implies that the PM-truncated B2B map acts directly on each
power of the expansion in large angular momentum, $J^{-n}\to(-1)^nJ^{-n}$, that can then be analytically continued to physical ellipses~\cite{Kalin:2019rwq,Kalin:2019inp}. One can also keep the radial integral unexpanded in $1/J$. As discussed in \cite{Kalin:2019rwq}, one can reconstruct the radial momentum from the scattering angle through the {\it impetus formula}, which in principle can also be extended to include logarithms \cite{Dlapa:2021npj}. From the radial momentum we can {\it resum} the hyperbolic radial action by directly integrating $\int p_r\,\dd r$, including tail terms. The $J$-dependent part of the
scattering action is then given by hypergeometric functions~\cite{Kalin:2019rwq}, which can in principle be continued through the energy and root-exchanging routes of the B2B correspondence. This would account for a resummation in the scattering part of the map, driven by the highest PM order in the radial momentum. More pressing, however, is the correction $\Pl$. For the latter we need the waveform, evaluated at imaginary frequencies.\vskip 4pt The Planck factor samples frequencies of order $1/T_r$, which takes us into the same territory as the limitations already discussed in \cite{Kalin:2026mtb} for the B2B waveform map. For the Newtonian clock in
\eqref{eq:newton-S22}, the order parameter, $\alpha=\omega/n_s$, becomes $\xi/\Omega_{r,N}$ at
$\omega=-\ii\xi$, which implies that the Planck factor samples values of $\alpha$ of order one. In the PM expansion, on the other hand, we keep
$u=\omega b/p_\infty$ fixed, so that each power of $\alpha=GMu/(bp_\infty^2)$ carries another
power of $G$. These powers are no longer suppressed in the range sampled by $\Pl$, where a
finite PM truncation is therefore not an accurate representation of the waveform.
What a truncation still provides, however, is the expansion of the B2B map at large
angular momentum, $X\gg 1$, as in \eqref{eq:ellPM}. In that case, each order in $G$ draws on a
finite number of PM orders of the waveform. For the Newtonian quadrupole the correction starts at $G^2$, whereas the difference of the scattering actions starts at $G^4$, and both follow from
emission at tree level. For the mass octupole and the current quadrupole, on the
other hand, the term of fourth order requires emission two orders beyond
tree level (see App.~\ref{app:G4}). Moreover, a bound orbit of given eccentricity has $X<1$, beyond the reach of this expansion.\vskip 4pt 

There are two possible ways around this limitation. The first is to compute $\Pl$ directly in \eqref{eq:correction2}, using the bootstrap
of~\cite{Kalin:2026mtb} to recover the frequency dependence
of the waveform lost upon truncating in the $G$ expansion. The waveform at generic frequency is built from a finite class of functions which serve as a {\it background} space. The~conservative B2B map supplies the orbital parameters on which they depend, e.g.~{\it the clock and the angle}, with their full $\gamma$-dependence~\cite{Kalin:2026mtb}, whereas the PM scattering data (see, e.g.,~\cite{Kavanagh:2026tdw,Maggio:2026}) are used to fix the weights of these functions. For instance, for the mass quadrupole, the PN waveform supplies the Bessel functions of continuous order in \eqref{eq:newton-Ub} and at higher PN orders, the angular
corrections similar to $\log R_0$ in \eqref{eq:1pn-Ub}. With these weights fixed, one could use the unexpanded waveform
in \eqref{eq:Eline-square} at $\omega=-\ii\xi$, with the period, $T_r$, and periastron advance, $\Korb$, in the Planck factor obtained separately from the conservative B2B correspondence \cite{Kalin:2019rwq}. We will return to this in more detail elsewhere.\vskip 4pt

The second is to obtain the bound action without computing
$\Pl$ separately. For this purpose, let us return to \eqref{eq:dS}.
The encounter samples a continuum of frequencies, whereas for the ellipse
we need the logarithm only at the harmonics. As we saw in
\S\ref{sec:hamiltonian}, only finitely many of them contribute at fixed
order in the PN and eccentricity expansions. We can thus choose
a polynomial in $\omega^2$ which agrees with the logarithm at these
frequencies. Each power then gives a moment of the spectrum which
obeys the local B2B map,
\begin{equation}
 \mathfrak m_n^{\rm hyp}(E,J)=\int_{-\infty}^{\infty}\dd\omega\,
 \left(\frac{\omega}{\Omega_*}\right)^{2n}\frac{\dd E}{\dd\omega},\qquad
 \mathfrak m_n^{\rm ell}(E,J)=\mathfrak m_n^{\rm hyp}(E,J)-\mathfrak m_n^{\rm hyp}(E,-J)\,,
 \label{eq:boot-moments-map}
\end{equation}
with $\Omega_*$ a reference frequency held fixed during the B2B routes. Indeed, each power adds one
time derivative to each of the two modes in the flux \eqref{eq:flux}, such that the moment remains
a single-time integral, to which the linear B2B map in \eqref{eq:linear} applies.\vskip 4pt

Consider, for instance, the Newtonian quadrupole. Introducing $s=\omega^2/\Omega_*^2$, the logarithm of the tail splits into a constant and a function of $s$, $\log\big(2GMe^{\gamma_E}|\omega|\big)=L_*+\tfrac12\log s$, with $L_*\equiv\log(2GM e^{\gamma_E}\Omega_*)$. Taking $\Omega_*=\Omega_{r,N}$ on the ellipse, the $p$-th harmonic sits at $s=p^2$, and those that contribute through $e^8$ are $p=1,\ldots,6$.
Choosing the polynomial
$\Pi(s)=\sum_{n=0}^5 a_n s^n$ with $\Pi(p^2)=\log p$ at these six points, we find
\begin{equation}
 -\frac{\delta S_r^{\rm ell}}{2G\M}
 =L_*\,\Delta E^{\rm ell}+\sum_{n=0}^5 a_n\,\mathfrak m_n^{\rm ell}
 +\Ord(e^{10})\,,
 \label{eq:boot-newton}
\end{equation}
which coincides with the Newtonian tail action in \eqref{eq:H-avg-4PN}.\vskip 4pt

To understand what happened to the correction $\Pl$,
let us recall how it arose in \S\ref{sec:hamiltonian}.
In joining the two halves of the imaginary axis in
\eqref{eq:AP-halves}, we had to account for the difference
$\log(\ii y)-\log(-\ii y)=\ii\pi$, which gave precisely
the Planck integral in \eqref{eq:newton-correction}.
For the polynomial, on the other hand, both halves carry
the same weight, $\Pi(-y^2)$, and we can close the contour
on the harmonics directly. Each pole then contributes
$E_{\rm line}(p)\,\Pi(p^2)$, instead of
$E_{\rm line}(p)\log p$.\vskip 4pt

For the Newtonian example, the two weights agree at the first six harmonics and therefore
we need to restore only the difference starting with the
seventh. Hence, measuring the frequency in units of
$\Omega_r$ as in \eqref{eq:newton-poles}, i.e., without $L_*$, we find
\begin{equation}
 \delta S_r^{\rm ell}
 =\delta S_{r,\Pi}^{\rm hyp}(J)
 -\delta S_{r,\Pi}^{\rm hyp}(-J)
 -2G\M\sum_{p\geq7}E_{\rm line}(p)\,
 \Big[\log p-\Pi(p^2)\Big]\,,
 \label{eq:boot-Pl}
\end{equation}
where $\delta S_{r,\Pi}^{\rm hyp}$ is the scattering
action with the polynomial in place of the logarithm.
Since, from \eqref{eq:newton-residues}, the last term starts at
${\cal O}(e^{10})$, we can obtain the bound tail through
$e^8$ entirely from the scattering moments without
having to compute $\Pl$ separately. Restoring $L_*$, which multiplies the radiated energy, we recover
\eqref{eq:boot-newton}.\vskip 4pt

Following the analysis in \cite{Dlapa:2024cje,Dlapa:2025biy,Dlapa:2026oyq}, and replacing the logarithm by the polynomial,  the construction of the moments in \eqref{eq:boot-moments-map} extends naturally to the PM domain. Taking $\Omega_*=\Omega_r(\gamma)$ accounts for
the radial frequency. The periastron advance, $\Korb(\gamma)$, also follows from the B2B map. However, precession displaces the harmonics, and forces the polynomial to reproduce also the derivatives of the logarithm at $s=p^2$. The moments, in turn, are local observables that can be computed in the PM expansion---keeping the full $\gamma$-dependence at each order in $G$---without evaluating the waveform
at imaginary frequencies. We provide more details in App.~\ref{app:outlook}.\vskip 4pt

The absence of a correction for the polynomial is a particular case of a more general property of the map, which brings us to the second question. In \S\ref{sec:tail} the logarithm played no role until the bound and the scattering actions were compared on the imaginary axis. Let us then replace it by a generic weight, $K(\omega)$, specified at positive frequency,
\begin{equation}
 \delta S_{r,K}^{\rm hyp}=-4G\M\int_{0}^{\infty}\dd\omega\,K(\omega)\,\frac{\dd E}{\dd\omega}\,,\qquad
 \delta S_{r,K}^{\rm ell}=-4G\M\sum_{W,\ell m}\ \sum_{\omega_{km}>0}K(\omega_{km})\,E^W_{\ell m,k}\,,
 \label{eq:boot-K}
\end{equation}
such that $K=\log\omega$ returns \eqref{eq:dS-folded}. We take a weight that is analytic away from the negative real axis, as the logarithm, and bounded by a power of the frequency. The bound action is then given by the loop integral in \eqref{eq:bound-contour}, and the difference of the continued scattering actions by the integral in \eqref{eq:continued-action}, both with $K(\omega)$ in place of $\log\omega$. As before, the term with $\T(\omega)$ on the upper half of the imaginary axis is common to both, whereas in the remaining one the weight is evaluated on opposite sides of the origin. Putting things together, we arrive at
\begin{equation}
\begin{aligned}
 \delta S_{r,K}^{\rm hyp}(E,J)-\delta S_{r,K}^{\rm hyp}(E,-J)&=\delta S_{r,K}^{\rm ell}+\Pl_K\,,\\
 \Pl_K&=-\frac{2\ii\,G\M}{\pi}\int_0^\infty\dd\xi\,\Big[K(\ii\xi)-K(-\ii\xi)\Big]\,\T(-\ii\xi)\,.
\end{aligned}
 \label{eq:boot-PK}
\end{equation}
The waveform and the Planck factor enter through the same function, $\T$, and the weight only through the difference between its values on the two halves of the imaginary axis. For~the logarithm this difference is $\ii\pi$, and we recover \eqref{eq:P-T-intro}. For a polynomial in $\omega^2$ it vanishes, which is the reason why no Planck integral was generated in \eqref{eq:boot-Pl}, and why each of the moments in \eqref{eq:boot-moments-map} obeys the linear map. An odd power of the frequency, on the other hand, takes opposite values on the two halves of the axis, and the correction survives.\vskip 4pt

As it turns out, an odd weight is what we find at the next order in the tail expansion. At 5.5PN the conservative dynamics receives a contribution from the tail-of-tail~\cite{Bini:2020wpo,Bini:2020hmy,Pratten:2026tot}, which is again quadratic in the Newtonian quadrupole, but with the kernel $1/|\tau|$ in \eqref{eq:kernel-intro} replaced by $1/\tau^2$. The scattering radial action becomes, folded onto positive frequency, 
\begin{equation}
 \delta S_{r, {\rm TT}}^{\rm hyp}=-\frac{214\pi}{105}\,(G\M)^2\int_{0}^{\infty}\dd\omega\,\omega\,\frac{\dd E_Q}{\dd\omega}\,,
 \label{eq:boot-tt}
\end{equation}
with $\dd E_Q/\dd\omega$ the spectrum of the Newtonian quadrupole, and likewise for the ellipse, with the sum over the harmonics in place of the integral (see App.~\ref{app:outlook}). This is \eqref{eq:boot-K} with $K_{\rm TT}(\omega)=\frac{107\pi}{210}\,G\M\,\omega$, and from \eqref{eq:boot-PK} we find
\begin{equation}
 \Pl_{\rm TT}=\frac{214}{105}\,(G\M)^2\int_0^\infty\dd\xi\;\xi\;\T(-\ii\xi)\,.
 \label{eq:boot-Ptt}
\end{equation}
Compared with \eqref{eq:P-T-intro}, the only change besides the coupling is one more power of $\xi$. This is also what the picture of \S\ref{sec:planck} suggests. Since $1/\tau^2=\int_0^\infty\dd\xi\,\xi\,e^{-\xi|\tau|}$, the tail-of-tail is the same superposition of interactions of finite range as the tail, now weighted with the inverse of the range, and each of them brings its own Planck factor. For the Newtonian waveform of \S\ref{sec:hamiltonian}, the difference of the continued scattering actions minus \eqref{eq:boot-Ptt} closes again on the poles of the Planck factor, with $p\,E_{\rm line}(p)$ in place of $E_{\rm line}(p)\log p$ in \eqref{eq:newton-poles}, and we recover the orbit average of the 5.5PN Hamiltonian in~\cite{Pratten:2026tot} (see App.~\ref{app:outlook}).\vskip 4pt

The same reasoning applies to any interaction which is quadratic in the multipole moments and diagonal in the frequency, such as powers of the logarithm, which follow from \eqref{eq:boot-PK} by varying the power of the frequency. At higher PN orders the tail-of-tail involves other multipoles, each with its own coefficient, and the harmonics displaced by the precession, as in \S\ref{sec:5PN}. Interactions that are not diagonal in the frequency, such as the nonlinear memory, on the other hand, require a separate analysis. We leave these extensions for future work.\vskip 4pt

Let us turn now to the third question, for which a strategy similar to that of the polynomial in \eqref{eq:boot-Pl} may be implemented. Throughout the B2B derivations, here and in~\cite{Kalin:2026mtb}, the waveform entering the maps is evaluated on local dynamics. The conservative tail, however, modifies the motion itself, and with it the waveform. Once the radial action is known, the shift in the
frequencies of the bound orbit can be readily computed. To find the change in the amplitude of a harmonic we also
need the change in the motion within one period, encoded in the multipole moments. Consider for instance the leading conservative tail acting on the Newtonian quadrupole, $I_{ij}=\mu\,x^{\langle i}x^{j\rangle}$. Varying the interaction in \eqref{eq:dS} leaves one quadrupole in the force, weighted by the
logarithm of its frequency,
\begin{equation}
 F^{\,i}_{\rm tail}(t)=-\frac{8G^2\M\,\mu}{5}\,x^j(t)\int_{-\infty}^{\infty}\frac{\dd\sigma}{2\pi}\,
 e^{-\ii\sigma t}\,\sigma^6\log|\sigma|\;I_{ij}(\sigma)\,,
 \label{eq:boot-force}
\end{equation}
with $I_{ij}(\sigma)$ the Fourier transform of the quadrupole, as in \eqref{eq:transforms}. Here $\sigma$ is the frequency at which the quadrupole drives the
motion, while $\omega$ in \eqref{eq:transforms} is the frequency at which we observe the
perturbed waveform. As before, the quadrupole in \eqref{eq:boot-force} drives the motion
only at the harmonics of the bound orbit. We can thus, once again, replace the
logarithm by $L_*$ plus a polynomial, $\Pi(s)$, this time with $s=\sigma^2/\Omega_*^2$. Each power of $s$ gives a local
force on the unperturbed orbit, whose effect on $T_rW^b_{\ell m,k}$,
including the shift of the harmonic, can in principle be obtained from
the corresponding scattering waveform through \eqref{eq:waveform-map-intro}.\footnote{There is, however, a subtlety. The B2B map relates the two orbits at fixed
total energy and angular momentum, and the tail interaction itself carries
part of these conserved quantities. From the first law~\cite{Blanchet:2017rcn},
their determination involves differentiating the orbit average of the
interaction with respect to the orbital frequencies. The polynomial must therefore reproduce
not only the value of the logarithm at each harmonic of the force, $\sigma=p\,\Omega_r$, $\Pi(p^2)=\log p$, but also
its slope, $\Pi'(p^2)=\frac{1}{2p^2}$.}\vskip 4pt

The simplest illustration is a circular orbit, for which the only nonzero frequency of the
quadrupole is $|\sigma|=2\Omega_\phi$, and the force is radial. At fixed $\Omega_\phi$ it shifts
the radius of the orbit, and with it the amplitude of the mode. In the convention of
\S\ref{sec:hamiltonian} we find 
\begin{equation}
 \left.\frac{\delta|U^b_{22}|}{|U^b_{22}|}\right|_{\Omega_\phi}
 =\frac{512}{15}\,\nu x^4\,\log\big(4GM e^{\gamma_E}\Omega_\phi\big),\qquad x=(GM\Omega_\phi)^{2/3}\,.
 \label{eq:boot-circular}
\end{equation}
In this case, taking $\Omega_*=\Omega_\phi$, the only
harmonic entering the force sits at $s=4$. Hence even a
constant weight, $\Pi=\log2$, suffices to reproduce
\eqref{eq:boot-circular} at fixed frequency. At fixed
energy or angular momentum we also need the slope of the
logarithm, as discussed above, such that we may take
$\Pi(s)=\log2+(s-4)/8$. We illustrate both cases in
App.~\ref{app:outlook}. We leave the application of the
waveform map to the resulting local forces for future
work.\vskip 4pt

Finally, returning to the first question, one may ask whether in the probe limit the waveform itself can be kept to all
orders in $G$, such that no truncation is needed. As anticipated in~\cite{Kalin:2026mtb}, the compatibility of monopole tails
with the frequency-space correspondence motivates extending the waveform map to a
Schwarzschild or Kerr background. The correction in \eqref{eq:correction} at 1SF order would
then be built from the continued waveform of black-hole perturbation theory. The radial
solutions that enter this waveform have
been resummed in the PM and PN expansions at each order in the soft limit,
$GM\omega\ll1$~\cite{Cipriani:2025ufz}. The contour arguments of App.~\ref{app:PN} would have to be revisited
in this case, since this waveform has a richer structure in the complex frequency plane. The
quasinormal modes give poles in the lower half-plane, which the lower side of the bound contour sweeps
as it is turned onto the negative imaginary axis. The renormalized angular momentum of the MST
solutions has branch points on the real and on the imaginary frequency axes. At the nearest of them the
two solutions are exchanged and the waveform remains regular~\cite{Parra-Martinez:2026gwu}. These features occur at frequencies of order the inverse mass of the black
hole and are invisible at any fixed PN order. Whether the contour can still be turned, and
which poles would then contribute to the map, are questions we leave for future work.

\paragraph{Acknowledgments.} I am deeply indebted to Gregor K\"alin---with whom the B2B correspondence was originally developed---for many years of close and fruitful collaboration, and for the several enlightening discussions that have shaped our work. I wish him all the very best in the next chapter of his career. I would also like to thank Julio Parra-Martinez for useful conversations. {\it AI~disclaimer:} The scientific ideas, conceptual framework, and research strategy are entirely our own. The present paper is a natural continuation of the earlier work in \cite{Kalin:2019rwq,Kalin:2019inp,Cho:2021arx}. Notably, the extension of the B2B map to waveforms recently introduced in \cite{Kalin:2026mtb} was essential in establishing the analytic continuation of the nonlocal-in-time tail action. I~employed Anthropic Claude and OpenAI Codex primarily to assess the rigor of contour arguments and to assist with algebraic and numerical tests of the map. Claude and ChatGPT also assisted with manuscript preparation. I take full responsibility for the content of the paper.
\appendix
\addtocontents{toc}{\protect\setcounter{tocdepth}{1}}
\section{The tail map for local PN sources}
\label{app:PN}

\begin{figure}[t!]
\centering
\begin{tikzpicture}[x=.6cm,y=.6cm,font=\footnotesize,
  plane/.style={gray!70},
  corner/.pic={\draw[gray!55](-.42,.36)--(-.42,-.34)--(.46,-.34);}]
 \begin{scope}
  \node at(0,4.1){(a) analyticity};
  \pic at(3.7,3.4){corner}; \node[plane] at(3.75,3.45){$w$};
  \fill[routea!13](-2.7,0) arc(180:360:2.7)--cycle;
  \draw[gray!25](-4,0)--(4,0);
  \draw[rem,thick](0,0)--(0,2.1);
  \fill[rem](0,2.1) circle(1.2pt);
  \node[rem,anchor=south] at(0,2.2){$\beta$};
  \draw[routea!45,thick,densely dashed](0,0)--(-35:3.3);
  \draw[routea,thick,arr](.12,0)--(.12,-3.4);
  \draw[routeb,thick,arr](-.12,-3.4)--(-.12,0);
  \fill(0,0) circle(1pt);
  \node[anchor=south east] at(-.1,.02){$0$};
  \draw[gray!75,-{Stealth[scale=.9]}](-80:1.7) arc(-80:78:1.7);
  \draw[gray!75,-{Stealth[scale=.9]}](-100:1.7) arc(-100:-258:1.7);
  \node[gray!90,anchor=west] at(1.75,1.55){$\arg\omega\to\pi$};
  \node[gray!90,anchor=east] at(-1.75,1.55){$\arg\omega\to-\pi$};
  \node[anchor=west] at(.3,-3.15){legs};
  \node[routea!85] at(-1.75,-2.6){decay};
 \end{scope}
 \begin{scope}[shift={(10.4,0)}]
  \node at(0,4.1){(b) decay};
  \pic at(3.7,3.4){corner}; \node[plane] at(3.75,3.45){$w$};
  \draw[gray!25](-4,0)--(4,0);
  \draw[rem,thick](0,0)--(0,1.7);
  \fill[rem](0,1.7) circle(1.2pt);
  \draw[bound!70,thick,densely dashed](0,0) circle(3);
  \draw[bound,thick,arr](-86.4:1.9) arc(-86.4:266.4:1.9);
  \draw[routea,thick,arr](.12,0)--(.12,-1.896);
  \draw[routeb,thick,arr](-.12,-1.896)--(-.12,0);
  \foreach \a in {35,145,215,325}{\draw[gray!75,-{Stealth[scale=.9]}](\a:2.9)--(\a:2.05);}
  \fill(0,0) circle(1pt);
  \node[rem,anchor=west] at(.15,1.0){$\beta$};
  \node[anchor=east] at(-1.7,3.3){$r=0$};
  \draw[gray!70,-{Stealth[scale=.9]}](-1.65,3.2)--(-.12,1.85);
  \node[bound!85,anchor=west] at(2.35,-2.35){$|w|=1$};
 \end{scope}
 \begin{scope}[shift={(0,-9.7)}]
  \node at(0,4.1){(c) scattering path};
  \pic at(3.7,3.4){corner}; \node[plane] at(3.75,3.45){$v$};
  \draw[gray!25](-4,-1.6)--(4,-1.6);
  \draw[gray!25](0,-2.9)--(0,2.9);
  \draw[gray!25,densely dashed](-4,1.6)--(0,1.6);
  \draw[routea,thick,arr](-4,-1.6)--(0,-1.6);
  \draw[bound,thick,arr](0,-1.6)--(0,1.6);
  \draw[gray!80,thick,arr](0,1.6)--(4,1.6);
  \fill(0,-1.6) circle(1pt);
  \fill(0,1.6) circle(1pt);
  \node[anchor=north west] at(.1,-1.65){$0$};
  \node[anchor=north west] at(.1,1.55){$\ii\pi$};
  \node[routea,anchor=north] at(-2,-1.75){incoming};
  \node[gray!90,anchor=south] at(2,1.75){outgoing};
  \fill[rem](-2,.1) circle(1.4pt);
  \node[rem,anchor=south] at(-2,.25){$r=0$};
 \end{scope}
 \begin{scope}[shift={(10.4,-9.7)}]
  \node at(0,4.1){(d) to the ellipse};
  \pic at(3.7,3.4){corner}; \node[plane] at(3.75,3.45){$e$};
  \draw[gray!25](-4,-1.8)--(4,-1.8);
  \draw[gray!25](-2.8,-2.9)--(-2.8,2.9);
  \draw[bound,thick,arr](-2.8,1.25) arc(90:0:3.05);
  \draw[bound,thick,arr](.25,-1.8)--(2.2,-1.8);
  \fill[routea](-2.8,1.25) circle(1.5pt);
  \fill[bound](2.2,-1.8) circle(1.5pt);
  \fill(-2.8,-1.8) circle(1pt);
  \node[anchor=north east] at(-2.85,-1.9){$0$};
  \fill(.25,-1.8) circle(1pt);
  \node[anchor=north] at(.25,-1.95){$\frac12$};
  \draw[gray!60](3.3,-1.93)--(3.3,-1.67);
  \node[anchor=north] at(3.3,-1.95){$1$};
  \node[anchor=east] at(-2.9,1.25){$\ii|e|$};
  \node[routea,anchor=south west] at(-2.75,1.4){reference sheet};
  \node[gray!90,anchor=south west] at(-.35,.45){$|e|$ fixed};
  \node[bound,anchor=south] at(2.2,-1.65){ellipse};
 \end{scope}
\end{tikzpicture}
\caption{A guide to the steps of this appendix. (a) Near $w=0$ the Fourier factor decays in a
sector (shaded) around the legs, which lie opposite the inner cut (red). They turn with
$\arg\omega$ (dashed), and reach the cut at $\arg\omega=\pm\pi$ (\S\ref{sec:forbidden}).
(b) The circle of the loop is shrunk from $|w|=1$ until it runs just outside the tip of the inner
cut, $w=\beta$, where $r=0$ (\S\ref{app:frequency}). (c) The anomaly path of the continued
encounter, with its incoming and outgoing parts joined along the imaginary axis, away from $r=0$ (\S\ref{app:ray}). (d) The continuation to a physical ellipse at fixed binding energy (\S\ref{sec:physical}).}
\label{fig:appA}
\end{figure}
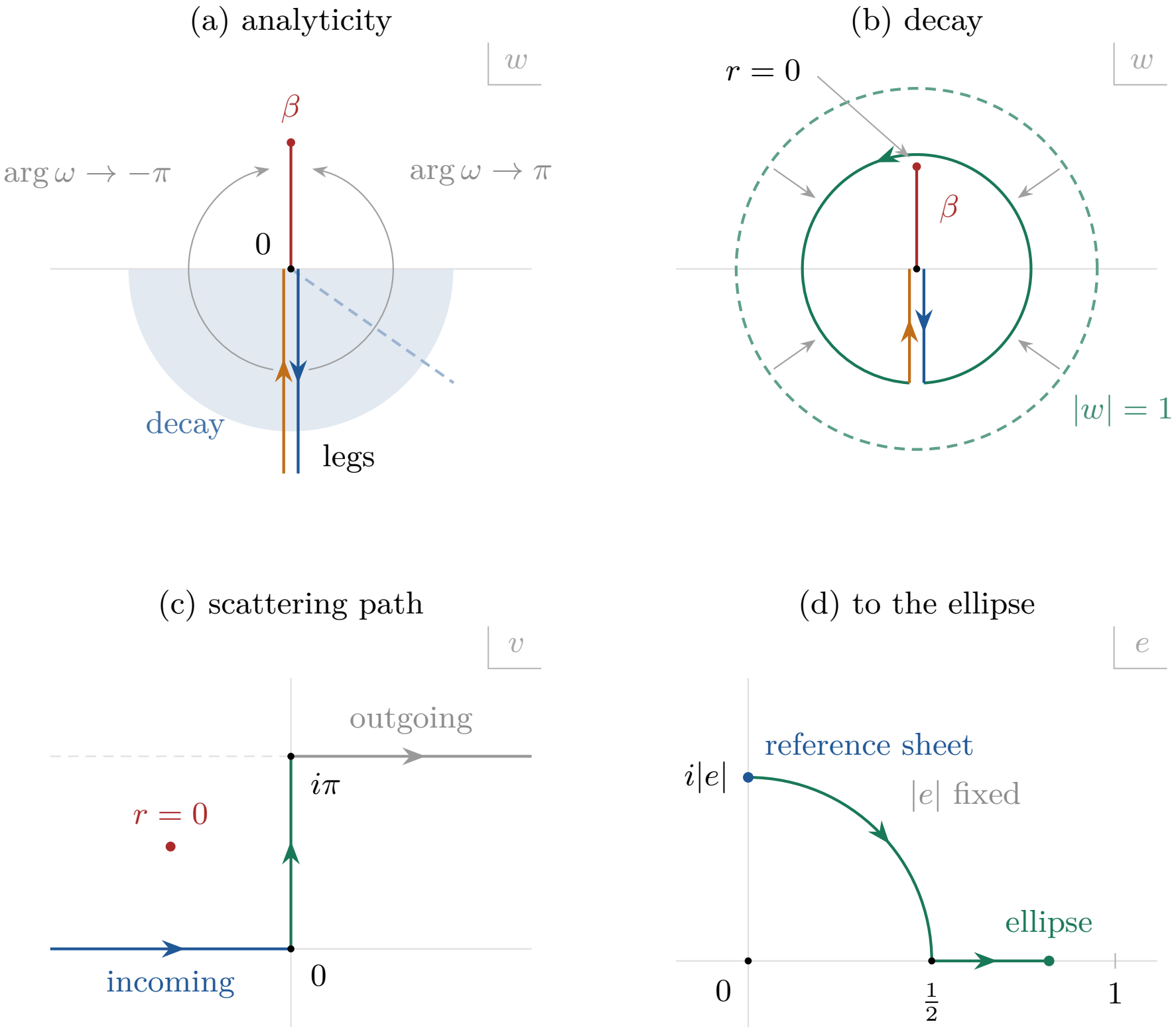

In \S\ref{sec:tail} we turned two frequency contours onto the imaginary axis, the loop around the
harmonics of the bound action and the ray of the continued scattering spectrum
(Fig.~\ref{fig:contours}). Here we show why this is allowed for the local PN sources
of~\cite{Kalin:2026mtb}. We show why the bound waveform is analytic in the plane cut along the negative real axis (\S\ref{sec:forbidden}), why $\T$ decays at large frequency (\S\ref{app:frequency}), how the scattering spectrum is followed along the energy route and the
root-exchanging path (\S\ref{app:ray}), and how the result is carried to physical ellipses
(\S\ref{sec:physical}). All these steps are sketched in Fig.~\ref{fig:appA}. For the sake of completeness, we use the same notation as in App.~A of~\cite{Kalin:2026mtb}.

\subsection{The bound waveform in the anomaly plane}
\label{sec:passages}

We parametrize the continued encounter by a (complex) radial anomaly $v$, with $r=\frac{r_++r_-}{2}-\frac{r_+-r_-}{2}\cosh v$, such that the turning points sit at $v=0$ and $v=\ii\pi$ at every PN order. At Newtonian order the separation and the clock are given by
\begin{equation}
 r=a\,(1-e\cosh v)\,,\qquad \Omega_r t=\ii\,(e\sinh v-v)\,,
 \label{eq:anomaly-v}
\end{equation}
with $a$ the semi-major axis. On the bound orbit $v=\ii u$, with $u$ the eccentric anomaly, such that $r=a(1-e\cos u)$ and $\Omega_rt=u-e\sin u$.\vskip 4pt

The anomaly plane is that of $w=e^v$, and three of its features matter here (Fig.~\ref{fig:w}). One radial period is one turn around the unit circle, from
periastron at $w=1$ through apoapsis at $w=-1$. Infinite separation lies at $w=0$ and $w=\infty$, that is, at ${\rm Re}\,v\to\mp\infty$, which
the incoming and the outgoing exterior passages reach along radial legs. As it was shown in \cite{Kalin:2026mtb}, the separation vanishes at $w=\beta$, with $\beta=e/(1+X)$, inside the circle, and at $\beta^{-1}$, outside it. At each PN order the local sources are
built from the positions and velocities and from powers and logarithms of the separation, so that these
points, together with $0$ and $\infty$, are their only singularities, joined by cuts. On the reference
sheet the inner cut runs along the positive imaginary axis.\vskip 4pt

The continued encounters of \S\ref{sec:encounters} are integrals in this plane, with the passages
in \eqref{eq:passages} given by the two radial legs and the circle. The bound waveform at generic
frequency, $\Win$ in \eqref{eq:Upm-pass}, contains, besides the bound period, only the incoming passage. It corresponds to the integral along the loop in the third panel of Fig.~\ref{fig:w}, which leaves $w=0$ along the blue leg and returns along the orange one, with the integrand on the way back multiplied by $e^{\ii\Theta_m}$. Between the harmonics these two legs no longer cancel, and the loop still reaches infinite separation. Analyticity and decay in the frequency then hinge on the behavior of the integrand along the legs, which we study next.

\subsection{Analyticity in the frequency}
\label{sec:forbidden}
With $\lambda=\omega/\Omega_r$, the clock in \eqref{eq:anomaly-v} turns the Fourier factor into
$e^{\ii\omega t}=e^{\lambda(v-e\sinh v)}=w^{\lambda}e^{-\lambda e(w-w^{-1})/2}$ (see \S\ref{sec:encounters}).
Infinite separation at $w=0$ is reached at infinite time, $\Omega_rt\simeq-\ii e/(2w)$, where the
Fourier factor is dominated by $e^{\lambda e/(2w)}$. It decays when the leg approaches the origin from the direction in which $\lambda e/w$ is negative,
\begin{equation}
 \arg w=\arg(\lambda e)+\pi\,,
 \label{eq:ends}
\end{equation}
or from any direction in an open sector around it (Fig.~\ref{fig:appA}a). At positive frequency on the reference sheet this is
the negative imaginary axis, along which the incoming passage of \S\ref{sec:encounters} leaves the
period at $w=-\ii$ and runs to $t\to+\ii\infty$. On a physical ellipse it is the negative real axis. In
both cases the leg lies opposite the inner cut, and within the sector the exponential controls every
power and logarithm of the separation that the source can produce.\vskip 4pt

At fixed eccentricity, changing $\arg\omega$ changes the direction
of decay in \eqref{eq:ends} by the same angle. We deform the legs
near $w=0$ to follow this direction. Starting opposite the inner cut,
they reach it when $\arg\omega=\pm\pi$, so that $\Win$ is
analytic in the plane cut along the negative real axis. The two continuations of the incoming passage
discussed in \S\ref{sec:encounters} pass the inner cut on opposite sides, and differ by the integral
$\Delta\Sin$ along a closed path from $w=0$ once around the circle and back. By
\eqref{eq:Upm-pass} the jump of $\Win$ across the cut is then
\begin{equation}
 \Win(\omega+\ii0)-\Win(\omega-\ii0)=\Big(1-e^{\ii\Theta_m}\Big)\,\frac{\Delta\Sin}{T_r}\,,
 \qquad\omega<0\,.
 \label{eq:monodromy}
\end{equation}
It is finite, since the legs can always be tilted slightly into the sector of decay, and it vanishes at
the harmonics. At Newtonian order the closed path is the loop itself, and \eqref{eq:monodromy} reduces
to the relation $\Win(e^{2\pi\ii}\omega)=e^{\ii\Theta_m}\Win(\omega)$ of \S\ref{sec:encounters}.
Beyond Newtonian order the integrand has logarithms of its own along the inner cut, such as
$\log(1-\beta/w)$ in the angle \eqref{eq:5pn-log-branch} for $m\neq0$, while for $m=0$ the first such
term enters at 2PN. They add to the jump, but leave it finite and zero at the harmonics.\vskip 4pt

The partner $W^b_{{\rm out},\ell,-m}(-\omega)$ is the image of $\Win$ under time reversal, $v\to-v$ or $w\to1/w$,
and has the same cut by \eqref{eq:time-reversal}, and so do the weights \eqref{eq:Eline-intro2} and
$\T$. In the open right half-plane the only singularities of $\T$ are therefore the poles at the
harmonics of positive frequency of \S\ref{sec:spectrum}, which include those lifted from zero by
precession (\S\ref{sec:5PN}).
Finally, at small frequency the integral along the legs reaches far into the exterior passage, where the radiation falls
off. At each PN order the time derivative of a mode decays as $1/r^2$, up to logarithms, so that its
integral converges and $\omega\Win$ stays bounded. When a denominator vanishes at zero frequency,
$e^{\ii m\Delta\phi}=1$, the same factor multiplies the passage in \eqref{eq:Upm-pass}, so that $\Win$
itself is bounded and the weight vanishes as $\omega^2$. In either case the small arc on which the contours of
\S\ref{sec:tail} go around the origin gives no contribution, even with the logarithm of the tail.

\subsection{Decay at large frequency}
\label{app:frequency}

To turn the bound contour onto the imaginary axis we must also discard its large arcs, and for this $\T$
must decay at large $|\omega|$ in the right half-plane. For positive real $\omega$, the modulus of the Fourier factor is
$e^{-\omega\,{\rm Im}\,t}$, so the decay is weakest where ${\rm Im}\,t$ is smallest. As the circle of the loop is shrunk towards the inner cut, this minimum rises, until the circle
touches the tip of the cut, $w=\beta$, where $r=0$ (Fig.~\ref{fig:appA}b). Since
$\dd t/\dd v\propto r$ by \eqref{eq:anomaly-v}, this is also a saddle point of the Fourier phase. On the
reference sheet the clock there is
\begin{equation}
 t_*=\frac{T_r}{4}+\ii\tau_*\,,\qquad \Omega_r\tau_*=-\log|\beta e^X|\,.
 \label{eq:tstar}
\end{equation}
For $\tau_*>0$ the Fourier factor at the
saddle decays as $e^{-\omega\tau_*}$ at large positive frequency. This requires $|\beta|e^X<1$, and with
$|\beta|=|e|/(1+X)$ and $X^2=1+|e|^2$ it holds for $|e|\lesssim 0.67$, or $X\lesssim 1.2$.\footnote{This is the
Laplace limit at which the point $r=0$ reaches real time and the series solution of Kepler's equation
in powers of $e$ ceases to converge. At Newtonian order, $\tau_*$ is also the rate of the Debye asymptotics of the Bessel functions in \eqref{eq:newton-Ub}.} We work in this region of the reference sheet. With the circle just outside the tip of the inner cut, the whole loop then lies where the Fourier factor decays. The bound on $X$ restricts only the reference orbits on which we establish the map.  The map extends to every $X>1$ by continuation along the imaginary axis (\S\ref{app:ray}), and physical ellipses are later reached from
$|e|\leq\frac12$ via analytic continuation (\S\ref{sec:physical}).\vskip 4pt

Off the real axis the modulus of the Fourier factor is $e^{-{\rm Re}\,\omega\,{\rm Im}\,t-{\rm Im}\,\omega\,{\rm Re}\,t}$,
such that the real part of the clock now matters as well. In the right half-plane we can bring the legs
in within the sector of decay around \eqref{eq:ends}, along the positive real $w$ axis for
${\rm Im}\,\omega>0$ and along the negative real axis for ${\rm Im}\,\omega<0$. The circle is thus entered where
the leg meets it, at the angle of periastron, $\arg w=0$, for ${\rm Im}\,\omega>0$, and half a
period earlier, at that of apoapsis, $\arg w=-\pi$, for ${\rm Im}\,\omega<0$. In the first case ${\rm Re}\,t$ stays positive along the loop, and the
waveform still decays. In the second, ${\rm Re}\,t$ stays below its value at apoapsis, $T_r/2$, by a
finite margin, since the circle lies inside $|w|=1$. The waveform then grows more slowly than
$e^{|{\rm Im}\,\omega|T_r/2}$, and the weight, which is quadratic in it by \eqref{eq:Eline-square2}, more
slowly than $e^{|{\rm Im}\,\omega|T_r}$, as required in \S\ref{sec:lines}. Below the real axis, the factor
$1/(1-e^{\ii\Theta_m})$ in $\T$ is, up to a sign, the sum over the earlier periods in \eqref{eq:planck-theta},
i.e., the Planck factor. It falls as $e^{-|{\rm Im}\,\omega|T_r}$ and compensates this growth. Away from
the poles we thus have, up to powers of the frequency,
\begin{equation}
 |\T(\omega)|\lesssim e^{-2d\,{\rm Re}\,\lambda-2h\,|{\rm Im}\,\lambda|}\,,\qquad {\rm Re}\,\lambda\geq0\,,
 \label{eq:T-decay}
\end{equation}
with positive constants $d$ and $h$ set by the radius of the circle. Only finitely many $m$ enter at each
PN order, so the large arcs can cross the real axis between neighboring harmonics, e.g., at
$|\omega|=(p+\frac12)\Omega_r$ without precession, at a fixed distance from all of them, where
\eqref{eq:T-decay} applies, and they vanish even with the logarithm. The two sides of the bound contour can then be turned onto the imaginary
axis and, conversely, the integral in \eqref{eq:AP-axis} can be closed on the harmonics.

\subsection{Continuing the scattering action}
\label{app:ray}
For the scattering action we start from the integral over positive real frequencies on the physical
hyperbola and continue the orbit itself. The frequency ray must then turn with the energy, such that the
spectrum keeps decaying at large frequency, and, as for the bound waveform, the point $r=0$ tells us how. Along the route the
clock of the encounter is $n_st=e_s\sinh v-v$ at leading order, with $n_s=p_\infty^3/GM$ and $e_s$ the mean motion and the eccentricity of the hyperbola, and the
Fourier factor is $e^{\ii\alpha(e_s\sinh v-v)}$, with $\alpha=\omega/n_s$. It is convenient to write $Y\equiv jp_\infty$,
which is real on the physical hyperbola, such that $e_s=\sqrt{1+Y^2}$. On the reference sheet $Y=\ii X$.
The encounter first reaches $r=0$, where $e_s\cosh v=1$,
at $v_*=\ii\arctan Y$, at the time $\ii(Y-\arctan Y)/n_s$, which has a positive imaginary part. On the
line through $v_*$ parallel to the real axis, $v=v_*+\varrho$ with $\varrho$ real, passed just below $v_*$, the Fourier factor decays everywhere: with
$\hat\alpha=\alpha/|\alpha|$ the direction of the ray, its modulus is $e^{-|\alpha|D}$, with
\begin{equation}
 D=\mathrm{Re}\,[\hat\alpha(Y-\arctan Y)]+\mathrm{Re}\,(\hat\alpha Y)(\cosh\varrho-1)
 +\mathrm{Im}\,\hat\alpha\,(\sinh\varrho-\varrho)\,.
 \label{eq:raycond}
\end{equation}
The first term is the damping at $r=0$, the other two the damping at large separation.\vskip 4pt

Along the energy route $p_\infty=e^{\ii\theta}s$ at fixed $J$, with $\theta$ from $0$ to $\pi/2$, so
that $Y=e^{\ii\theta}js$ turns from the positive real axis onto the positive imaginary one. With $\hat\alpha=1$, the damping $D$ in \eqref{eq:raycond}
stays positive for $\theta<\pi/6$. Further along, however, the point
$r=0$ moves into growth, and at the end of the route ${\rm Re}\,(Y-\arctan Y)=-\pi/2$. The cure is to
keep the two distant parts of the encounter, which still decay, and to route the path around the middle.
We take the incoming part along the real $v$ axis and the outgoing part shifted by $\ii\pi$, joined
along the imaginary axis between the two turning points, which on the reference orbit is the half period from periastron to apoapsis (see Fig.~\ref{fig:appA}c),
\begin{equation}
 -\infty\ \longrightarrow\ 0\ \longrightarrow\ \ii\pi\ \longrightarrow\ +\infty+\ii\pi\,.
 \label{eq:broken-line}
\end{equation}
Since $\sinh(v+\ii\pi)=-\sinh v$, the dominant term $e_s\sinh v$ now has the same sign at both ends, and
once the route has left the physical hyperbola a single direction of the ray, in the third quadrant of
$\hat\alpha$, makes the Fourier factor decay along the path, for every $X>1$. To see this, let
$\psi\equiv\arg(e_s-1)$, with $0<\psi<\pi$ away from the physical hyperbola, and take
$\hat\alpha=-\ii\,e^{-\ii\psi/2}$. We parametrize the three segments of \eqref{eq:broken-line} as $v=-\varrho$, $v=\ii u$ and
$v=\ii\pi+\varrho$, with $\varrho\geq0$ measured from the two corners and $0\leq u\leq\pi$. The damping $D=\mathrm{Im}\,[\hat\alpha(e_s\sinh v-v)]$ then becomes
\begin{equation}
\begin{aligned}
 D&=\cos\tfrac\psi2\,\Big[|e_s-1|\sinh\varrho+\sinh\varrho-\varrho\Big]\,,\\
 D&=\sin\tfrac\psi2\,\Big[|e_s-1|\sin u+u-\sin u\Big]\,,\\
 D&=\cos\tfrac\psi2\,\Big[|e_s-1|\sinh\varrho+\sinh\varrho+\varrho\Big]+\pi\sin\tfrac\psi2\,,
\end{aligned}
 \label{eq:broken-damping}
\end{equation}
respectively, which are positive for $\varrho>0$ and $0<u\leq\pi$. The damping vanishes only at the corner $v=0$, which
we round off within the half-plane $\mathrm{Im}\,[\hat\alpha(e_s-1)v]>0$ that contains the two segments meeting there. Through $\psi$, this ray depends on the energy, and it differs from the ray $\hat\alpha=1$ of the physical spectrum. Early in the energy route and at sufficiently large $X$, we can first turn the frequency ray while keeping the line through $v_*$ fixed, and then bend it into the broken line of \eqref{eq:broken-line} on that same
ray, without crossing a singularity. Indeed, there $\psi\simeq\theta$, such that
${\rm Re}\,(\hat\alpha Y)=X\sin(\theta-\frac\psi2)$ exceeds $|{\rm Im}\,\hat\alpha|=\cos\frac\psi2$, and
\eqref{eq:raycond} stays positive up to the ray of \eqref{eq:broken-damping}. The zeros of $r$ are at
$\pm v_*$, up to multiples of $2\pi\ii$. For $\theta>0$ the zero at $v_*$ lies to the left of the imaginary axis,
at ${\rm Re}\,v_*=-{\rm Im}\arctan Y<0$, with $0<{\rm Im}\,v_*<\pi/2$. It is therefore not enclosed between
the line, passed below it, and the broken line, which passes to its right, and no other zero has
$0\leq{\rm Im}\,v\leq\pi$. The Fourier factor also decays on the arcs at infinity that join the ends of
the two paths. The two integrals agree at sufficiently large $X$ and hence throughout the early
part of the route by analytic continuation in $Y$, even where each path requires its own ray of decay.\vskip 4pt

At the end of the route $Y=\ii X$, and the encounter has become the reference orbit of \eqref{eq:anomaly-v}, with
$e_s\to e$ and $n_s\to-\ii\Omega_r$, so that $\omega=-\ii\Omega_r\alpha$. The third quadrant of $\hat\alpha$ is then the
second quadrant of the frequency plane, and the Fourier factor decays along \eqref{eq:broken-line} in
every direction between the ray of \eqref{eq:broken-damping} and the positive imaginary axis, where $\alpha=-\xi/\Omega_r$.
At this final energy we can therefore turn the ray onto $\omega=\ii\xi$, as in \S\ref{sec:tail} (see
Fig.~\ref{fig:contours}b). Along the
root-exchanging path of the reflected encounter, $J\to e^{\ii\pi}J$, $Y$ turns from $\ii X$ to
$-\ii X$ through the left half-plane. In its interior the line through $r=0$ decays again, and at its
two ends a slight bend of the path at large separation restores the decay there, such that the ray
can stay on the axis. On the common ray each waveform keeps the branch of its own encounter, as in
\eqref{eq:newton-routes}. Since the spectrum decays at large frequency, and stays bounded at small
frequency by the same falloff of the radiation as in \S\ref{sec:forbidden}, neighbouring rays give the
same integral, and we may subtract the two scattering actions on $\omega=\ii\xi$ as in
\eqref{eq:continued-action}. Together with \S\ref{app:frequency}, this gives \eqref{eq:P-T-intro} on the
reference orbits with $\tau_*>0$.\footnote{For the expansion at large $X$ in \S\ref{sec:hamiltonian},
the harmonic sum no longer converges once $\tau_*<0$, but the integrals along the imaginary axis still
do, and they continue the map to every $X>1$.}

\subsection{From the reference sheet to physical ellipses}
\label{sec:physical}
As for the waveform map~\cite{Kalin:2026mtb}, to reach a physical ellipse we continue in the eccentricity at fixed binding energy. Starting from a reference sheet, with $|e|\leq\frac12$, we turn $e$ to the real
axis, avoiding $e=0$, and then follow the real axis to the desired $0<e<1$ (Fig.~\ref{fig:appA}d). Each element of the map survives this continuation. The harmonic sum converges,
because a circle around the inner cut on which the Fourier factor decays can be kept throughout, of
radius $1/3$ on the turn and just inside the unit circle on the real axis. The integral for $\Pl$
converges, because the real part of the clock along the loop at $\omega=-\ii\xi$ stays below $T_r/2$ by a finite margin, so that the Planck factor still wins over the squared waveform. The poles enclosed by the bound
contour do not cross it. At weak binding the frequencies with $p=k+m\neq0$ are close
to $p\Omega_r$, so their real parts keep the sign of $p$ throughout the continuation. For $p=0$ and
$m\neq0$, precession lifts the frequency from zero to $3m\epsilon\,\Omega_r/(1-e^2)$ at leading order.
Its real part keeps the sign of $m$ since ${\rm Re}\,(1-e^2)>0$ along the path. Finally, on the upper imaginary axis
the term with $\T(\ii\xi)$ in \eqref{eq:continued-action} loses its damping once $t_*$ becomes
imaginary. We therefore tilt its ray slightly towards positive real frequency before we turn $e$, which
the same circles allow.\vskip 4pt

On the physical ellipse the circle gives the bound harmonics and \eqref{eq:correction} gives $\Pl$ on
the lower imaginary axis, such that \eqref{eq:P-T-intro} holds there. In the anomaly plane the difference between the two imaginary parts discussed in \S\ref{sec:tail} comes from the conjugation. It acts as $w\to-1/w^*$, or $v\to\ii\pi-v^*$, on the reference sheet, which exchanges the two
turning points and leads to \eqref{eq:conj-W}, and as $w\to 1/w^*$ (or $v\to-v^*$) on the ellipse, which fixes each of
them and leads to \eqref{eq:ImP-ellipse}.

\section{The tail at relative 1PN order}
\label{app:newton}

At relative 1PN order two things change with respect to the Newtonian map: the mass octupole and
the current quadrupole start to contribute, and the harmonics of each mode are displaced by the precession. Both are already
contained in the continued waveform, and here we make them explicit. We write the weights and their
residues at the shifted harmonics (\S\ref{app:5pn}), and give the details of the 5PN isotropic Hamiltonian of
\S\ref{sec:5PN} (\S\ref{app:iso-5pn}).

\subsection{Mode weights and shifted harmonics}
\label{app:5pn}

The weights in \eqref{eq:5pn-residue-coefficients} receive contributions from all three quadrupole
modes and from the leading mass octupole and current quadrupole. At leading order the time measure
supplies $A=e\cosh v-1$, and the position components $x\mp\ii y$ supply
$B_\pm=e-\cosh v\pm X\sinh v$ after removing the orbital scales.
Thus $B_+$ is the $B$ of the waveform calculation~\cite{Kalin:2026mtb}. Each moment multiplied
by the time measure is then a Laurent polynomial in $w=e^v$. On the contour $\mathcal C$ formed by
the difference of the two paths in \eqref{eq:1pn-Ub}, each power $w^n$ gives
\begin{equation}
 \frac{1}{2\pi\ii}\oint_{\mathcal C}\frac{\dd w}{w}\;w^{\lambda+n}\,e^{-\frac{\lambda e}{2}(w-w^{-1})}=J_{\lambda+n}(\lambda e)\,.
 \label{eq:5pn-loop-J}
\end{equation}
Multiplying the moments by the time measure gives
\begin{equation}
 P_{\pm2}=A\,B_\pm^2\,,\quad P_0=-\sqrt{\tfrac23}\,A^3\,,\qquad
 P^{\rm oct}_{\pm3}=A\,B_\pm^3\,,\quad P^{\rm oct}_{\pm1}=A^3B_\pm\,,\qquad
 P^{\rm cur}_{\pm1}=A\,B_\pm\,.
 \label{eq:5pn-P0}
\end{equation}
Here $A B_\pm^2$ comes from the two quadrupole moments $(x\mp\ii y)^2$, while $A^3$ comes
from $x^2+y^2$. The octupole carries one more power of position; in the current quadrupole
the angular momentum $L=x\dot y-y\dot x$ accompanies $x\mp\ii y$. In particular,
$P_{+2}=\sum_n c_n w^n$ in \eqref{eq:1pn-Ub}. With $[P]_n$ the coefficient of $w^n$, write
\begin{equation}
 u_m(\lambda)\equiv\sum_n[P_m]_n\,J_{\lambda+n}(\lambda e)\,,
 \label{eq:5pn-u0}
\end{equation}
such that $T_rU^b_{2m}=N_\lambda\,u_m$, as in \eqref{eq:newton-Ub} and \eqref{eq:newton-Ub-other}. The
amplitudes $u^{\rm oct}_{\pm3}$, $u^{\rm oct}_{\pm1}$ and $u^{\rm cur}_{\pm1}$ are defined in the same
way.\vskip 4pt

At relative 1PN order the octupole and the current quadrupole are needed with the Newtonian motion only.
For the quadrupole we also expand the polynomial and the argument $\lambda e_t$ at fixed
$\lambda$. Equation~\eqref{eq:1pn-Ub} then takes the same form for all three modes,
\begin{equation}
\begin{aligned}
 T_r\,U^b_{2m}(\omega)&=N_\lambda\,(1+\epsilon n_1)\,\big[u_m(\lambda)+\epsilon\,\delta u_m(\lambda)\big]\,,\\
 \delta u_m(\lambda)&=\sum_n[\delta P_m]_n\,J_{\lambda+n}(\lambda e)
 +\lambda\,\delta e_t\sum_n[P_m]_n\,J'_{\lambda+n}(\lambda e)\\
 &\hspace{40pt}-\frac{m\,k_1}{2\pi\ii}\oint_{\mathcal C}\frac{\dd w}{w}\;
 w^{\lambda}\,e^{-\frac{\lambda e}{2}(w-w^{-1})}\,P_m(w)\,\log R_0(w)\,.
\end{aligned}
 \label{eq:5pn-continued-amplitude}
\end{equation}
The prime differentiates the Bessel argument. The coefficients of $\delta P_{+2}$ are
the $\delta c_n$ of~\cite{Kalin:2026mtb}. Replacing $X$ by $-X$ in this polynomial gives
$\delta P_{-2}$. Both modes use the same orbital angle $R_0$, with the sign of its
insertion supplied by $m$. For $m=0$ the Newtonian moment is proportional to $r^2$.
Correcting its two powers of the radius and its time measure, then adding the
axisymmetric projection of the 1PN source quadrupole, gives
\begin{equation}
 \begin{aligned}
 \delta P_0=-\sqrt{\tfrac23}\,\Big[&2a_1^{\rm orb}A^3+(\delta e_t+2\delta e_r)A^2\cosh v\\
 &-\tfrac{17}{14}(1-3\nu)A^2(e\cosh v+1)
 +\tfrac{5-8\nu}{7}A^2+\tfrac47(1-3\nu)A e^2\sinh^2 v\Big]\,.
 \end{aligned}
 \label{eq:5pn-Q1}
\end{equation}
Here $a_1^{\rm orb}=(\nu-7)/4$ corrects the radial scale, and
$e_t=e+\epsilon\,\delta e_t$, $e_r=e+\epsilon\,\delta e_r$ are the time and radial
eccentricities at fixed $X$. Through this order~\cite{Kalin:2026mtb},
\begin{equation}
 2e\,\delta e_t=-2(1-\nu)+\tfrac14(17-7\nu)X^2,\qquad
 2e\,\delta e_r=6-\nu-\tfrac54(3-\nu)X^2 .
\end{equation}

The angular integral in \eqref{eq:5pn-continued-amplitude} runs along the incoming loop of
App.~\ref{app:PN} (see Fig.~\ref{fig:w}), with its two legs along the direction of decay in
\eqref{eq:ends}, at $\arg w=\arg(\lambda e)\mp\pi$ before and after the turn around the circle.
With $\log R_0(1)=0$, the logarithm along the circle is
\begin{equation}
 \log R_0=\log w+\log(1-\beta/w)-\log(1-\beta w)\,.
 \label{eq:5pn-log-branch}
\end{equation}
The last two terms are periodic there since $|\beta|<1$. Thus $\log R_0$ acquires
the same $2\pi\ii$ as $\log w$ in one turn. We follow these values onto the two legs.

\paragraph{The weights.} At Newtonian order the three quadrupole modes contribute to the function $g$
in \eqref{eq:g} as
\begin{equation}
 g(\lambda,e)=\sum_m g_m(\lambda,e)\,,\qquad g_m\equiv\frac{\lambda^6}{64}\,u_m^2\,,
 \label{eq:5pn-numerators}
\end{equation}
such that $E^U_{2m}(\omega)=\frac12E_0\,g_m$. At relative 1PN order we write the weights
\eqref{eq:Eline-square} of the quadrupole, divided by the period, as
\begin{equation}
 \frac{2E^U_{2m}(\omega)}{T_r}=\frac{E_0}{T_{r,N}}\,\Big[g_m+\epsilon\,\delta g_m\Big]\,,
 \qquad
 \delta g_m\equiv\frac{\lambda^6}{32}\,u_m\,\delta u_m+6n_1\,g_m\,,
 \label{eq:5pn-dg}
\end{equation}
with $T_{r,N}=2\pi/\Omega_{r,N}$. At complex frequency the square in
\eqref{eq:5pn-numerators} is the analytic product prescribed by \eqref{eq:Eline-square}.
The $6n_1g_m$ comes from the six powers of $\Omega_r$ in the quadrupole flux.
In the same units the octupole and current contributions are $\epsilon g_{\rm oct}$ and
$\epsilon g_{\rm cur}$, respectively, with
\begin{equation}
\begin{aligned}
 g_{\rm oct}(\lambda,e)&=\frac{5\,(1-4\nu)}{3024}\,\lambda^8\sum_\pm
 \Big[\frac18\,\big(u^{\rm oct}_{\pm3}\big)^2+\frac{3}{40}\,\big(u^{\rm oct}_{\pm1}\big)^2\Big]\,,\\
 g_{\rm cur}(\lambda,e)&=\frac{1-4\nu}{36}\,X^2\lambda^6\sum_\pm\big(u^{\rm cur}_{\pm1}\big)^2\,.
\end{aligned}
 \label{eq:5pn-octcur}
\end{equation}
The numerical factors are those of the multipole expansion of the flux,
$\frac{1}{189}\big(I^{(4)}_{ijk}\big)^2$ and $\frac{16}{45}\big(J^{(3)}_{ij}\big)^2$, projected onto the
moments above. At a physical harmonic each mass and current mode enters with a positive weight, which is the role of the sign $\varepsilon_W(-1)^\ell$ in \eqref{eq:Eline-square}. Summed
over the harmonics, \eqref{eq:5pn-octcur} reproduces the average of the corresponding fluxes over the
Newtonian ellipse, and for circular orbits their known values, $\frac{1367}{1008}(1-4\nu)$ and
$\frac{1}{36}(1-4\nu)$ in units of the quadrupole.

\paragraph{Residues.} The fixed-frequency correction of \S\ref{sec:5PN} is thus
$g_1=\sum_m\delta g_m+g_{\rm oct}+g_{\rm cur}$. Inserting these weights in \eqref{eq:T-intro}
and expanding the pole denominator gives
\begin{equation}
 \frac{2\M}{M\,T_r}\,\T(\omega)
 =E_0\,\bigg\{\frac{g}{1-e^{2\pi\ii\lambda}}
 +\epsilon\,\bigg[\frac{g_1-\big(n_1+\frac\nu2\big)\,g}{1-e^{2\pi\ii\lambda}}
 -\frac{2\pi\ii\,k_1\,e^{2\pi\ii\lambda}}{(1-e^{2\pi\ii\lambda})^2}\sum_m m\,g_m\bigg]\bigg\}
 +\Ord(\epsilon^2)\,.
 \label{eq:5pn-T-explicit}
\end{equation}
The factor $-(n_1+\nu/2)g$ comes from restoring the period and the monopole mass.
The squared denominator comes from shifting the pole. The action weights this double pole with the logarithm of the frequency,
\begin{equation}
 -\frac{\delta S_r^{\rm ell}}{2GM}=\int_{-\ii\infty}^{\ii\infty}\dd\lambda\;\log\lambda\;
 \frac{2\M}{M\,T_r}\,\T(\lambda\Omega_r)\,.
 \label{eq:1pn-axis}
\end{equation}
Its contribution to the harmonic sum is therefore $m k_1\,\partial_\lambda[g_m\log\lambda]$ at $\lambda=p$.
In the waveform this derivative produces the periodic combination $\log w-\log R_0$ discussed in
\S\ref{sec:5PN}, for which the two legs cancel at $\lambda=p$. Expanding the last two logarithms of
\eqref{eq:5pn-log-branch} on the circle then gives
\begin{equation}
 \frac{1}{2\pi\ii}\oint_{|w|=1}\frac{\dd w}{w}\;w^{p+n}\,e^{-\frac{pe}{2}(w-1/w)}\,
 \big[\log w-\log R_0(w)\big]
 =\sum_{s\geq1}\frac{\beta^s}{s}\,\big[J_{p+n-s}(pe)-J_{p+n+s}(pe)\big]\,.
 \label{eq:1pn-Jlog-line}
\end{equation}
Each power $w^{\pm s}$ shifts the Bessel order by $\pm s$, as in the 1PN waveform of
\cite{Kalin:2026mtb}. Using these harmonics in
\eqref{eq:5pn-residue-coefficients}, we find the expansion of $\mathcal F_1$ through $e^8$, given in
the ancillary file, which agrees with the 1PN flux of \cite{Arun:2007sg,Amalberti:2024jaa}.

\paragraph{Comparison with the bound calculation.} For the comparison with
\cite{Bini:2020wpo,Bini:2020hmy} we convert to their semi-major axis in harmonic coordinates, $a_r$ (in
units of $GM$), and to the time eccentricity,
$a_r=a\,(1+a_1^{\rm orb}/a)$ and $e_t=e+\delta e_t/a$.
The coefficient of $a_r^{-6}$ in $\langle H_{\rm tail}\rangle/(\mu\nu)$, without the Euler constant and
the logarithm of $a_r$, is then
\begin{equation}
 \frac{64}{5}\,\Big[\mathcal L_1+\log2\,\mathcal F_1
 +\Big(5a_1^{\rm orb}-\frac\nu2-\delta e_t\,\partial_e\Big)\big(\mathcal L+\log2\,\mathcal F\big)
 +\frac32\,a_1^{\rm orb}\,\mathcal F\Big]
 =\sum_{j=0}^5 d_{2j}\,e_t^{2j}+\Ord(e_t^{12})\,.
 \label{eq:5pn-conversion}
\end{equation}
The last term comes from converting $\log a$ in \eqref{eq:5pn-average}. Since
$\delta e_t$ contains a term proportional to $1/e$, the derivative also draws on the
Newtonian average one order higher in $e^2$, its $e^{12}$ coefficient for the term of order
$e_t^{10}$. We give the six coefficients $d_{2j}$ in the ancillary file.
Each equals the coefficient of $\mathcal A^{5\rm PN}-\mathcal A_{\ln}^{5\rm PN}$ in Table~I of
Ref.~\cite{Bini:2020wpo} and Eq.~(H5) of Ref.~\cite{Bini:2020hmy}, with the Euler constant separated
as in \eqref{eq:5pn-average}. Subtracting $\mathcal A_{\ln}^{5\rm PN}$ removes the term with $\log(r_{12}/GM)$, as in App.~\ref{app:matched}, and the agreement holds for arbitrary $\nu$.

\subsection{Isotropic Hamiltonian at 5PN}
\label{app:iso-5pn}

\paragraph{The 1PN orbit and the remainder.} The 4PN terms of \eqref{eq:iso-H-5pn} contribute at 5PN when
averaged on the corrected orbit. To obtain this orbit in the same isotropic coordinates we use
\begin{equation}
 \widehat H_{\rm loc}=\widehat H_N
 +\frac{3\nu-1}{8}\widehat p^4
 -\frac{3+2\nu}{2}\frac{\widehat p^2}{\widehat r}
 +\frac{1+\nu}{2\widehat r^2}+\cdots.
 \label{eq:iso-local-1pn}
\end{equation}
Before subtracting the 4PN contribution from \eqref{eq:5pn-average}, we express both
averages in $e_t$. This matters because the 4PN polynomial first differs from the exact average
at order $e^{10}$. In $e=e_t-\epsilon\,\delta e_t$, the shift contains a term proportional
to $1/e$, so this difference enters the 5PN matching already at $e_t^8$. Keeping it in
the subtraction, we equate the six even powers through $e_t^{10}$ to determine the six
$\widehat c^{\,\rm 5PN}_{i\rm(nloc)}$ after removing the 5PN logarithm. Divided by $\nu$ they are affine
in $\nu$, with rational numbers multiplying $1$, $\log2$, $\log3$, $\log5$ and $\log7$, and the remainder is
\begin{equation}
 \big\langle\widehat H_{\rm tail}\big\rangle
 -\frac{\langle H_{\rm tail}\rangle}{\mu}
 =\nu\epsilon^5\Ord(e_t^{10})
  +\nu\epsilon^6\Ord(e_t^{12})+\Ord(\epsilon^7)\,,
 \label{eq:iso-5pn-accuracy}
\end{equation}
with the PN coefficients expanded at fixed $e_t$. We give the $\widehat c^{\,\rm 5PN}_{i\rm(nloc)}$ in the
ancillary file, with
the logarithm of the tail normalized as $\log(2GM\,e^{\gamma_E}|\omega|)$.

\section{The tail at relative 3PN/1SF order}
\label{app:matched}
Here we collect the details of \S\ref{sec:matched}: the matching of the source multipoles, the waveform at generic frequency, and the orbit average through 7PN.

\subsection{The source multipoles}
\label{app:matching}

To extract the local moments in \eqref{eq:matched-rad} we must allow for
the propagation terms in the scattering data. These include the tail
at second order in $G$, and the tail-of-tail at third order~\cite{Blanchet:2013haa,Blanchet:1997jj}. We expand the
source in symmetric trace-free products of positions and velocities,
with one factor of $\mathbf x\times\mathbf v$ for the current moments.
Evaluating these on the geodesic gives a linear system for the source
coefficients and the constants in the hereditary logarithms. We
solve at high precision and rationalize, with the Newtonian term fixing the
normalization of each mode. 

\paragraph{The clock and the frame.} The data are given as functions of time in a fixed frame, and the
geodesic on which we evaluate the moments must be placed in the same way. A rotation of the frame
multiplies each mode by a constant phase, and a shift of the clock translates the waveform in time.
With the conventions of \S\ref{sec:matching}, the periastron
lies on the positive $x$ axis of the symmetric scattering frame, with the velocity along the positive
$y$ axis~\cite{Kavanagh:2026tdw}, such that $x-\ii y=r e^{-\ii\phi}$, and the geodesic starts at its turning radius, with
$\dot r(0)=0$ and $\phi(0)=0$. The time in the moments is then the time of the data.
We compute the actions in \S\ref{sec:matched-actions} in the same frame, as required by the time-reversal relation in \eqref{eq:TR-partner}. The radial
coordinate must also be the one of the moments. The geodesic is naturally written in terms of the
Schwarzschild radius $R$, as in \eqref{eq:darwin}, whereas the positions in \eqref{eq:matched-ansatz}
use the harmonic radius $r=R-GM$. The difference matters already at 1PN. Had we expressed the leading $(x-\ii y)^2$ in terms of $R$, the factor $(r/R)^2=1-2GM/R+\cdots$ would have shifted the coefficient
$a_u$ in \eqref{eq:matched-quad} from $-5/7$ to $-19/7$.

\paragraph{Matching in $G$.} The terms independent of $G$ are the moments of
a free particle, and the first-order data fix the terms linear in $GM/r$ through the PN orders
available. At second order the same moments also contribute through the correction to the geodesic.
After subtracting them, a polynomial suffices for the source through 2PN. At 3PN, on the other hand,
the part even in the velocity requires an additional $\frac{428}{105}(GM/r)^2\log(r/r_0)$ in the
coefficient of $r^2(\dot x-\ii\dot y)^2$ in \eqref{eq:matched-ansatz}, as in \eqref{eq:RG-log}.\vskip 4pt

Notice that without the logarithm the term proportional to $(GM)^2(\dot x-\ii\dot y)^2$
is constant for a free particle. Hence its finite coefficient first enters the waveform
at third order in $G$, together with that of $(GM)^3(x-\ii y)^2/r^3$. With the lower-order
moments fixed as in \S\ref{sec:matching}, the scattering data determine the sum of these
two coefficients. Indeed, shifting them by equal and opposite amounts adds to the
quadrupole a multiple of $(GM)^2\ddot Q$. In the waveform this
has precisely the time dependence of the local part of the tail-of-tail contribution. Once we
subtract the latter in the convention of~\cite{Blanchet:2013haa}, with $r_0=GM$ as in
\S\ref{sec:matching}, the third-order data fix the two coefficients separately. Finally, the
part of the data at third order in $G$ which is odd in the velocity is given by the tail of the source at second order. It is
reproduced in $U_{22}$ through relative 3.5PN order with no free parameter.

\paragraph{Equivalent forms.} The form of the quadrupole in \eqref{eq:matched-ansatz} is not unique. In
symmetric trace-free form the three structures satisfy
\begin{equation}
 2\,r\dot r\;x^{\langle i}v^{j\rangle}-r^2\,v^{\langle i}v^{j\rangle}-v^2\,x^{\langle i}x^{j\rangle}
 =(\mathbf x\times\mathbf v)^{\langle i}(\mathbf x\times\mathbf v)^{j\rangle}\,,
 \label{eq:matched-identity}
\end{equation}
whose right-hand side has only an $m=0$ component, proportional to $(\mathbf x\times\mathbf v)^2$. Any
polynomial multiple of the left-hand side may therefore be added to the source quadrupole, provided
the prefactor times $(\mathbf x\times\mathbf v)^2$ is a constant of motion to the matched order, such
that the $m=0$ mode is unchanged. Beyond Newtonian order this matters, since the coordinate angular
momentum varies in harmonic coordinates. All such representatives give the same radiating modes and
tail action. In the ancillary file we give the coefficients in the convention
of~\cite{Arun:2007sg}, in units $GM=1$ and with $r_0=GM$, for the component with
$m=\ell$ of the mass and $m=\ell-1$ of the current moments. It follows from the symmetric trace-free
tensor by replacing every position by $x-\ii y$, every velocity by $\dot x-\ii\dot y$, and
$\mathbf x\times\mathbf v$ by $L=x\dot y-y\dot x$, as in \eqref{eq:matched-ansatz}. The same
coefficients also give $U_{20}$, the other independent mass mode for $\ell=2$ on a planar orbit, which
agrees with the third-order data of~\cite{Kavanagh:2026tdw} without a further fit.

\paragraph{Circular limit.} As a check of the matched source, the instantaneous flux on a circular
orbit at relative 3PN order is
$\frac{6643739519}{69854400}+\frac{116761}{3675}+\frac{1712}{105}\log x$ times the Newtonian flux, with
$x=(GM\Omega_\phi)^{2/3}$, which is the value of \cite{Arun:2007sg} for $r_0=GM$.

\subsection{The waveform at generic frequency}
\label{app:1sf-time}

To obtain $\mathcal Q$ in \eqref{eq:matched-transform} we need the
clock and the angle with the change over one period removed. As in
the waveform calculation~\cite{Kalin:2026mtb}, we measure both from
periastron. For the geodesic in \eqref{eq:darwin} we have~\cite{Darwin:1959}
\begin{equation}
 \frac{\dd\phi}{\dd\chi}=\frac{1}{\sqrt{1-(6+2e\cos\chi)\zeta^2}}\,,\qquad
 \frac{\dd t}{\dd\chi}=\frac{GM}{\zeta^3}
 \frac{\sqrt{(1-2\zeta^2)^2-4e^2\zeta^4}}
 {(1+e\cos\chi)^2[1-2\zeta^2(1+e\cos\chi)]}\,\frac{\dd\phi}{\dd\chi}\,.
 \label{eq:matched-clock}
\end{equation}
To express both derivatives in terms of the eccentric anomaly we use
\eqref{eq:matched-u},
\begin{equation}
 1+e\cos\chi=\frac{1-e^2}{1-e\cos u}\,,\qquad
 \frac{\dd\chi}{\dd u}=\frac{\sqrt{1-e^2}}{1-e\cos u}\,.
\end{equation}
Over one turn of $u$ the integrals of $\dd t/\dd u$ and $\dd\phi/\dd u$
give $T_r$ and $\Delta\phi$, respectively. Their constant Fourier
coefficients are therefore $1/\Omega_r$ and $\Korb$. Subtracting these
and integrating from $u=0$ gives $t-u/\Omega_r$ and $\phi-\Korb u$.\vskip 4pt

Consider, for instance, the clock through relative 1PN order. Inserting
the two relations above in \eqref{eq:matched-clock} gives
\begin{equation}
 \frac{\dd t}{\dd u}
 =\frac{GM}{\zeta^3(1-e^2)^{3/2}}
 \Big[1-e\cos u+3\zeta^2(1-e^2)+\Ord(\zeta^4)\Big]\,.
\end{equation}
The correction is constant, such that it changes the period and hence also the
coefficient of $\cos u$ when we express the time in units of $1/\Omega_r$.
For the angle it is simpler to integrate
$\dd\phi/\dd\chi=1+\zeta^2(3+e\cos\chi)+\Ord(\zeta^4)$ directly in $\chi$.
We thus obtain, with $\Korb=1+3\zeta^2+\Ord(\zeta^4)$,
\begin{equation}
 \Omega_r t-u=-e\sin u+3\zeta^2(1-e^2)e\sin u+\Ord(\zeta^4)\,,\qquad
 \phi-\Korb u=\Korb(\chi-u)+\zeta^2 e\sin\chi+\Ord(\zeta^4)\,.
 \label{eq:matched-periodic}
\end{equation}
The clock then gives $e_t=e[1-3\zeta^2(1-e^2)]+\Ord(\zeta^4)$ in
terms of the Darwin eccentricity. In \eqref{eq:matched-kepler} we keep
$\lambda e$ in the Fourier exponential, such that the difference enters
through $\mathcal Q$. For the angle it is useful to
separate $\phi-\Korb u=(\phi-\Korb\chi)+\Korb(\chi-u)$. The first
term starts with $\zeta^2 e\sin\chi$ in \eqref{eq:matched-periodic}.
For the second we can use \eqref{eq:matched-u}. In the notation
of \S\ref{sec:5PN} we have $R_0(w)\equiv e^{\ii\chi}=(w-\beta)/(1-\beta w)$,
now with the Darwin eccentricity. Hence $e^{-2\ii\Korb(\chi-u)}
=(w/R_0)^{2\Korb}$ and, including the rotation in
\eqref{eq:matched-rotation},
\begin{equation}
 w^{\lambda-2\Korb}\left(\frac{w}{R_0}\right)^{2\Korb}
 =w^\lambda R_0^{-2}e^{-2(\Korb-1)\log R_0}\,.
 \label{eq:matched-phase}
\end{equation}
At Newtonian order the semi-latus rectum is $GMj^2=GMX^2/\epsilon$, so
$\Korb-1=3\zeta^2+\Ord(\zeta^4)$ gives the $\epsilon k_1$ of
\S\ref{sec:5PN}. At fixed $\lambda$ the last exponential thus gives
the insertion $-2\epsilon k_1\log R_0$ in \eqref{eq:1pn-Ub}.
At a harmonic, $\lambda=p+2(\Korb-1)$ with $p=k+2$, the shift of
$w^\lambda$ adds $2\epsilon k_1\log w$. What enters the harmonic
is therefore the periodic difference of the two angles. Following
both from periastron gives
\begin{equation}
 \ii(\chi-u)=\log R_0-\log w
 =\log(1-\beta/w)-\log(1-\beta w)\,,
\end{equation}
as in \eqref{eq:5pn-log-branch}. Higher orders in $\mathcal Q$ follow
by expanding the same geodesic clock and angle.\vskip 4pt

\paragraph{Precessing orbits.}
The absolute square of a harmonic is insensitive to the phase
of the waveform. The square at imaginary frequency in
\eqref{eq:matched-correction}, on the other hand, depends on it.
To test the relative signs of the mass and current modes
in \eqref{eq:correction}, we compute
$\delta S_r^{\rm hyp}(E,J)-\delta S_r^{\rm hyp}(E,-J)-\delta S_r^{\rm ell}$
independently, as in \S\ref{sec:double}, and compare it with $\Pl$.
The same clock and angle allow us to compare the two sides of
\eqref{eq:P-T-intro} before adding the different multipoles.
We use the moments matched in \S\ref{sec:matching} and expand
the geodesic equations through relative 3PN order, keeping the
phase acquired over one period in the Planck factor. We test the map on two orbits,
$(\zeta^2,e)=(1/20,0.3)$ and $(1/12,0.6)$, for which
$\Korb\simeq1.19$ and $1.39$, respectively.\vskip 4pt

To evaluate $\Pl$ we continue the contour of Fig.~\ref{fig:w}
to the physical ellipse as in App.~\ref{app:PN} and use the
differentiated modes of \eqref{eq:D-def} in \eqref{eq:correction}.
For the actions we pair the passages in time as in \S\ref{sec:double}. In subtracting
the bound action from the scattering difference, the first term
in \eqref{eq:cross-schematic} cancels before integration. We are left
with the cross terms and the interaction of the two
exterior passages, which are one period further apart on the
first encounter than on the second. From these we subtract
the interaction of $B$ with the earlier periods of the ellipse.
Summing over $m$ for each multipole, we find that the two
evaluations of $\Pl$ agree on both orbits to the precision of
the numerical integration, better than $10^{-13}$ in
relative terms.

\subsection{The orbit average through 7PN}
\label{app:1sf-average}

At a pole the integral in \eqref{eq:matched-transform} runs
over one radial period. Each term in the Fourier expansion
of $\mathcal Q$ then gives
\begin{equation}
 \frac1{2\pi\ii}\oint_{|w|=1}\frac{\dd w}{w}\,
 w^{k+n}e^{-\frac{\lambda e}{2}(w-w^{-1})}
 =J_{k+n}(\lambda e)\,,\qquad \lambda=k+2\Korb\,.
 \label{eq:matched-residue-J}
\end{equation}
The measure in \eqref{eq:matched-transform} is $\dd w/(\ii w)$,
such that the factor of $2\pi$ combines with the $1/2$ in
the projection of $Q$ to give \eqref{eq:matched-Q-line}.
For the counting in \S\ref{sec:matched}, notice that each power of $e$
in the periodic part supplies at most one power of $w$ or $w^{-1}$,
such that $\mathcal Q_n$ starts at $e^{|n|}$ or higher. The Bessel function in \eqref{eq:matched-residue-J}
supplies at least another $|k+n|$ powers. Hence the amplitude
starts at order $e^{|k|}$ or higher, since $|n|+|k+n|\geq |k|$.
The same counting applies to the other modes.\vskip 4pt

A useful check on the Bessel sum through $e^8$ is to expand
the integrand directly in $\chi$ as in \eqref{eq:darwin},
now over one period. At a harmonic we have
\begin{equation}
 \omega_{km}t-m\phi
 =k\chi+\omega_{km}(t-\chi/\Omega_r)-m(\phi-\Korb\chi)\,.
 \label{eq:matched-chi}
\end{equation}
The last two terms are periodic and vanish in the circular
limit. Expanding their exponential together with the periodic
part of the source and $\dd t/\dd\chi$, we need only the
coefficient of $e^{-\ii k\chi}$ in the product. The two expansions
give identical coefficients for the flux and the average
through relative 3PN order and $e^8$.\vskip 4pt

Let us make explicit how the frequency enters the average.
For each positive harmonic with $p=k+m>0$ we write, suppressing
the mode and harmonic indices,
\begin{equation}
 \frac{4G\M}{\mu\nu}\,\frac{E^W_{\ell m,k}}{T_r}
 =\zeta^{10}\sum_{a\geq0} f_a\,\zeta^{2a}\,,\qquad
 \log\big(2GM e^{\gamma_E}\omega_{km}\big)
 =\sum_{a\geq0} L_a\,\zeta^{2a}\,.
 \label{eq:matched-flux-weight}
\end{equation}
For $f_a$ we expand $\omega_{km}W^b_{\ell m,k}$ before taking
the absolute square in \eqref{eq:Ek}. For instance, for
$U_{22}$ this includes the three powers of $\omega_{k2}$
multiplying the Bessel sum. For $L_a$ we use
\eqref{eq:matched-weight}. Averaging $\dd t/\dd u$ over $u$
gives $1/\Omega_r$, so that
$GM\Omega_r=\zeta^3(1-e^2)^{3/2}[1-3(1-e^2)\zeta^2+\Ord(\zeta^4)]$.
With $\Korb=1+3\zeta^2+\Ord(\zeta^4)$ we thus find
\begin{equation}
 L_0=\gamma_E+\log\!\big[2p\,\zeta^3(1-e^2)^{3/2}\big]\,,\qquad
 L_1=-3(1-e^2)+\frac{3m}{p}\,.
 \label{eq:matched-L1}
\end{equation}
The two terms in $L_1$ are the clock and periastron corrections
of \eqref{eq:1pn-log}, now in the Darwin variables. Expanding
\eqref{eq:matched-clock} two orders further gives $L_2$ and
$L_3$. Thus the contribution of the harmonic and its partner
to \eqref{eq:1sf-average} at 7PN is
\begin{equation}
 \left.\mathfrak h_3\right|_{W,\ell m,k}
 = f_3 L_0+f_2 L_1+f_1 L_2+f_0 L_3\,.
 \label{eq:matched-h3}
\end{equation}
Only the mass quadrupole contributes to $f_0$. For the mass
$2^5$-pole and current hexadecapole only the first term in
\eqref{eq:matched-h3} is needed.

\paragraph{Comparison through 6PN.} In order to compare \eqref{eq:1sf-average} with the literature we
must account for the different variables and for the scale of the logarithm.
In~\cite{Bini:2020wpo,Bini:2020nsb,Bini:2020hmy} the orbit average of the nonlocal Hamiltonian is
written in terms of the semi-major axis $a_r$, in units of $GM$, and the time eccentricity $e_t$ of the
quasi-Keplerian parametrization in harmonic coordinates,
\begin{equation}
 \frac{\langle H_{\rm nloc}\rangle}{M}=\nu^2\sum_{n=0}^{2}\frac{1}{a_r^{5+n}}\,
 \Big[\mathcal A^{(4+n){\rm PN}}(e_t)+\mathcal B^{(4+n){\rm PN}}(e_t)\,\log a_r\Big]\,,
 \label{eq:BDG-form}
\end{equation}
with the finite part of the tail taken at the scale $2r_{12}/c$, where $r_{12}$ is the separation.
To go back to $2GM/c^3$ we must subtract the average of the flux
weighted by $\log(r_{12}/GM)$, with the same overall normalization
as in the tail. The same subtraction enters at 5PN in
App.~\ref{app:newton}. Its coefficients in \eqref{eq:BDG-form} are
$\mathcal A_{\ln}$ and $\mathcal B_{\ln}=-2\mathcal B$~\cite{Bini:2020hmy}.
Hence we compare with $\mathcal A-\mathcal A_{\ln}$ for the finite
part and $\mathcal B-\mathcal B_{\ln}=3\mathcal B$ for the logarithm,
both at $\nu=0$.\vskip 4pt

For the geodesic the two sets of variables are related
through the energy and the angular momentum, and using the 2PN expressions of \cite{Bini:2020nsb} we
find
\begin{equation}
 a_r=\frac{1}{\zeta^2(1-e^2)}-1,\qquad
 \frac{e_t^2}{e^2}=1-6\,(1-e^2)\,\zeta^2-(1-e^2)\Big(27e^2-19+15\sqrt{1-e^2}\,\Big)\,\zeta^4+\Ord\big(\zeta^6\big),
 \label{eq:BDG-variables}
\end{equation}
such that the conversion is regular in the circular limit. At 6PN, with $\mathcal A^{\rm 6PN}$ and
$\mathcal B^{\rm 6PN}$ from \cite{Bini:2020nsb} and $\mathcal A^{\rm 6PN}_{\ln}$ from
\cite{Bini:2020hmy}, the five coefficients of $e_t^{2k}$ with $k\leq4$ agree for the part without a
logarithm, including the terms with $\gamma_E$, $\log2$, $\log3$, $\log5$ and $\log7$, as well as for
the coefficient of $\log a_r$. At 5PN the same holds with the $d_{2j}$ of \eqref{eq:5pn-conversion} at
$\nu=0$, while at 4PN the average is the Newtonian one of \S\ref{sec:hamiltonian}.

\paragraph{The logarithm at finite eccentricity.}
We now return to the `tail-of-tail' log of \S\ref{sec:matched}. Consider first the part of \eqref{eq:matched-log} which varies
along the orbit. Using the two zeros of $1-e\cos u$ in Fig.~\ref{fig:w} we have
\begin{equation}
 1-e\cos u=\frac{1+\sqrt{1-e^2}}{2}(1-\beta/w)(1-\beta w)\,.
\end{equation}
Notice that the angle in \eqref{eq:5pn-log-branch} involves the ratio
of the two factors, whereas the radius involves their product. Since
$|\beta|<1$, we can expand both logarithms on the circle \cite{Kalin:2026mtb}
\begin{equation}
 \log\frac{1-e\cos u}{1-e^2}
 =\log\frac{1+\sqrt{1-e^2}}{2(1-e^2)}
 -\sum_{s\geq1}\frac{\beta^s}{s}\,(w^s+w^{-s})\,.
 \label{eq:matched-radius-series}
\end{equation}
Each pair of powers shifts the order in \eqref{eq:matched-residue-J}
to $k+n+s$ and $k+n-s$. The two Bessel functions enter with the same
sign, whereas the angular logarithm in the waveform calculation
of~\cite{Kalin:2026mtb} gave their difference.\vskip 4pt

To evaluate the term proportional to $-2\log\zeta$ in
\eqref{eq:matched-log} we transfer the two derivatives in
\eqref{eq:RG-log} to the Fourier exponential. At a harmonic the
boundary terms cancel over a period, whereas at generic frequency the
integrand returns to the starting point on the circle with a phase
$e^{\ii\Theta_2}$. The boundary terms there cancel against those
of the two legs in Fig.~\ref{fig:w}, leaving only the endpoints
at $w=0$. In particular, at $\lambda=-\ii y$ on the reference orbit,
$e^{y|e|/(2w)}$ damps both ends as $w$ approaches zero along the
negative real axis. On the physical ellipse we may also take the
limit from $\mathrm{Re}\,\omega>0$ using the differentiated modes
of \eqref{eq:D-def}, which decay at infinite separation. In either case the two derivatives supply $-\omega^2$ at any frequency.\vskip 4pt

The factor $\lambda^2$ in \eqref{eq:matched-running} allows
us to compare the two sides of the map at finite eccentricity.
Measuring frequencies in units of $\Omega_r$, we obtain from
\eqref{eq:newton-correction} and \eqref{eq:newton-poles}
\begin{equation}
\begin{aligned}
 \left.\frac{\Pl}{2G\M E_0}\right|_{\log\zeta}
 &=\frac{856}{105}(GM\Omega_r)^2\log\zeta\;
 \pi\int_0^\infty\dd y\,\frac{y^2g(-\ii y,e)}{e^{2\pi y}-1}\,,\\
 \left.\frac{\delta S_r^{\rm ell}}{2G\M E_0}\right|_{\log\zeta}
 &=-\frac{856}{105}(GM\Omega_r)^2\log\zeta\;
 \sum_{p\geq1}p^2 g(p,e)\log p\,.
\end{aligned}
 \label{eq:matched-poles}
\end{equation}
The minus sign in \eqref{eq:newton-correction} has cancelled
against the one from $\lambda^2=-y^2$. The same change of
sign occurs on the scattering side, and from \eqref{eq:AP-halves}
we obtain
\begin{equation}
 \begin{aligned}
 &\left.\frac{\delta S_r^{\rm hyp}(E,J)-\delta S_r^{\rm hyp}(E,-J)}
                 {2G\M E_0}\right|_{\log\zeta} \\
 &\quad=\frac{856}{105}(GM\Omega_r)^2\log\zeta\;
 \ii\int_0^\infty\dd y\,y^2\Big(\log y+\frac{\ii\pi}{2}\Big)
 \left[\frac{g(\ii y,e)}{1-e^{-2\pi y}}
       +\frac{g(-\ii y,e)}{1-e^{2\pi y}}\right]\,.
 \end{aligned}
 \label{eq:matched-scattering-log}
\end{equation}
Here both terms carry $\log(\ii y)$, and, as in \S\ref{sec:hamiltonian}, the difference with
$\log(-\ii y)$ on the lower half of the axis is the correction. To evaluate the Bessel functions in
\eqref{eq:g} we start with $\lambda>0$ and $e=\ii|e|$.
As $\lambda$ goes to $\ii y$, the argument $\lambda e$ reaches
the negative real axis from above, whereas for $\lambda=-\ii y$
it reaches the positive real axis. For instance, on the reference orbit with $e=0.3\ii$, the imaginary parts cancel in the difference of \eqref{eq:matched-scattering-log} and the correction in \eqref{eq:matched-poles}, and the real part reproduces $-\sum_{p\geq1}p^2g(p,e)\log p$ to thirteen digits. Restoring the scale in the logarithm of the bound action in \eqref{eq:matched-poles} and using $2GME_0/(\mu\nu T_r)=64/(5a^5)$ gives \eqref{eq:matched-log-average}.\vskip 4pt

\paragraph{Contributions to the circular limit.}
For $k=0$ on a circular orbit $\omega_{0m}=m\zeta^3/(GM)$.
Hence $L_1=L_2=L_3=0$ in \eqref{eq:matched-h3}. Denoting by
$\mathfrak f_m$ the sum of $f_3$ over all mass and current
multipoles at fixed $m>0$, we have
\begin{equation}
 \mathfrak h_3\big|_{e=0}
 =\sum_{m=1}^5\mathfrak f_m
 \big[\gamma_E+3\log\zeta+\log(2m)\big]\,.
 \label{eq:circular-weights}
\end{equation}
The sum of the $\mathfrak f_m$ follows from the circular flux
in \S\ref{app:matching}, with $x=\zeta^2$,
\begin{equation}
 \sum_m\mathfrak f_m
 =\frac{64}{5}\left(\frac{6643739519}{69854400}
 +\frac{116761}{3675}+\frac{3424}{105}\log\zeta\right)
 =\frac{1266161801}{779625}+\frac{219136}{525}\log\zeta\,.
 \label{eq:circular-flux}
\end{equation}
To distinguish the frequencies we keep $m$ fixed in the same
flux calculation. We find
\begin{equation}
 \begin{aligned}
 \mathfrak f_1&=-\frac{60241}{665280}\,,&
 \mathfrak f_2&=\frac{1220622976}{779625}+\frac{219136}{525}\log\zeta\,,&
 \mathfrak f_3&=\frac{15704361}{49280}\,,\\
 \mathfrak f_4&=-\frac{9715712}{31185}\,,&
 \mathfrak f_5&=\frac{1953125}{38016}\,.
 \end{aligned}
 \label{eq:circular-m}
\end{equation}
Thus $\mathfrak f_3$ and $\mathfrak f_5$ multiply $\log3$ and
$\log5$, respectively. The $\log2$ common to all the weights
gives $\sum_m\mathfrak f_m$, to which $m=2$ and $m=4$ add
$\mathfrak f_2+2\mathfrak f_4$.

\section{Large angular-momentum expansion}
\label{app:G4}

To obtain the large-$X$ terms of \eqref{eq:newton-PPM}, we start with the integral for
the mass quadrupole in \eqref{eq:newton-correction}. On the reference sheet $e=\ii\kappa$,
with $\kappa=\sqrt{X^2-1}$, so the numerator involves $\tilde g(y)\equiv g(-\ii y,\ii\kappa)$.
Its Bessel functions have order $n-\ii y$ and real argument $y\kappa$. As $X$ grows,
the argument reaches order one at $y\sim1/X$, while the Planck factor still samples
$y\sim1$. Both regions thus enter the integral. We use Newtonian motion and the leading
source for each multipole.

\paragraph{The two regions.} For $y\sim1/X$ we expand the Bessel order about the integer
$n$ at fixed $x=yX$. Since the continued $\alpha$ equals $y$ on this ray, this becomes equivalent to the PM
expansion. Here $x$ is real, with $\lambda X=-\ii x$ in the notation
of \cite{Kalin:2026mtb}. At leading order we have
$\tilde g(y)\simeq X^{-2}\,\mathfrak g_0(x)$, with the tree-level function
\begin{equation}
 \mathfrak g_0(x)=\frac{x^4}{8}\Big[4J_0^2-4J_1^2-\frac{12\,J_0J_1}{x}+\frac{4J_1^2-\frac43J_0^2}{x^2}\Big],
 \qquad J_n=J_n(x).
 \label{eq:g0tree}
\end{equation}
For $y\sim1$, or $\xi\sim\Omega_r$, the argument is large while the shift
$-\ii y$ in the order must be kept in full. Writing each Bessel function as half the sum of the two
Hankel functions, the products $H^{(1)}H^{(2)}$ give a part of $\tilde g$ that does not oscillate,
\begin{equation}
 \tilde g_{\rm nosc}=-\frac{2y}{3\pi X}+\frac{37}{48\pi\,y\,X^3}-\frac{297+976\,y^2}{128\pi\,y^3X^5}
 +\Ord\big(X^{-7}\big)\,,
 \label{eq:g0-series}
\end{equation}
whereas the rest oscillates as $e^{\pm2\ii y\kappa}$. Written as $X^{-2}$ times a function of $x$, the
first two terms and the number $297$ are the non-oscillating part of $\mathfrak g_0$ at large argument.
The term $976\,y^2$ is of relative order $\alpha^2$, and it belongs to the emission two orders higher
in $G$.

\paragraph{The correction.} The first term in \eqref{eq:g0-series} can be integrated directly with the
Planck factor, $\int_0^\infty\dd y\,y/(e^{2\pi y}-1)=\frac1{24}$, which gives the first term in \eqref{eq:newton-PPM}. The
second one is not integrable at small $y$. There it overlaps with the first region, and the two
together produce a logarithm of $X$. Using the Mellin transform of $\mathfrak g_0$ to join them, we find
\begin{equation}
 \int_0^\infty\dd y\,\frac{\mathrm{Re}\,\tilde g}{e^{2\pi y}-1}
 =-\frac{1}{36\pi X}+\frac{100-37\log(8X)}{96\pi X^3}+\Ord\big(X^{-4}\big)\,,
 \label{eq:P-expansion}
\end{equation}
with no term of order $X^{-2}$. With
$\Delta E^{(3)}\equiv\frac{37}{96}\,E_0X^{-3}$ the term of order $X^{-3}$ of the energy radiated per period,
\eqref{eq:P-expansion} gives
\begin{equation}
 \frac{\mathrm{Re}\,\Pl}{2G\M}=\frac{E_0}{36\,X}+\Delta E^{(3)}\,\Big[\log(8X)-\frac{100}{37}\Big]
 +\Ord\big(X^{-4}\big)\,,
 \label{eq:P-G4}
\end{equation}
which is the real part of \eqref{eq:newton-PPM}. The term of third PM order thus vanishes, and
through $X^{-3}$ the result for the mass quadrupole requires only the tree-level function.

\paragraph{The scattering action.} At tree level the spectrum of the encounter is proportional to
$\sigma(u)=u^2[(\frac13+u^2)K_0^2+3uK_0K_1+(1+u^2)K_1^2]$, with $u=\omega b/p_\infty$ and $K_n=K_n(u)$,
for which $\int_0^\infty\sigma\,\dd u=\frac{37\pi^2}{96}$ and
$\langle\log u\rangle_\sigma=\frac{100}{37}-\gamma_E-\log8$. After the continuation the frequency scale
of the encounter becomes $\Omega_r/X$, and the Euler constant cancels against the one in the weight,
such that
\begin{equation}
 -\frac{\mathrm{Re}\big[\delta S_r^{\rm hyp}(J)-\delta S_r^{\rm hyp}(-J)\big]}{2G\M}
 =\Delta E^{(3)}\,\Big[\log\big(2GM\Omega_r\big)-\log(8X)+\frac{100}{37}\Big]+\Ord\big(X^{-4}\big)\,,
 \label{eq:S-G4}
\end{equation}
which is the real part of \eqref{eq:newton-hypPM-cont} through $j^{-3}$. In the sum of \eqref{eq:P-G4} and \eqref{eq:S-G4} the logarithm of
$X$ cancels, since it multiplies $\Delta E^{(3)}$ with opposite signs in the two, as required by the linear map for the radiated
energy. The rational number cancels as well, and we arrive at \eqref{eq:ellPM}. The first order that
this expansion does not control is $X^{-4}$, which requires both regions to one more order, including
the part of $\tilde g$ that oscillates.

\paragraph{Other multipoles.} The tree-level rational number cancels for each multipole, as for the
quadrupole, but at this order a further one appears for the other multipoles. We
have repeated the computation for the mass octupole and the current quadrupole of \S\ref{sec:5PN}.
Normalized to the term that is fixed by the radiated energy, the non-oscillating part of $\tilde g$
is
\begin{equation}
 \tilde g_{\rm nosc}\propto\frac{1}{y\,X^3}\,\Big[1-k\,X^2y^2+k'\,y^2\Big]+\Ord\big(X^{-5}\big)\,,
 \label{eq:nonosc-multipoles}
\end{equation}
with $(k,k')=\big(\frac{32}{37},0\big)$ for the mass quadrupole, which is \eqref{eq:g0-series},
$\big(\frac{2560}{5091},\frac{1600}{1697}\big)$ for the mass octupole, and $\big(\frac89,\frac83\big)$
for the current quadrupole. The term with $k'$ is of relative order $\alpha^2$, and it belongs to
the emission two orders higher in $G$. It is integrable with the Planck factor, and adds a rational
number to the correction at order $X^{-3}$ which has no counterpart in the scattering action. Hence,
for each of the three multipoles,
\begin{equation}
 \delta S_r^{\rm ell}=-2G\M\,\Delta E^{(3)}\,\Big[\frac{k}{12}\,X^2+\log\big(2GM\Omega_r\big)-\frac{k'}{12}\Big]
 +\Ord\big(X^{-4}\big)\,,
 \label{eq:ell-G4-multipoles}
\end{equation}
with the corresponding $\Delta E^{(3)}$. For the mass octupole and the current quadrupole the term of
fourth order thus contains, in addition to the logarithm, the numbers $-\frac{400}{5091}$ and
$-\frac29$, respectively.

\section{Moments, tail-of-tail and waveform}
\label{app:outlook}

We collect here the details behind the three questions discussed in \S\ref{sec:conclusions}.

\subsection{Moments of the spectrum}
\label{app:moments}

\paragraph{The moments.} In \eqref{eq:boot-moments-map}, as in the relativistic derivation of the nonlocal tail~\cite{Dlapa:2024cje,Dlapa:2025biy,Dlapa:2026oyq}, $\dd E/\dd\omega$ is the integrand of the radiated energy in the center of mass, $-(\Delta p_1+\Delta p_2)\cdot u_{\rm com}$, with frequency $\omega=k_{\rm rad}\cdot u_{\rm com}$, where $k_{\rm rad}$ is the momentum of the emitted radiation and $u_{\rm com}$ the velocity of the center of mass, $E\,u_{\rm com}=m_1u_1+m_2u_2$ in terms of the incoming velocities. On the bound side, each harmonic contributes its energy per radial
period weighted by $(\omega_{km}/\Omega_*)^{2n}$. In the Newtonian example in \eqref{eq:boot-newton}, the first term, with $\Delta E^{\rm ell}=\mathfrak m_0^{\rm ell}$,
gives the part proportional to $\mathcal F(e)$ in \eqref{eq:H-avg-4PN}, and the second the logarithmic
sum in \eqref{eq:newton-small-e}.

\paragraph{The correction.}
Replacing $\log\lambda$ by $\Pi(\lambda^2)$ in
\eqref{eq:AP-halves}, the two halves of the imaginary
axis join directly, since both carry $\Pi(-y^2)$.
Following the steps in
\eqref{eq:AP-axis}--\eqref{eq:newton-poles}, we thus have
\begin{equation*}
\begin{aligned}
 -\frac{\delta S_{r,\Pi}^{\rm hyp}(J)
       -\delta S_{r,\Pi}^{\rm hyp}(-J)}{2G\M}
 &=\int_{-\ii\infty}^{\ii\infty}\dd\lambda\,
 \frac{E_{\rm line}(\lambda)\,\Pi(\lambda^2)}
      {1-e^{2\pi\ii\lambda}}\\
 &=\sum_{p\geq1}E_{\rm line}(p)\,\Pi(p^2)
 =\sum_{n=0}^5 a_n\,\mathfrak m_n^{\rm ell}\,.
\end{aligned}
\end{equation*}
Subtracting this expression from the logarithmically
weighted sum in \eqref{eq:newton-poles} gives
\eqref{eq:boot-Pl}.

\paragraph{Frequencies and precession.} The construction in \eqref{eq:boot-newton} can be generalized to include the PM values of the orbital frequency, $\Omega_r(\gamma)$, and periastron advance, $\Korb(\gamma)$. For the radial frequency it suffices to take $\Omega_*=\Omega_r(\gamma)$, such that without precession the harmonics remain at $s=p^2$. The periastron advance, on the other hand, displaces them to $s_{km}=(\omega_{km}/\Omega_r)^2=(p+m(\Korb-1))^2$, which no longer coincide for different $m$. One option is to match the logarithm at each of these points. This requires one condition for every pair $(p,m)$, and a polynomial that depends on $\Korb$.\vskip 4pt

Alternatively, we can make use of the fact that the periastron advance is a PN correction, $\Korb-1=\epsilon k_1=3\epsilon/(1-e^2)$ at leading order (see \S\ref{sec:5PN}). The displaced harmonics then remain close to $s=p^2$, and both the logarithm and the polynomial can be expanded about that point. Using $s_{km}-p^2=2pm(\Korb-1)+m^2(\Korb-1)^2$, we find\footnote{The expansion requires $|m|(\Korb-1)<p$\,. The harmonics with $p=0$, which precession lifts from zero frequency, therefore lie outside its reach, and must be treated separately.}
\begin{equation}
\begin{aligned}
 \tfrac12\log s_{km}&=\log p+\frac{m}{p}\,(\Korb-1)-\frac{m^2}{2p^2}\,(\Korb-1)^2+\cdots,\\
 \Pi(s_{km})&=\Pi(p^2)+2pm\,\Pi'(p^2)\,(\Korb-1)+m^2\Big[\Pi'(p^2)+2p^2\Pi''(p^2)\Big](\Korb-1)^2+\cdots.
\end{aligned}
 \label{eq:boot-log-expansion}
\end{equation}
In both expansions the dependence on $m$ and $\Korb$ is explicit, and the polynomial enters only through its derivatives at $s=p^2$. Matching the two order by order in $\Korb-1$ therefore fixes these derivatives, for all $m$ at once. At zeroth order we recover the condition $\Pi(p^2)=\log p$ of the Newtonian case. At first order we need $\Pi'(p^2)=1/(2p^2)$, with which the second term reproduces precisely the shift $\epsilon\,mk_1/p$ in \eqref{eq:1pn-log}, whereas the term with $n_1$ is accounted for by $\Omega_*=\Omega_r$. At second order we need $\Pi''(p^2)=-1/(2p^4)$, and so on.  Through relative $n$PN order it thus suffices to impose
\begin{equation}
 \Pi(p^2)=\log p\,,\qquad
 \Pi^{(j)}(p^2)=\frac{(-1)^{j-1}(j-1)!}{2\,p^{2j}}\,,\qquad 1\leq j\leq n\,.
 \label{eq:boot-log-derivatives}
\end{equation}

\paragraph{Eccentricity.} The order in the eccentricity fixes the range of $p$. As in
\S\ref{sec:matched}, the energy in the $k$-th harmonic of a mode is
of order $e^{2|k|}$ or higher. Since $p=k+m$, through $e^{2N}$ it suffices
to impose the $n+1$ conditions in \eqref{eq:boot-log-derivatives} at
$1\leq p\leq N+m_{\rm max}$, with $m_{\rm max}$ the largest azimuthal
number at the given PN order. Fewer derivatives are needed for multipoles
which first enter at higher PN orders, and none for $m=0$. In the Newtonian
example in \eqref{eq:boot-newton}, with $n=0$, $m_{\rm max}=2$ and $N=4$, we recover the six
points $p=1,\ldots,6$.

\paragraph{The moments in the PM expansion.} How much of each moment can we obtain from a PM calculation? In~\cite{Dlapa:2025biy,Dlapa:2026oyq}, the logarithm is introduced by expanding a factor of $(k_{\rm rad}\cdot u_{\rm com})^{2n}$ with $n=\tilde\epsilon$ small. An integer power, on the other hand, is just a polynomial numerator in the same integral. Notice that, like the radiated energy, each moment is a local observable on which the PM-truncated map acts term by term in $1/J$. At Newtonian order, for instance, $\mathfrak m_n^{\rm ell}$ is a polynomial of degree $2+2n$ in $e^2$ divided by $(1-e^2)^{(7+6n)/2}$, which, since $1-e^2\propto J^2$ at fixed energy, involves the odd powers from $1/J^{3+2n}$ to $1/J^{7+6n}$, and hence a finite number of PM orders.

\subsection{Generic weights and the tail-of-tail}
\label{app:weights}

\paragraph{Generic weights.} Let us repeat the steps of \S\ref{sec:tail} for the weight $K(\omega)$ in \eqref{eq:boot-K}. We take it to be analytic in the plane cut along the negative real axis, bounded by a power of the frequency at large $|\omega|$, and such that $\omega K(\omega)$ vanishes at the origin. The decay of $\T$ at large frequency and its behavior at small frequency (see App.~\ref{app:PN}) then make the same arcs vanish as for the logarithm, such that the two sides of the bound contour turn onto the imaginary axis as in \eqref{eq:bound-contour}, and the two scattering actions can be subtracted on the ray $\omega=\ii\xi$ as in \eqref{eq:continued-action}. With $\omega=\pm\ii\xi$ on the two halves of the axis, we have
\begin{equation}
\begin{aligned}
 \delta S_{r,K}^{\rm ell}&=-\frac{2\ii\,G\M}{\pi}\int_0^\infty\dd\xi\,
 \Big[K(\ii\xi)\,\T(\ii\xi)+K(-\ii\xi)\,\T(-\ii\xi)\Big]\,,\\
 \delta S_{r,K}^{\rm hyp}(J)-\delta S_{r,K}^{\rm hyp}(-J)&=-\frac{2\ii\,G\M}{\pi}\int_0^\infty\dd\xi\;
 K(\ii\xi)\,\Big[\T(\ii\xi)+\T(-\ii\xi)\Big]\,.
\end{aligned}
 \label{eq:weights-axis}
\end{equation}
The terms with $\T(\ii\xi)$ coincide, and the difference between the two lines is $\Pl_K$ in \eqref{eq:boot-PK}.\vskip 4pt

For instance, consider the weight of the moments in \eqref{eq:boot-moments-map}, $K=(\omega/\Omega_*)^{2n}$, with $n\geq0$ not necessarily an integer.\footnote{The same steps hold for $-\frac12<n<0$, for which $\omega K(\omega)$ still vanishes at the origin. This includes the power $(k_{\rm rad}\cdot u_{\rm com})^{2\tilde\epsilon}$ of~\cite{Dlapa:2024cje,Dlapa:2025biy,Dlapa:2026oyq}, with $k_{\rm rad}\cdot u_{\rm com}=\omega$ in the center-of-mass frame and $\tilde\epsilon$ of either sign, for which \eqref{eq:weights-power} holds to all orders in $\tilde\epsilon$. For $n\leq-\frac12$ a regularization scheme must be introduced.} Continued from positive frequency it takes the values $K(\pm\ii\xi)=e^{\pm\ii\pi n}(\xi/\Omega_*)^{2n}$, and therefore
\begin{equation}
 \Pl_K=\frac{4G\M}{\pi}\,\sin(\pi n)\int_0^\infty\dd\xi\,\Big(\frac{\xi}{\Omega_*}\Big)^{2n}\,\T(-\ii\xi)\,.
 \label{eq:weights-power}
\end{equation}
The correction vanishes at the integers, for which the moments are local in time and obey the linear map. Its derivative at $n=0$, where $\partial_nK=2\log(\omega/\Omega_*)$, is twice the correction in \eqref{eq:P-T-intro}, in the same way that the logarithm of the tail arises from varying the power of the emitted frequency in~\cite{Dlapa:2025biy,Dlapa:2026oyq}, whereas higher derivatives give the corrections for powers of the logarithm. At $n=\frac12$ the weight is linear in the frequency, which is the case of the tail-of-tail.

\paragraph{The tail-of-tail Hamiltonian.} At leading order the second-order tail contributes to the conservative dynamics through a Hamiltonian which, after an integration by parts in $\tau$, takes the form~\cite{Bini:2020hmy}
\begin{equation}
 H_{\rm TT}(t)=-\frac{107}{105}\,(G\M)^2\,\frac{G}{5}\int_0^\infty\frac{\dd\tau}{\tau^2}\;
 I^{(3)}_{ij}(t)\,\Big[I^{(3)}_{ij}(t+\tau)+I^{(3)}_{ij}(t-\tau)-2\,I^{(3)}_{ij}(t)\Big]\,,
 \label{eq:weights-Htt}
\end{equation}
with $I^{(3)}_{ij}$ the third time derivative of the Newtonian quadrupole. This is the double integral of the tail in \S\ref{sec:double}, with the kernel $1/\tau^2$ in place of $1/|\tau|$. The subtraction makes the integral converge at coincident times, such that no scale is needed. The new kernel is again a superposition of the interactions of finite range in \eqref{eq:kernel-intro}, $1/\tau^2=\int_0^\infty\dd\xi\,\xi\,e^{-\xi|\tau|}$, and its weight in frequency follows from \eqref{eq:screen},
\begin{equation}
 \int_{-\infty}^{\infty}\dd\tau\,\frac{e^{\ii\omega\tau}-1}{\tau^2}
 =\int_0^\infty\dd\xi\,\xi\,\bigg[\frac{2\xi}{\xi^2+\omega^2}-\frac{2}{\xi}\bigg]=-\pi|\omega|\,,
 \label{eq:weights-kernel}
\end{equation}
which replaces \eqref{eq:log-intro}. Integrating \eqref{eq:weights-Htt} over time, with $\dd E_Q/\dd\omega=\frac{G}{10\pi}\,\omega^6\,|I_{ij}(\omega)|^2$ for the Newtonian quadrupole, the action $\delta S_{r,{\rm TT}}=-\int\dd t\,H_{\rm TT}$ becomes \eqref{eq:boot-tt}.

\paragraph{The map at Newtonian order.} For the waveform of \S\ref{sec:hamiltonian}, with the frequency in units of $\Omega_r$, the weight is $K_{\rm TT}=\frac{107\pi}{210}\,G\M\,\Omega_r\,\lambda$, and the steps from \eqref{eq:AP-scatt} to \eqref{eq:AP-axis} go through with $\lambda$ in place of $\log\lambda$. On the positive imaginary axis the second term of \eqref{eq:AP-halves} now carries $\lambda=\ii y$, whereas the function it must join on the lower half of the axis has $\lambda=-\ii y$. In place of \eqref{eq:newton-log-jump} we thus write $\ii y=-\ii y+2\ii y$, such that the piece left behind is
\begin{equation}
 \Pl_{\rm TT}=-\frac{214\pi}{105}\,(G\M)^2\,\Omega_r\int_0^\infty\dd y\;
 \frac{y\,E_{\rm line}(-\ii y)}{e^{2\pi y}-1}\,,
 \label{eq:weights-Ptt}
\end{equation}
which is \eqref{eq:boot-Ptt} with $\T=\frac{T_r}{2}\,E_{\rm line}(\lambda)/(1-e^{2\pi\ii\lambda})$. The remaining integral runs along the entire imaginary axis and closes on the poles of the Planck factor, where the $p$-th harmonic now contributes $p\,E_{\rm line}(p)$. Hence,
\begin{equation}
 \delta S_{r,{\rm TT}}^{\rm hyp}(J)-\delta S_{r,{\rm TT}}^{\rm hyp}(-J)-\Pl_{\rm TT}
 =-\frac{107\pi}{105}\,(G\M)^2\,\Omega_r\sum_{p\geq1}p\,E_{\rm line}(p)\,,
 \label{eq:weights-poles}
\end{equation}
which is \eqref{eq:boot-tt} for the ellipse, with the harmonics of both signs folded onto positive frequency.\vskip 4pt

From \eqref{eq:H-avg}, and in the conventions of \eqref{eq:H-avg-4PN}, the orbit average of the Hamiltonian is
\begin{equation}
 \big\langle\widehat H_{\rm TT}\big\rangle=\frac{6848\pi}{525}\,\frac{\nu}{a^{13/2}}\;\varphi(e)\,,
 \qquad
 \varphi(e)\equiv\frac12\sum_{p\geq1}p\,g(p,e)\,.
 \label{eq:weights-avg}
\end{equation}
As in \eqref{eq:newton-small-e}, only a finite number of harmonics contributes at each order in the eccentricity, and we find
\begin{equation}
 \varphi(e)=1+\frac{2335}{192}\,e^2+\frac{42955}{768}\,e^4+\frac{6204647}{36864}\,e^6
 +\frac{352891481}{884736}\,e^8+\Ord\big(e^{10}\big)\,.
 \label{eq:weights-phi}
\end{equation}
Amusingly, this is the function that controls the tail in the energy flux~\cite{Blanchet:1993ec}, where the energy radiated in each harmonic is multiplied by $2\pi G\M$ times its frequency, the dissipative counterpart of the weight in \eqref{eq:boot-tt}. The average in \eqref{eq:weights-avg} agrees through $e^{12}$ with the 5.5PN result in~\cite{Bini:2020wpo,Bini:2020hmy,Pratten:2026tot}.\footnote{The agreement follows after the sign in Eq.~(12.6) of~\cite{Bini:2020wpo} is corrected, as in Eq.~(8.12) of~\cite{Bini:2020hmy}.} 

\subsection{The tail force and the waveform}
\label{app:force}

\paragraph{The tail force.} For the Newtonian quadrupole the spectrum in \eqref{eq:dS} is
$\dd E/\dd\sigma=\frac{G}{10\pi}\,\sigma^6\,|I_{ij}(\sigma)|^2$, such that the tail action becomes a
functional of the orbit,
\begin{equation}
 \delta S_r=-\frac{G^2\M}{5\pi}\int_{-\infty}^{\infty}\dd\sigma\;\sigma^6\log|\sigma|\;
 I_{ij}(\sigma)\,I_{ij}(-\sigma)\,.
 \label{eq:force-action}
\end{equation}
Varying it with respect to the trajectory, with
$\delta I_{ij}(\sigma)=2\mu\int\dd t\,e^{\ii\sigma t}\,\delta x^{\langle i}x^{j\rangle}$, the two
quadrupoles contribute equally, and we arrive at the force in \eqref{eq:boot-force}. A power of the
squared frequency in place of the logarithm, on the other hand, turns the integral over $\sigma$
into time derivatives. For $s^n=(\sigma/\Omega_*)^{2n}$ we find
\begin{equation}
 F^{\,i}_{n}(t)=(-1)^n\,\frac{8G^2\M\,\mu}{5\,\Omega_*^{2n}}\;x^j(t)\,
 \frac{\dd^{\,6+2n}I_{ij}}{\dd t^{\,6+2n}}\,,
 \label{eq:force-local}
\end{equation}
which is a local force. Hence, after separating the common logarithm,
$\log\big(2GMe^{\gamma_E}|\sigma|\big)=L_*+\log(|\sigma|/\Omega_*)$, with $L_*$ as in
\eqref{eq:boot-newton}, a polynomial $\Pi(s)=\sum_n a_n s^n$ that reproduces
$\log(|\sigma|/\Omega_*)$ at the harmonics of the bound orbit trades the tail force for the
combination $L_*F^{\,i}_0+\sum_n a_n F^{\,i}_n$.

\paragraph{Circular orbit at fixed frequency.} On a circular orbit of radius $r$ and frequency $\Omega_\phi$ the quadrupole has a constant part
and a part which oscillates at $2\Omega_\phi$. Because of the factor of $\sigma^6$, only the
latter enters in \eqref{eq:boot-force}, and the integral simply multiplies it by
$(2\Omega_\phi)^6\log(2\Omega_\phi)$. Restoring the scale in the logarithm, the force is radial,
\begin{equation}
 F^r_{\rm tail}=-\frac{256}{5}\,G^2\M\,\mu^2\,\Omega_\phi^6\,r^3\,\log\big(4GM e^{\gamma_E}\Omega_\phi\big)\,,
 \label{eq:force-radial}
\end{equation}
with no tangential component. The balance of radial forces then reads
$\mu\,r\,\Omega_\phi^2=GM\mu/r^2-F^r_{\rm tail}$. Linearizing about the Newtonian radius at fixed
$\Omega_\phi$ gives $3\mu\,\Omega_\phi^2\,\delta r=-F^r_{\rm tail}$, namely
\begin{equation}
 \frac{\delta r}{r}=\frac{256}{15}\,\nu x^4\,\log\big(4GM e^{\gamma_E}\Omega_\phi\big)\,,
 \label{eq:force-dr}
\end{equation}
with $x=(GM\Omega_\phi)^{2/3}$, and $\M=M$ at this order. Since
$|U^b_{22}|\propto r^2\Omega_\phi^2$, the orbital correction to the amplitude is
$\delta|U^b_{22}|/|U^b_{22}|=2\,\delta r/r$, which is \eqref{eq:boot-circular}.

\paragraph{Conserved quantities and the slope.} To see how the slope enters, let us replace the logarithm by a generic weight $K(\sigma)$. On the
circular orbit the tail term in the Lagrangian, \eqref{eq:force-action} per unit time, becomes
\begin{equation}
 \big\langle L_{\rm tail}\big\rangle=-\frac{64}{5}\,G^2\M\,\mu^2\,r^4\,\Omega_\phi^6\;K(2\Omega_\phi)\,,
 \label{eq:force-average}
\end{equation}
whose derivative with respect to $r$ at fixed $\Omega_\phi$ returns the radial force in
\eqref{eq:force-radial}. The angular momentum and the energy follow from the derivative with
respect to the frequency, $J=\partial L/\partial\Omega_\phi$ and $E=\Omega_\phi J-L$, with $L$ the
 Lagrangian of Newtonian theory plus the tail term in \eqref{eq:force-average}, and they obey the first
law, $\dd E=\Omega_\phi\,\dd J$~\cite{Blanchet:2017rcn}. The derivative now acts also on the
weight, and the tail contributes
\begin{equation}
 E_{\rm tail}=-\frac{64}{15}\,\mu\,\nu x^5\,\Big[7\,K+6\,\Omega_\phi K'\Big]\,,\qquad
 J_{\rm tail}=-\frac{128}{15}\,GM\mu\,\nu x^{7/2}\,\Big[5\,K+3\,\Omega_\phi K'\Big]\,,
 \label{eq:force-EJ}
\end{equation}
with $K$ and $K'$ evaluated at $\sigma=2\Omega_\phi$. At fixed energy, or at fixed angular
momentum, the frequency of the orbit is shifted accordingly, and in place of
\eqref{eq:boot-circular} we find
\begin{equation}
 \left.\frac{\delta|U^b_{22}|}{|U^b_{22}|}\right|_{E}
 =-\frac{128}{5}\,\nu x^4\,\Big[K+2\,\Omega_\phi K'\Big]\,,\qquad
 \left.\frac{\delta|U^b_{22}|}{|U^b_{22}|}\right|_{J}
 =-\frac{256}{5}\,\nu x^4\,\Big[K+\Omega_\phi K'\Big]\,.
 \label{eq:force-fixedEJ}
\end{equation}
At fixed frequency only the value of the weight matters, whereas the conserved quantities bring in
its slope. For the logarithm, $K=\log\big(2GMe^{\gamma_E}\sigma\big)$, we have
$\Omega_\phi K'=\tfrac12$. For the polynomial, $K=L_*+\Pi(\sigma^2/\Omega_*^2)$, we have instead
$\Omega_\phi K'=4\,\Pi'(4)$ at $\Omega_*=\Omega_\phi$. The two agree provided $\Pi(4)=\log2$ and
$\Pi'(4)=\frac18$, namely $\Pi(s)=\log2+(s-4)/8$.\vskip 4pt

The same reasoning applies to each harmonic of an eccentric orbit. Consider the weight of the
harmonic $\sigma=p\,\Omega_{r,N}$ on the Newtonian ellipse. Keeping $\Omega_*$ fixed we have
\begin{equation}
 \frac{\partial}{\partial\Omega_{r,N}}
 \Pi\left(\frac{p^2\Omega_{r,N}^2}{\Omega_*^2}\right)
 =\frac{2p^2\Omega_{r,N}}{\Omega_*^2}\,
 \Pi'\left(\frac{p^2\Omega_{r,N}^2}{\Omega_*^2}\right).
 \label{eq:boot-weight-slope}
\end{equation}
Setting $\Omega_*=\Omega_{r,N}$ after differentiation, we see that
to reproduce the derivative of the logarithm, $1/\Omega_{r,N}$, we
need $\Pi'(p^2)=1/(2p^2)$.

\bibliographystyle{JHEP}
\bibliography{b2b_tail}
\end{document}